\pdfoutput=1
\documentclass[%
 reprint,
 amsmath,amssymb,
 aps,
 prx,
 floatfix,
]{revtex4-2}

\usepackage{graphicx}
\usepackage{bm}
\usepackage{amsthm}

\theoremstyle{plain}
\newtheorem{theorem}{Theorem}[section]

\newtheorem{proposition}[theorem]{Proposition}
\newtheorem{corollary}[theorem]{Corollary}
\theoremstyle{definition}

\theoremstyle{remark}

\newcommand{\Tr}{\operatorname{Tr}}
\newcommand{\Var}{\operatorname{Var}}
\newcommand{\Cov}{\operatorname{Cov}}
\newcommand{\E}{\mathbb{E}}
\newcommand{\R}{\mathbb{R}}
\newcommand{\C}{\mathbb{C}}
\newcommand{\Hilb}{\mathcal{H}}
\newcommand{\Pur}{\mathcal{P}}
\providecommand{\ket}[1]{\lvert #1\rangle}
\providecommand{\bra}[1]{\langle #1\rvert}
\providecommand{\braket}[2]{\langle #1\vert #2\rangle}
\providecommand{\ketbra}[2]{\lvert #1\rangle\langle #2\rvert}

\begin{document}

\title{Noise-Dependent Purification in Projected Quantum Ensembles}

\author{Yuqi Zhang}
\author{Qiang Guan}
\email[Corresponding author: ]{qguan@kent.edu}
\affiliation{Department of Computer Science, Kent State University, Kent, OH, USA}

\begin{abstract}
In noisy quantum systems, measuring a subsystem leaves the remaining qubits in a projected ensemble of conditional mixed states. How decoherence and measurement-outcome fluctuations govern the conditional purity of this ensemble and its response to two-copy outcome matching remains poorly understood. Here we establish an analytical theory showing that conditional purification depends jointly on branch-probability fluctuations and the physical location of depolarizing noise. Comparing full-system and output-only depolarization, we prove an invariance linking the two-copy matching probability to the excess matched purity, distinguish variance-controlled matched purities from higher-moment Born averages, and show that relocating noise can reverse the sign of the matching-induced purity shift. Experiments on a superconducting quantum processor observe branch-resolved purification, the noise-location trade-off, equal-variance protocol separation, and finite-depth fluctuations up to 14 qubits. These results clarify how noise location and measurement statistics control conditional purity in open quantum dynamics.
\end{abstract}

\maketitle

\section{Introduction}

In quantum statistical mechanics and open-system dynamics, a subsystem $A$ of an entangled many-body state is traditionally described by tracing out its complement $P$. The resulting reduced density matrix $\rho_A = \Tr_P \rho$ determines the expectation values of all linear local observables on $A$, and underpins conventional frameworks of quantum thermalization and decoherence. Over the past few years, a finer description has emerged from retaining the classical record obtained by projectively measuring the complement $P$ in a local basis~\cite{cotler2023emergent,choi2023preparing,ippoliti2023dynamical}. Associating each measurement outcome $s$ with its Born probability $p_s$ and normalized conditional state $\rho_s$ unravels $\rho_A = \sum_s p_s \rho_s$ into a \emph{projected ensemble}. Because nonlinear functionals of $\rho_s$ depend on the full distribution of conditional states rather than on their linear average alone, projected ensembles access physics hidden from $\rho_A$, including emergent quantum state designs and deep thermalization~\cite{cotler2023emergent,choi2023preparing,ippoliti2023dynamical}, non-isometric mappings in holographic models of black-hole evaporation~\cite{page1993information,hayden2007black,almheiri2015bulk,akers2024nonisometric,kar2023nonisometric,dewolfe2023nonisometric}, and measurement-assisted state preparation.

In realistic quantum processors and open many-body experiments, however, the joint system evolves under decoherence prior to measurement, turning the projected ensemble into a collection of conditional \emph{mixed} states~\cite{gigena2014generalized,yu2025mixed,loio2025magic,yan2026projected,yu2026mixed}. Understanding how noise modifies conditional purity is essential both fundamentally and operationally. Many multi-copy quantum-information protocols---including Bell-basis SWAP estimation of state purity, ensemble hypothesis testing~\cite{yao2026hypothesis}, virtual error suppression~\cite{huggins2021virtual,koczor2021exponential}, and doubled-state analyses of monitored quantum circuits~\cite{anzai2026trajectory}---condition two independent realizations on \emph{matching} measurement records ($s_A = s_B$). Conditioning on matched outcomes reweights each trajectory by its squared-Born probability $\tilde{p}_s = p_s^2/\sum_{s'} p_{s'}^2$, shifting the mean conditional purity by the normalized probability--purity covariance $\Cov(p_s, q_s)/\sum_s p_s^2$~\cite{anzai2026trajectory,yao2026hypothesis}. Remarkably, in specific dynamical regimes of monitored circuits initialized in maximally mixed states, this covariance turns negative, so matching measurement outcomes actively \emph{reduces} the mean conditional purity~\cite{anzai2026trajectory}. By contrast, for a pure state mixed with global white noise~\cite{gigena2014generalized}, post-selection on probable outcomes is expected to yield cleaner conditional states. Identifying the physical laws that determine when decoherence and measurement fluctuations purify or mix a projected ensemble, when matching outcomes enhances versus suppresses purity, and which statistical features of the ensemble survive in single- versus two-copy measurements remains a central problem.

A minimal thought experiment reveals why these questions cannot be answered from the unconditional output state alone. Consider a bipartite system partitioned into an output register $A$ and an ancilla register $P$ that is subsequently measured. Compare two depolarizing channels of equal strength $\epsilon$: one acting jointly on $A \otimes P$, and one acting exclusively on the output register $A$. Tracing out $P$ yields the exact same unconditional reduced state on $A$ in both cases,
\begin{equation}
  \rho_A^{\mathrm{joint}} \;=\; \rho_A^{\mathrm{data\text{-}only}},
  \label{eq:intro_marg_equiv}
\end{equation}
with identical unconditional output purity and fidelity. Yet whenever the input has non-uniform ancilla outcome probabilities and non-maximally-mixed conditional branches, the two channels generate starkly different projected ensembles. Under joint depolarization, the uniform maximally mixed noise component splits equally across every ancilla outcome, whereas the coherent state probability distributes unevenly according to each branch's noiseless weight. High-probability branches therefore inherit a higher local signal-to-noise ratio than low-probability branches, correlating branch probability positively with conditional purity; conditioning two copies on matching records then weights these cleaner branches quadratically. Under output-only depolarization, the ancilla probabilities are untouched while every branch is degraded uniformly, severing this correlation for pure inputs.

In this work, we develop an analytical theory of noise-dependent conditional purification in projected quantum ensembles and observe its predictions directly on a superconducting quantum processor. Our main contributions are fourfold:
\begin{enumerate}
  \item \emph{Noise-location invariance and purity--rate trade-off.} For arbitrary pure or mixed initial states, switching between joint and output-only depolarization at fixed noise strength $\epsilon$ leaves invariant the product $K = C(Q - 1/D_A)$ of the two-copy matching probability $C$ and excess matched purity $Q - 1/D_A$, while contracting $K$ by $(1 - \epsilon)^2$ relative to its pre-noise value. Whenever ancilla outcomes are non-uniform and conditional states are not maximally mixed, joint depolarization strictly increases matched purity above output-only depolarization at the expense of a lower matching rate.
  \item \emph{Conservation--purification dichotomy and three-sign control.} For pure inputs under joint depolarization, branch fluctuations raise Born-averaged conditional purity by the Born variance of the branch signal weight while leaving mean linear target-state fidelity unchanged. Moreover, on an explicit four-qubit pure state, relocating depolarization alone---between output-only, joint, and ancilla-only registers---tunes the matching-induced purity shift $Q - Q_{\mathrm{Born}}$ across zero, positive, and negative signs, connecting positive self-purification to the negative-covariance regime of monitored dynamics~\cite{anzai2026trajectory}.
  \item \emph{Protocol-dependent statistical sensitivity and finite-depth scaling.} For pure inputs under joint noise, two-copy matching determines both $C$ and $Q$ solely through the branch-gain variance $V$, whereas Born-averaged purity retains higher-moment sensitivity and shifts its small-noise scaling from $\Theta(\epsilon^2)$ to $\Theta(\epsilon)$ whenever exact zero-gain branches occur. At larger widths, backward ancilla lightcones allow finite-depth local circuits to sustain $n$-independent branch variance exponentially above global Haar concentration.
  \item \emph{Superconducting-processor observation and readout invariance.} Using pulse-locked virtual-phase circuits on a 156-qubit processor---backed by a microscopic Bell-SWAP readout analysis showing that symmetric per-pair readout errors preserve the invariance of $K$---we observe branch-resolved purification within identical circuits, the cross-channel $(C, Q)$ trade-off along the independent native-baseline contour, distinct Born-weighted and matched sensitivity on equal-variance ensembles, and finite-depth persistence of branch fluctuations up to 14 qubits.
\end{enumerate}

The remainder of this paper is organized as follows. Section~II introduces the noisy projected-ensemble framework and depolarizing channel models. Section~III derives linear fidelity conservation and fluctuation-induced conditional purification under joint noise. Section~IV establishes the noise-location invariance law, pure-state variance dependence, and the single-state three-sign switch. Section~V presents superconducting-processor observations of branch-resolved filtering, the joint-versus-data-only trade-off, equal-variance separation, and single-copy tomographic consistency. Section~VI analyzes finite-depth branch fluctuations up to 14 qubits and their relation to overcomplete overlap geometry, and Section~VII discusses physical implications and open directions. Complete proofs, machine-checked formal-verification coverage, experimental protocols, and full statistical analyses appear in Appendices~\ref{app:core}--\ref{app:diagnostics}.

\section{Noisy Projected Ensembles}

We consider an $(n + m)$-qubit bipartite Hilbert space $\Hilb_L = \Hilb_A \otimes \Hilb_P$, where $A$ is the $n$-qubit physical output register of dimension $D_A = 2^n$, $P$ is the $m$-qubit ancilla register of dimension $D_P = 2^m$, and $D_L = D_A D_P = 2^{n+m}$. Following a unitary evolution $U$ on $\Hilb_L$, projecting $P$ onto computational-basis outcome $\ket{s}_P$ ($s \in \{0, \dots, D_P - 1\}$) defines the non-isometric Kraus map
\begin{equation}
  V_s = \sqrt{D_P}\,(I_A \otimes \bra{s}_P)\,U : \Hilb_L \to \Hilb_A,
  \label{eq:noniso_map}
\end{equation}
which obeys $V_s V_s^\dagger = D_P I_A$ and $D_P^{-1}\sum_{s=0}^{D_P - 1} V_s^\dagger V_s = I_L$. For a pure input $\ket{x} \in \Hilb_L$, outcome $s$ occurs with ideal probability $p_{s,x} = \|(I_A \otimes \bra{s}_P)U\ket{x}\|^2$. Measuring branch fluctuations relative to the uniform distribution $1/D_P$ defines the dimensionless branch gain
\begin{equation}
  g_{s,x} = D_P p_{s,x} = \|V_s \ket{x}\|^2 \ge 0, \qquad \frac{1}{D_P}\sum_{s=0}^{D_P - 1} g_{s,x} = 1,
  \label{eq:branch_gain}
\end{equation}
leaving the normalized conditional pure state $\ket{\phi_{s,x}} = V_s\ket{x}/\sqrt{g_{s,x}}$ whenever $g_{s,x} > 0$. The spread of branch probabilities is quantified by the gain variance
\begin{equation}
  V = \Var_s(g_s) = \frac{1}{D_P}\sum_{s=0}^{D_P - 1} (g_s - 1)^2 = D_P\sum_{s=0}^{D_P - 1} p_s^2 - 1,
  \label{eq:gain_variance}
\end{equation}
which vanishes if and only if every outcome is equally likely ($g_s = 1$ for all $s$).

To isolate how the spatial distribution of decoherence affects the projected ensemble, we compare three depolarizing channels of strength $\epsilon \in (0, 1)$ applied prior to ancilla projection to a general (pure or mixed) state $\rho$ on $\Hilb_A \otimes \Hilb_P$:
\begin{enumerate}
  \item \emph{Joint depolarization} on $A \otimes P$: $\mathcal{E}_{AP,\epsilon}(\rho) = (1 - \epsilon)\rho + \epsilon I_L / D_L$;
  \item \emph{Data-only depolarization} on $A$: $(\mathcal{E}_{A,\epsilon} \otimes \mathcal{I}_P)(\rho) = (1 - \epsilon)\rho + \epsilon (I_A / D_A) \otimes \rho_P$;
  \item \emph{Ancilla-only depolarization} on $P$: $(\mathcal{I}_A \otimes \mathcal{E}_{P,\epsilon})(\rho) = (1 - \epsilon)\rho + \epsilon \rho_A \otimes (I_P / D_P)$,
\end{enumerate}
where $\rho_A = \Tr_P \rho$ and $\rho_P = \Tr_A \rho$. For any pre-measurement state $\sigma$, the unnormalized conditional block on branch $s$ is $X_s = (I_A \otimes \bra{s}_P)\sigma(I_A \otimes \ket{s}_P)$ with observed probability $p_{\mathrm{obs}}(s) = \Tr(X_s)$, conditional state $\rho_s = X_s / p_{\mathrm{obs}}(s)$, and conditional purity $q_s = \Tr(\rho_s^2)$.

Three distinct ensemble quantities enter our analysis: the Born-averaged purity $Q_{\mathrm{Born}} := \sum_s p_{\mathrm{obs}}(s) q_s$, the two-copy matching probability $C := \sum_s p_{\mathrm{obs}}(s)^2$, and the two-copy matched purity $Q := Q_{\mathrm{match}} := \sum_s p_{\mathrm{obs}}(s)^2 q_s / C$. Accordingly, we separate three comparisons that behave differently for pure and mixed inputs: (i) the Born-averaged purity lift $Q_{\mathrm{Born}} - Q_{\mathrm{flat}}$ relative to the uniform-gain baseline ($V = 0$) within one channel; (ii) the within-channel two-copy shift $D := Q_{\mathrm{match}} - Q_{\mathrm{Born}}$; and (iii) the cross-channel matched-purity difference $Q_{\mathrm{Joint}} - Q_{\mathrm{Data}}$ at fixed $\epsilon$. In the hardware sections below, we refer to quantities estimated from two-copy Bell-SWAP measurements as Born-weighted overlap and matched overlap, reserving tomographic purity for independent single-copy Pauli state reconstruction. Complete proofs appear in Appendices~\ref{app:core} and~\ref{app:extensions}, and Appendix~\ref{app:formal} specifies which algebraic steps were machine checked.

\section{Fluctuation-Induced Purification}

\begin{figure*}
  \includegraphics[width=\textwidth]{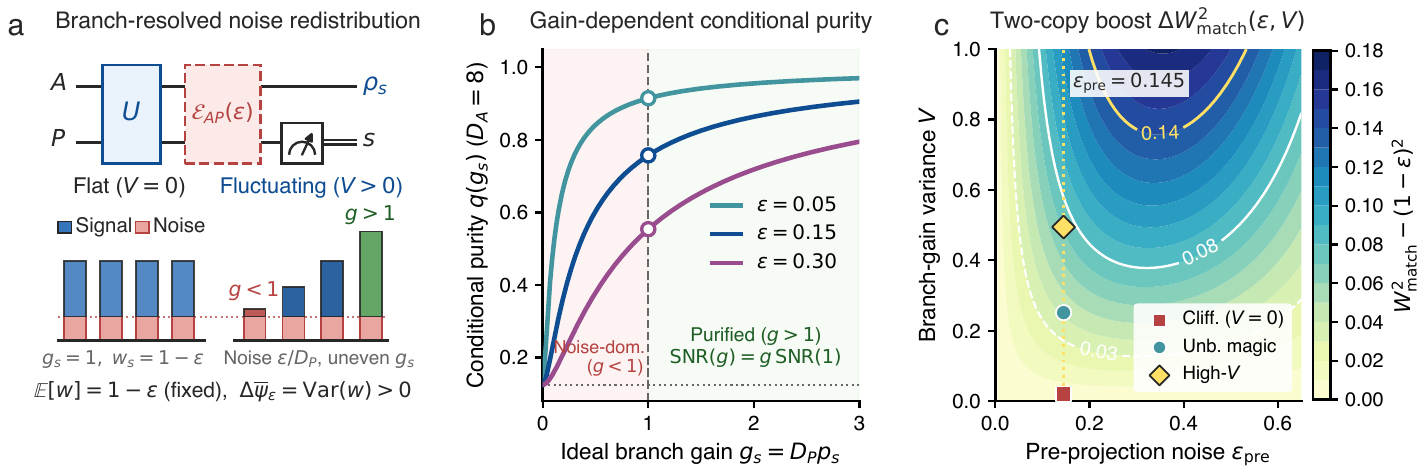}
  \caption{\label{fig:1}\textbf{Branch probabilities and conditional purity under joint depolarization.}
  \textbf{a}, Projecting a globally depolarized pure state onto $D_P = 2^m$ ancilla outcomes distributes uniform noise equally ($\epsilon/D_P$) across every branch while allocating signal weight according to branch gain $g_s$. Flat profiles ($V = 0$) fix every branch at signal weight $1 - \epsilon$, whereas non-uniform profiles ($V > 0$) increase signal weight on high-gain branches ($g_s > 1$) and suppress it on low-gain branches ($g_s \ll \epsilon$). Averaged over Born outcomes, linear signal weight remains $1 - \epsilon$ while conditional purity weight increases by $\Var_{\mathrm{Born}}(w(g_s))$.
  \textbf{b}, Ideal gain-dependent conditional purity $q(g_s)$ from Eq.~\eqref{eq:two_factor_main} ($P_{\mathrm{post}} = 1$, $D_A = 8$) for $\epsilon \in \{0.05, 0.15, 0.30\}$, contrasting low-gain noise domination ($g_s < 1$, pink) with high-gain purification ($g_s > 1$, green) relative to the flat baseline $g_s = 1$ (open circles).
  \textbf{c}, Pure-state two-copy matched purity-weight boost $\Delta W_{\mathrm{match}}^2(\epsilon_{\mathrm{pre}}, V) = W_{\mathrm{match}}^2 - (1 - \epsilon_{\mathrm{pre}})^2$ from Eq.~\eqref{eq:matched_main} over $\epsilon_{\mathrm{pre}}$ and $V$. The vertical dotted line marks $\epsilon_{\mathrm{pre}} = 0.145$ calibrated in Fig.~\ref{fig:2}.}
\end{figure*}

Under joint pre-projection depolarization of strength $\epsilon_{\mathrm{pre}} \in (0, 1)$ acting on a pure state $U\ketbra{x}{x}U^\dagger$, projecting $P$ onto $\ket{s}_P$ assigns signal weight $(1 - \epsilon_{\mathrm{pre}})g_{s,x}/D_P$ to $\ketbra{\phi_{s,x}}{\phi_{s,x}}$ while the maximally mixed background $I_L/D_L$ contributes uniform weight $\epsilon_{\mathrm{pre}}/D_P$ to every branch (Fig.~\ref{fig:1}a). Normalizing by the observed probability $p_{\mathrm{obs}}(s) = [(1 - \epsilon_{\mathrm{pre}})g_{s,x} + \epsilon_{\mathrm{pre}}]/D_P$ gives the isotropic conditional mixture~\cite{gigena2014generalized} (Theorem~\ref{thm:app_noisegain})
\begin{equation}
  \rho_{s,x} = w(g_{s,x})\,\ketbra{\phi_{s,x}}{\phi_{s,x}} + \big(1 - w(g_{s,x})\big)\frac{I_A}{D_A},
  \label{eq:cond_state_main}
\end{equation}
with coherent signal weight
\begin{equation}
  w(g) = \frac{(1 - \epsilon_{\mathrm{pre}})g}{(1 - \epsilon_{\mathrm{pre}})g + \epsilon_{\mathrm{pre}}}.
  \label{eq:noise_gain_main}
\end{equation}
When $g_{s,x} = 0$, the ideal conditional state $\ket{\phi_{s,x}}$ is undefined and may be extended by any unit vector in $\Hilb_A$, since $w(0) = 0$ leaves $\rho_{s,x} = I_A/D_A$ with fixed fidelity $1/D_A$ to every pure state. For $g > 1$, the branch retains a larger coherent fraction than the flat baseline $g = 1$, whereas branches with $g < 1$ are more strongly mixed; equivalently, the signal-to-noise ratio scales linearly with gain, $\mathrm{SNR}(g) = w(g)/[1 - w(g)] = g\,\mathrm{SNR}(1)$.

In the ideal model ($P_{\mathrm{post}} = 1$), the conditional purity of branch $s$ is $q(g) = w(g)^2 + [1 - w(g)^2]/D_A$ (Fig.~\ref{fig:1}b). To model multi-seed post-projection readout and interferometric attenuation in our 10-qubit calibration (Sec.~V.A), we also consider the scalar attenuation form
\begin{equation}
  Q_{\mathrm{phys}}(g) = P_{\mathrm{post}}\!\left(w(g)^2 + \frac{1 - w(g)^2}{D_A}\right),
  \label{eq:two_factor_main}
\end{equation}
with $P_{\mathrm{post}} \in (0, 1]$ (its scope relative to microscopic per-pair Bell readout errors is analyzed in Sec.~V and Proposition~\ref{prop:app_bell_subsys}). In low-probability branches near $\ker(V_s)$ ($g \ll \epsilon_{\mathrm{pre}}$), the trace distance to $I_A/D_A$ vanishes linearly as $D_{\mathrm{tr}}(\rho_{s,x}, I_A/D_A) \le (1 - \epsilon_{\mathrm{pre}})g/\epsilon_{\mathrm{pre}}$ and excess purity vanishes quadratically (Theorem~\ref{thm:app_censoring}).

Whether noise redistribution alters the ensemble average depends on the linearity of the observable (Theorem~\ref{thm:app_jensen}). Averaging $w(g_s)$ over observed Born probabilities cancels the denominator of Eq.~\eqref{eq:noise_gain_main}:
\begin{equation}
\begin{aligned}
  \E_{\mathrm{Born}}\!\big[w(g_s)\big]
  &= \sum_{s=0}^{D_P - 1} p_{\mathrm{obs}}(s)\,w(g_s) \\
  &= \frac{1}{D_P}\sum_{s=0}^{D_P - 1}(1 - \epsilon_{\mathrm{pre}})g_s
  = 1 - \epsilon_{\mathrm{pre}}.
\end{aligned}
  \label{eq:linear_conserved_main}
\end{equation}
Thus the Born-averaged target-state fidelity $\E_{\mathrm{Born}}[\bra{\phi_s}\rho_s\ket{\phi_s}] = 1 - \epsilon_{\mathrm{pre}} + \epsilon_{\mathrm{pre}}/D_A$ is invariant under any change in $\{g_s\}$. Purity, however, is quadratic in $w(g_s)$. Writing $\epsilon \equiv \epsilon_{\mathrm{pre}}$, because $\E_{\mathrm{Born}}[w(g_s)] = 1 - \epsilon$ is fixed, the excess Born-averaged coherent purity weight $\overline{\psi}_\epsilon := \sum_s p_{\mathrm{obs}}(s) w(g_s)^2$ equals the Born variance of $w(g_s)$:
\begin{equation}
\begin{aligned}
  \overline{\psi}_\epsilon - (1 - \epsilon)^2
  &= \Var_{\mathrm{Born}}\!\big(w(g_s)\big) \\
  &= \frac{\epsilon^2(1 - \epsilon)^2}{D_P}\sum_{s=0}^{D_P - 1}\frac{(g_s - 1)^2}{(1 - \epsilon)g_s + \epsilon} \;\ge\; 0.
\end{aligned}
  \label{eq:jensen_main}
\end{equation}
The excess purity weight $\Var_{\mathrm{Born}}(w(g_s))$ vanishes if and only if $g_s = 1$ for all $s$, satisfies $\epsilon^2(1 - \epsilon)^2\,\mathrm{TV}(g, 1)^2 \le \Var_{\mathrm{Born}}(w(g_s)) \le \epsilon(1 - \epsilon)$, and raises the ideal Born-averaged conditional purity above the flat baseline by $(1 - D_A^{-1})\Var_{\mathrm{Born}}(w(g_s))$ (scaled by $P_{\mathrm{post}}$ under Eq.~\eqref{eq:two_factor_main}).

Gain variance $V > 0$, rather than non-Clifford gate count alone, generates this lift. A Clifford circuit can have $V > 0$ when only a subset of ancilla outcomes occurs, whereas tailored non-Clifford circuits can maintain $V = 0$ (Theorem~\ref{thm:app_clifford}; high-gain branch-fraction bounds are proved in Theorem~\ref{thm:app_markov}). Within full-support scrambling evolutions, however, Clifford dynamics are fixed at $g_s = 1$ ($V = 0$), so non-Clifford interference~\cite{bravyi2005universal,leone2022stabilizer} provides a dynamical route to $V > 0$ at fixed gate noise.

\section{Noise Location and Two-Copy Purification}

When two independent copies of the evolution are conditioned on identical ancilla outcomes ($s_A = s_B$), each branch is weighted by its squared-Born probability $\tilde{p}_s = p_s^2/\sum_{s'} p_{s'}^2$. For any normalized branch probabilities $\{p_s\}$ and conditional purities $\{q_s\}$, the within-channel two-copy shift $D = Q_{\mathrm{match}} - Q_{\mathrm{Born}}$ obeys the covariance identity~\cite{anzai2026trajectory,yao2026hypothesis} (Theorem~\ref{thm:app_twocopy})
\begin{equation}
\begin{aligned}
  Q_{\mathrm{match}} - Q_{\mathrm{Born}}
  &= \frac{\Cov(p_s, q_s)}{\sum_s p_s^2} \\
  &= \frac{\frac{1}{2}\sum_{s, t} p_s p_t (p_s - p_t)(q_s - q_t)}{\sum_s p_s^2}.
\end{aligned}
  \label{eq:cov_taxonomy_main}
\end{equation}
The sign of the covariance in Eq.~\eqref{eq:cov_taxonomy_main} separates three general regimes, realized under distinct input and noise conditions:
\begin{enumerate}
  \item \emph{Negative response ($\Cov < 0$):} squared-Born matching lowers ensemble purity ($Q_{\mathrm{match}} < Q_{\mathrm{Born}}$), as observed in specific regimes of monitored circuits initialized in maximally mixed states~\cite{anzai2026trajectory}.
  \item \emph{Zero response ($\Cov = 0$):} under data-only depolarization ($\mathcal{E}_{A,\epsilon} \otimes \mathcal{I}_P$) of a pure input, $p_s = g_s/D_P$ is unchanged while every conditional state has identical purity $q_s = (1 - \epsilon)^2 + [1 - (1 - \epsilon)^2]/D_A$, yielding $D = 0$ for any $V \ge 0$.
  \item \emph{Positive response ($\Cov > 0$):} under joint pre-projection depolarization on $A \otimes P$ of a pure input with $V > 0$ and $\epsilon \in (0, 1)$, both $p_{\mathrm{obs}}(s)$ and $w(g_s)^2$ increase strictly with $g_s$, giving $D > 0$.
\end{enumerate}

All three signs of $D$ occur analytically on a single four-qubit pure state at fixed depolarizing strength $\epsilon = 1/3$ solely by moving the noise register (Corollary~\ref{cor:app_3sign}). Consider $\ket{\Psi} = \sqrt{\frac{1}{3}}\ket{00}_A\ket{00}_P + \sqrt{\frac{2}{9}}\ket{11}_A(\ket{01}_P + \ket{10}_P + \ket{11}_P)$ ($D_A = D_P = 4$), which has ideal ancilla probabilities $(\frac{1}{3}, \frac{2}{9}, \frac{2}{9}, \frac{2}{9})$ and reduced state $\rho_A = \frac{1}{3}\ketbra{00}{00} + \frac{2}{3}\ketbra{11}{11}$. Data-only depolarization yields $D_{\mathrm{Data}} = 0$, and joint depolarization yields $D_{\mathrm{Joint}} = +\frac{376}{67925} \approx +0.00554 > 0$. Ancilla-only depolarization produces the same ancilla outcome distribution $p' = (\frac{11}{36}, \frac{25}{108}, \frac{25}{108}, \frac{25}{108})$ as joint depolarization (while altering the unconditional reduced state on $A$), yet mixes each branch with $\rho_A$: the three less probable $\ket{11}$ branches retain purity $0.7888$, whereas the most probable $\ket{00}$ branch has purity $0.7025$, making $\Cov(p', q'') < 0$ and giving $D_{\mathrm{Ancilla}} = -\frac{1088}{203775} \approx -0.00534 < 0$. This sign reversal is an analytical prediction for the state in Eq.~\eqref{eq:app_3sign_state}; Fig.~\ref{fig:3}a tests a different input ensemble.

Both joint and data-only depolarization multiply every traceless branch block $B_s = X_s - (p_s/D_A)I_A$ by $1 - \epsilon$, yielding an identity valid for arbitrary pure or mixed initial states $\rho$ (Theorem~\ref{thm:app_hyperbolic}). Writing $C := \sum_s p_s^2$, $Q := Q_{\mathrm{match}}$, and $K := C(Q - 1/D_A) = \sum_s \|B_s\|_2^2$, the quantity $K$ is invariant under changing the noise location between joint and data-only depolarization at fixed $\rho$, $D_A$, and $\epsilon$, and contracts by $(1 - \epsilon)^2$ relative to the noiseless or pre-injection value $K_0 = C_0(Q_0 - 1/D_A)$:
\begin{equation}
\begin{aligned}
  K_{\mathrm{Joint}}
  &= C_{\mathrm{Joint}}\!\left(Q_{\mathrm{Joint}} - \frac{1}{D_A}\right)
  = C_{\mathrm{Data}}\!\left(Q_{\mathrm{Data}} - \frac{1}{D_A}\right) \\
  &= K_{\mathrm{Data}} = (1 - \epsilon)^2 K_0.
\end{aligned}
  \label{eq:hyperbolic_main}
\end{equation}
Whenever $\rho$ has non-uniform ancilla probabilities ($C_0 > 1/D_P$, i.e., $V > 0$), non-zero traceless branch signal ($\sum_s \|B_s\|_2^2 > 0$), and $\epsilon \in (0, 1)$, joint depolarization contracts the matching probability ($C_{\mathrm{Joint}} < C_{\mathrm{Data}}$) and therefore raises the matched purity above data-only depolarization ($Q_{\mathrm{Joint}} > Q_{\mathrm{Data}}$) for arbitrary mixed inputs. This cross-channel dominance does not imply $D_{\mathrm{Joint}} > 0$ for an arbitrary mixed initial state. Meanwhile, for a common pre-injection mixed state with branch purities $\{q_s\}$ and within-channel shift $D_0$, data-only depolarization preserves $p_s$ and maps $q_s \mapsto (1 - \epsilon)^2 q_s + [1 - (1 - \epsilon)^2]/D_A$, contracting any pre-existing two-copy shift as
\begin{equation}
  D_{\mathrm{Data}} = (1 - \epsilon)^2 D_0.
  \label{eq:data_only_mixed_main}
\end{equation}

For pure initial states (or ensembles with pure noiseless conditional branches) under global depolarization at fixed $D_P$ and $\epsilon_{\mathrm{pre}}$, both the matching probability $C$ and the matched coherent purity weight $W_{\mathrm{match}}^2$ depend on $\{g_s\}$ solely through $V$ (Theorem~\ref{thm:app_twocopy}(4) and Fig.~\ref{fig:1}c):
\begin{equation}
\begin{aligned}
  C &= \sum_{s=0}^{D_P - 1} p_{\mathrm{obs}}(s)^2 = \frac{1 + (1 - \epsilon_{\mathrm{pre}})^2 V}{D_P}, \\
  W_{\mathrm{match}}^2 &= \frac{(1 - \epsilon_{\mathrm{pre}})^2(1 + V)}{1 + (1 - \epsilon_{\mathrm{pre}})^2 V}.
\end{aligned}
  \label{eq:matched_main}
\end{equation}
For general mixed inputs, $C$ still depends only on the ancilla probability distribution, whereas $Q$ also depends on within-branch mixedness. For pure inputs, any two gain profiles sharing the same $V$ give the same $C$ and $Q$, whereas Born-averaged purity [Eq.~\eqref{eq:jensen_main}] retains sensitivity to higher moments and low-gain branch support (Theorem~\ref{thm:app_isovar}). For example, at $D_P = 4$ and $V = 1$, the exact-zero-branch profile $g_A = (0, 0, 2, 2)$ and positive-support profile $g_B = (1 + \sqrt{3}, 1 - 1/\sqrt{3}, 1 - 1/\sqrt{3}, 1 - 1/\sqrt{3})$ share identical $(C, Q)$ yet satisfy $Q_{\mathrm{Born}}(g_A) > Q_{\mathrm{Born}}(g_B)$ for every $\epsilon \in (0, 1)$. In the asymptotic limit $\epsilon_{\mathrm{pre}} \to 0^+$, exact zero-gain branches ($Z := \{s : g_s = 0\} \neq \emptyset$) change the leading order of Born-averaged purification from $\Theta(\epsilon_{\mathrm{pre}}^2)$ (when $g_{\min} > 0$, giving amplification ratio $\Theta(1/\epsilon_{\mathrm{pre}})$) to $\Theta(\epsilon_{\mathrm{pre}})$ with finite ratio $2 D_P V / [\lvert Z\rvert(1 + V)]$ (Theorem~\ref{thm:app_asymptotic}).

\section{Experimental Observations}

We test these predictions on a 156-qubit heavy-hex superconducting processor using parametric brickwork circuits in which Clifford, continuous non-Clifford, engineered-profile, and noise-injected instances share identical native two-qubit and single-qubit pulse schedules, modifying only zero-duration virtual $Z$-frame angles. Two-qubit Pauli twirls, output Clifford symmetrization, balanced Bell-singlet masks, and ancilla bit-flips are absorbed algebraically into the single-qubit layers~\cite{wallman2016noise}, with all circuits globally interleaved and no hardware error mitigation applied (Appendix~\ref{app:protocols}).

Two measurement effects govern how transversal Bell-SWAP overlaps relate to ideal conditional purities. First, under symmetric per-pair Bell-measurement error $\eta_k \in [0, 1]$ on qubit pair $k \in \{1, \dots, n\}$, the noisy SWAP operator is $\widetilde{\mathrm{SWAP}}_k = (1 - \eta_k)\mathrm{SWAP}_k + (\eta_k/2)I$, giving an entanglement-dependent attenuation on any pure output $\ket{\psi}$ (Proposition~\ref{prop:app_bell_subsys}):
\begin{equation}
  Q_{\mathrm{Bell}}(\ket{\psi}) = \sum_{S \subseteq \{1,\dots,n\}} \left[\prod_{k \in S}(1 - \eta_k)\right]\left[\prod_{k \notin S}\frac{\eta_k}{2}\right] \Tr(\rho_S^2).
  \label{eq:bell_subsys_main}
\end{equation}
Crucially, this readout model behaves differently from scalar multiplicative attenuation $Q_{\mathrm{obs}} = P_{\mathrm{post}} Q$ [Eq.~\eqref{eq:two_factor_main}] when testing Eq.~\eqref{eq:hyperbolic_main}: scalar attenuation shifts $C(Q_{\mathrm{obs}} - 1/D_A) = P_{\mathrm{post}} K + (P_{\mathrm{post}} - 1)C/D_A$, introducing a $C$-dependent bias that does not cancel when $C_{\mathrm{Joint}} \neq C_{\mathrm{Data}}$. Under Proposition~\ref{prop:app_bell_subsys}, however, the identity Pauli $I_A$ is unattenuated ($a_I = 1$) while every non-identity Pauli $P$ with support $S(P)$ is scaled by $a_P = \prod_{k \in S(P)}(1 - \eta_k)$ and multiplied uniformly by $1 - \epsilon$ under both joint and data-only noise. Consequently, $K_{\mathrm{obs}} := C(Q_{\mathrm{obs}} - 1/D_A) = \sum_s \sum_{P \neq I} a_P \|B_{s,P}\|_2^2$ remains invariant between joint and data-only noise and scales by $(1 - \epsilon)^2$ relative to the pre-injection baseline (Proposition~\ref{prop:app_bell_subsys}). Deviations from this relation on real hardware arise from non-unital readout asymmetry, ancilla readout errors that distort $C$, temporal drift, or copy mismatch varying between arms.

Second, when twin copies experience slightly different physical noise channels producing states $\rho_s^{(A)}$ and $\rho_s^{(B)}$, transversal Bell-SWAP measures the cross-copy overlap rather than single-copy purity (Proposition~\ref{prop:app_swap_mismatch}):
\begin{equation}
\begin{aligned}
  \Tr\!\big(\rho_s^{(A)}\rho_s^{(B)}\big)
  &= \tfrac{1}{2}\Big[\Tr\!\big((\rho_s^{(A)})^2\big) + \Tr\!\big((\rho_s^{(B)})^2\big)\Big] \\
  &\quad - \tfrac{1}{2}\big\|\rho_s^{(A)} - \rho_s^{(B)}\big\|_2^2.
\end{aligned}
  \label{eq:swap_mismatch_main}
\end{equation}
Copy mismatch therefore acts as a one-sided downward shift relative to the mean single-copy purity.

\subsection{Branch-resolved overlap and two-copy amplification}

\begin{figure*}
  \includegraphics[width=\textwidth]{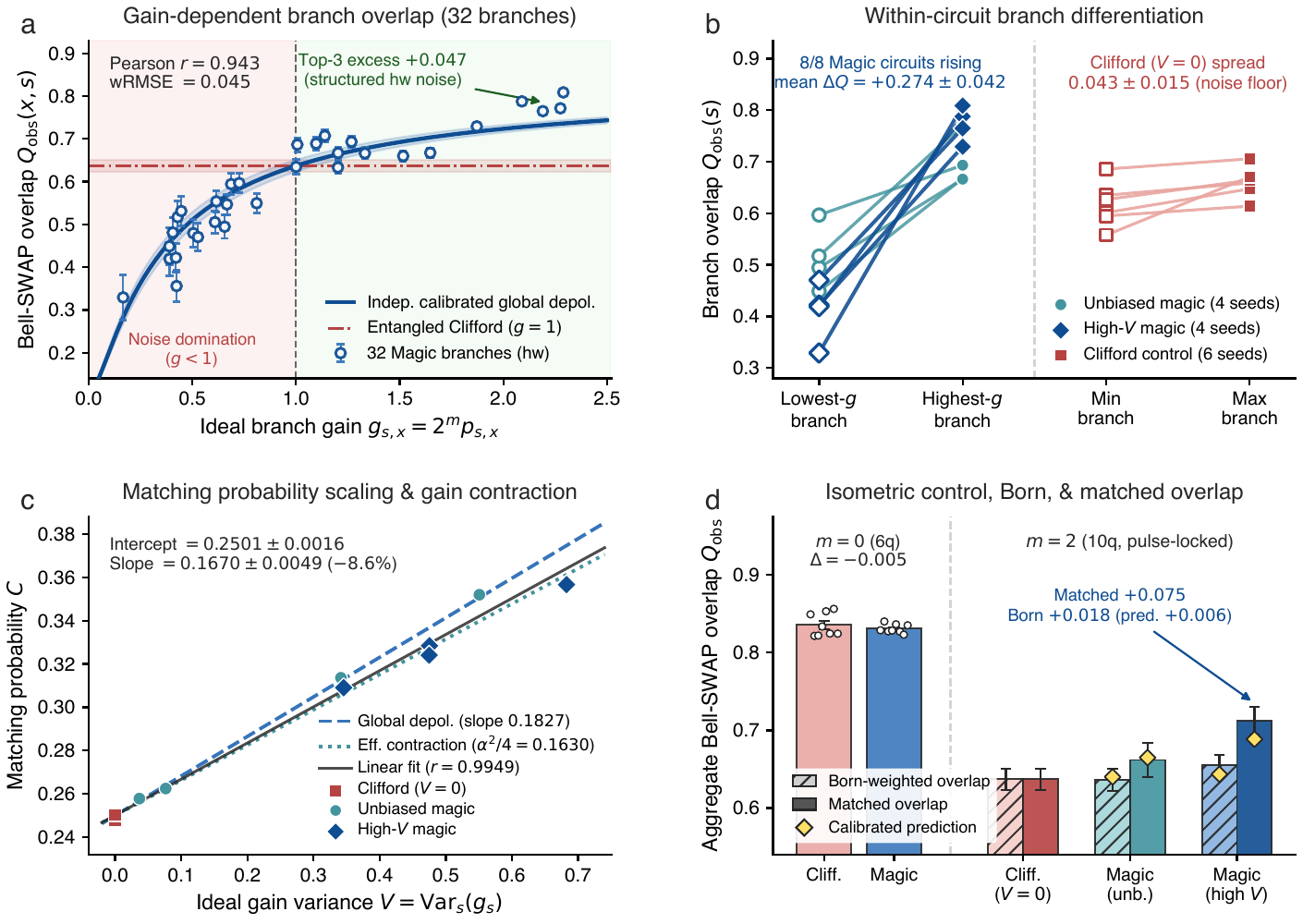}
  \caption{\label{fig:2}\textbf{Bell-SWAP overlap increases with branch gain on superconducting hardware.}
  \textbf{a}, Branch-resolved Bell-SWAP overlap $Q_{\mathrm{obs}}(x, s)$ versus ideal branch gain $g_{s,x}$ across 32 Pauli-twirled Magic branches ($n = 3, m = 2, d = 5$; 4 branches per circuit across 8 seeds), compared with the flat Clifford baseline ($g = 1$, red dash-dotted line) and the calibrated global-depolarizing curve from Eq.~\eqref{eq:two_factor_main} (solid blue curve with propagated $\pm 1\sigma$ calibration band). Error bars denote shot standard errors.
  \textbf{b}, Within-circuit branch differentiation computed from the same shots: the highest-gain branch (filled markers) exceeds the lowest-gain branch (open markers) in all $8/8$ Magic circuits (mean contrast $+0.274$), compared with the residual branch spread ($0.043$) of six flat Clifford controls ($V = 0$).
  \textbf{c}, Matching probability $C$ versus ideal gain variance $V$ across all 14 seeds, comparing the linear regression (solid line) with uniform global depolarization (dashed) and effective ancilla-gain contraction ($\alpha^2/4 = 0.163$, dotted).
  \textbf{d}, Isometric control ($m = 0$) alongside compressed ($m = 2$) Born-weighted (hatched) and matched (solid) Bell-SWAP overlaps, with calibrated theoretical predictions (gold diamonds) and cross-seed standard error bars.}
\end{figure*}

To examine branch-resolved filtering under intrinsic processor decoherence, we compare pulse-locked isometric ($m = 0$, $n = 3$) and compressed ($m = 2$, $n = 3$) brickwork circuits (Fig.~\ref{fig:2} and Tables~\ref{tab:app_purification_summary}--\ref{tab:app_purification_seeds}). Calibration fits no parameters to compressed non-Clifford data: sixteen isometric seeds establish no detectable Clifford--Magic offset ($Q_{\mathrm{Cliff}} = 0.836$ versus $Q_{\mathrm{Magic}} = 0.831$; Fig.~\ref{fig:2}d), fixing $P_{\mathrm{post}} = 0.833$, while six full-support entangled compressed Clifford seeds ($g_s = 1$, $Q_{\mathrm{Cliff}} = 0.637$) determine an effective pre-projection noise rate $\epsilon_{\mathrm{pre}} = 0.145$ under Eq.~\eqref{eq:two_factor_main}. Four unbiased Magic circuits on fixed input $\ket{0}^{\otimes 5}$ and four independent Magic circuits on the classically pre-selected high-variance input $x^* = \arg\max_x V(x)$ are then executed on the identical gate schedule.

Comparing the highest- and lowest-gain branches within each circuit isolates branch filtering directly from circuit-to-circuit variation (Fig.~\ref{fig:2}b). In all eight Magic circuits, the highest-gain branch exhibits a larger Bell-SWAP overlap than the lowest-gain branch, with a mean contrast of $+0.274$ (reaching $+0.480$ in the highest-variance circuit), compared with a residual noise floor of $0.043$ across the four equal-gain branches of the six flat Clifford controls. An independent untwirled experiment probing ten inputs through a fixed 10-qubit Magic unitary on disjoint physical qubits reproduces the same monotonic ordering across all ten inputs (Appendix~\ref{app:diagnostics}, Fig.~\ref{fig:app_replication}a). Across all 32 Pauli-twirled branches ($g \in [0.166, 2.289]$; Fig.~\ref{fig:2}a), the measured overlaps closely track the independently calibrated noise-gain curve of Eq.~\eqref{eq:two_factor_main} ($r = 0.943$).

Evaluating Born-weighted and matched overlaps from the same raw counts exposes the quadratic amplification of Eq.~\eqref{eq:matched_main} (Fig.~\ref{fig:2}d). At $\epsilon_{\mathrm{pre}} = 0.145$, the Born-weighted purity lift predicted by Eq.~\eqref{eq:jensen_main} is small ($+0.006$ for the high-$V$ group), sitting below cross-seed variation; accordingly, the measured Born-weighted overlap ($0.655$ versus Clifford $0.637$) does not resolve a Born-weighted elevation at this noise strength. Under matched weighting, however, Eq.~\eqref{eq:matched_main} predicts an approximately eightfold larger response ($+0.052$). On hardware, matched overlap grows with $V$ across the 14 seeds, reaching $0.712$ in the high-$V$ Magic group ($+0.075$ above flat Clifford), while every Magic circuit displays a positive matching shift $D_i = Q_{\mathrm{match}, i} - Q_{\mathrm{Born}, i}$ (mean $+0.041$, versus $-5 \times 10^{-5}$ for Clifford). Simultaneously, increasing $C$ from $0.249$ (Clifford) to $0.330$ (high-$V$ Magic) reduces the average number of circuit trials per matched sample from $4.01$ to $3.03$ ($-24.4\%$).

Two systematic residuals mark where real processor noise departs from uniform global depolarization. First, the matching probability $C$ scales linearly with $V$ from an intercept of $0.250$, but with a slope ($0.167$) attenuated by $8.6\%$ relative to the global-depolarizing prediction ($0.183$; Fig.~\ref{fig:2}c). Direct inspection of observed ancilla marginals accounts for this attenuation: late ancilla errors contract the measured gains linearly as $g_{\mathrm{meas}} = 0.193 + \alpha g_{\mathrm{exact}}$ with $\alpha = 0.808$, predicting a contracted slope $\alpha^2/4 = 0.163$ in quantitative agreement with the measured rate (Theorem~\ref{thm:app_stability}(3)). Second, while the three lowest-gain branches agree closely with Eq.~\eqref{eq:two_factor_main} ($0.399$ versus $0.400$), the three highest-gain branches sit $+0.047$ above the curve ($0.782$ versus $0.735$; Fig.~\ref{fig:2}a). Because uniform gate-by-gate depolarizing simulations of the same circuits produce a negative high-gain residual ($-0.024$; Appendix~\ref{app:protocols}), this positive excess indicates structured hardware noise---such as non-unital relaxation or spatially correlated errors---beyond uniform depolarization. Complete seed-level estimates, confidence intervals, and hypothesis tests appear in Tables~\ref{tab:app_purification_summary}, \ref{tab:app_purification_seeds}, and~\ref{tab:app_stats_summary}.

\subsection{Noise-location trade-off and equal-variance comparison}

\begin{figure*}
  \includegraphics[width=\textwidth]{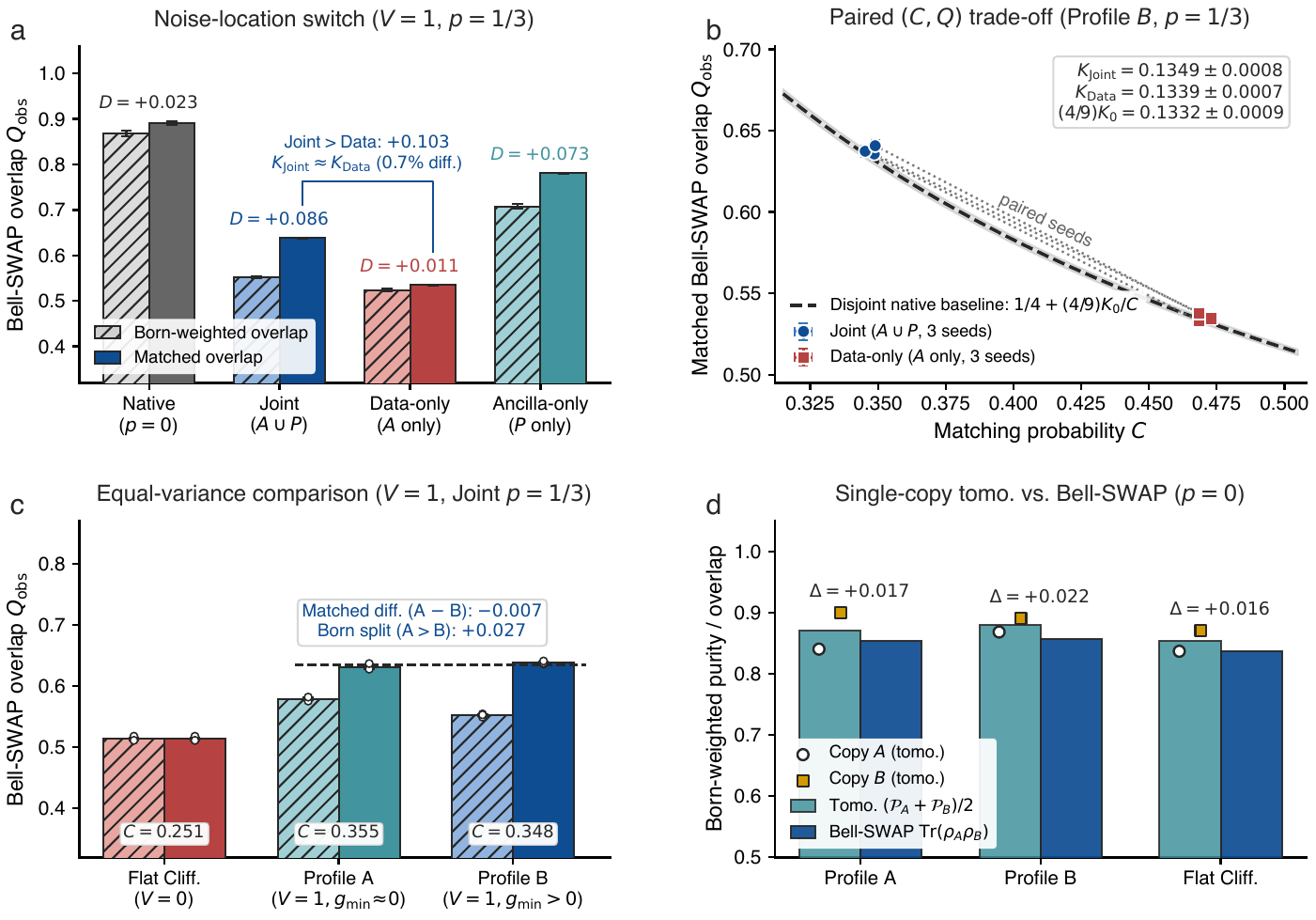}
  \caption{\label{fig:3}\textbf{Joint noise raises matched overlap at a lower matching probability.}
  \textbf{a}, Noise-location comparison on identical Profile~$B$ circuits ($V = 1$, 3 seeds, $n = 2, m = 2, d = 4$) under native ($p = 0$) versus $p = 1/3$ depolarization on all four qubits (Joint), data qubits only (Data-only), or ancillas only (Ancilla-only), showing Born-weighted (hatched) and matched (solid) Bell-SWAP overlaps and within-channel shift $D = Q_{\mathrm{match}} - Q_{\mathrm{Born}}$. Both matched overlap ($0.638$ versus $0.535$) and $D$ ($+0.086$ versus $+0.011$) are higher under joint noise than under Data-only noise. Error bars denote cross-seed standard errors.
  \textbf{b}, Paired $(C, Q)$ trade-off for the three Profile~$B$ circuit seeds under Joint (blue circles) and Data-only (red squares) noise (dotted segments connect shared seeds; point error bars show single-seed shot SE). The dashed curve plots $Q = 1/4 + (4/9)K_0/C$ using the three-seed mean $K_0 = 0.2996 \pm 0.0020$ measured on the disjoint native circuits (no fit to Joint or Data-only points), with the shaded band propagating only the cross-seed standard error of $K_0$.
  \textbf{c}, Equal-variance comparison under Joint $p = 1/3$ noise across flat Clifford ($V = 0$), Profile~$A$ ($V = 1$, $g_{\min} < 10^{-6}$), and Profile~$B$ ($V = 1$, $g_{\min} = 0.423$; white dots mark individual seeds; badges report $C$). Profile~$A$ exceeds Profile~$B$ in Born-weighted overlap ($+0.027$), while their matched overlaps ($0.631$ versus $0.638$) and matching probabilities ($0.355$ versus $0.348$) remain closely aligned.
  \textbf{d}, Parallel 9-basis single-copy Pauli tomography on Copy~$A$ (open circles) and Copy~$B$ (gold squares) versus Born-weighted Bell-SWAP overlap for one representative seed per profile at $p = 0$.}
\end{figure*}

To isolate the role of noise location and higher gain moments under controlled depolarizing injection, we embed two $n = 2, m = 2$ copies symmetrically on an 8-qubit native chain and implement ideal independent two-copy depolarizing product schedules $\mathcal{E}_{p, R} \otimes \mathcal{E}_{p, R}$ at $p = 1/3$ across register locations $R \in \{A \cup P, A, P\}$ using disjoint circuits per arm and no extra two-qubit gates (Fig.~\ref{fig:3} and Tables~\ref{tab:app_mechanism_suite}--\ref{tab:app_mechanism_seeds}; full-density-matrix versus specified-observable exactness scopes are detailed in Appendix~\ref{app:protocols}). Three independent circuit seeds each synthesize unit-variance profiles targeting $g_A = (0, 0, 2, 2)$ (realizing near-zero $g_{\min} \approx 6\text{--}8 \times 10^{-7} \ll p$) and $g_B = (1 + \sqrt{3}, 1 - 1/\sqrt{3}, 1 - 1/\sqrt{3}, 1 - 1/\sqrt{3})$ ($g_{\min} = 0.423$) with matched output single-qubit purity $\overline{\Tr(\rho_q^2)} = 0.600$, alongside three flat entangled Clifford controls ($V = 0$).

We tested the cross-channel trade-off of Eq.~\eqref{eq:hyperbolic_main} on the three Profile~$B$ circuit seeds (Fig.~\ref{fig:3}a--b); this experiment measures matching probabilities and conditional overlaps directly rather than reconstructing the unconditional reduced states of Eq.~\eqref{eq:intro_marg_equiv} at $p = 1/3$. Under joint depolarization at $p = 1/3$, the matched Bell-SWAP overlap reaches $0.638$ at matching probability $C = 0.348$, with within-channel shift $D = +0.086$ and within-seed branch contrast $+0.333$. Shifting the same depolarizing strength exclusively to the data register leaves ancilla fluctuations intact ($C = 0.470$, observed variance $0.880$ versus native $0.867$), yet lowers the matched overlap by $0.103$ to $0.535$ and suppresses within-seed branch contrast to $+0.020$. Simultaneously, $D$ contracts from $+0.086$ to $+0.0115$, in close agreement with the mixed-state contraction law $D_{\mathrm{Data}} = \frac{4}{9}D_{\mathrm{Native}} = 0.0104$ predicted by Eq.~\eqref{eq:data_only_mixed_main} for a common pre-injection noisy state.

Plotting the three paired Profile~$B$ seeds in the $(C, Q)$ plane illustrates how the noise-location invariant governs this trade-off (Fig.~\ref{fig:3}b). Across both channels, $K_{\mathrm{obs}} = C(Q_{\mathrm{obs}} - 1/4)$ remains closely aligned ($K_{\mathrm{Joint}} = 0.1349$ versus $K_{\mathrm{Data}} = 0.1339$, differing by $0.7\%$). Relative to the disjoint native baseline ($K_0 = 0.2996$), the mean per-seed contraction ratios are $0.450$ for Joint noise and $0.447$ for Data-only noise, both tracking $(1 - 1/3)^2 = 4/9 \approx 0.444$ within $1.3\%$. Because the experiment comprises three seeds executed in interleaved waves, it neither proves exact equality of $K_{\mathrm{obs}}$ nor isolates whether the $+1.3\%$ joint-arm excess arises from temporal drift, readout asymmetry, or non-unital evolution of layer-0 white noise relative to final-layer Pauli injection (Appendix~\ref{app:protocols}). Under ancilla-only depolarization on Profile~$B$, observed gain variance contracts from $0.867$ to $0.398$ (ratio $0.459$ versus $4/9$, Theorem~\ref{thm:app_stability}(3)), yielding a matching probability comparable to joint noise ($C = 0.351$ versus $0.348$) while preserving a higher matched overlap ($0.781$) and positive $D = +0.073$.

Comparing flat Clifford ($V = 0$), Profile~$A$ ($V = 1$, $g_{\min} < 10^{-6}$), and Profile~$B$ ($V = 1$, $g_{\min} = 0.423$) under joint $p = 1/3$ noise separates the statistical information retained by Born-weighted and matched measurements (Fig.~\ref{fig:3}c). Both unit-variance profiles sit well above flat Clifford ($0.513$) in Born-weighted and matched overlap. Between the two equal-variance profiles, however, Profile~$A$ exhibits the larger Born-weighted overlap ($0.579$ versus $0.552$, $+0.027$), whereas Profile~$B$ displays the larger within-channel matching shift ($D = +0.086$ versus $+0.052$). This single-point comparison at $p = 1/3$ probes finite-noise separation between near-zero and positive support (Theorem~\ref{thm:app_isovar}); testing the $\epsilon \to 0^+$ asymptotic scaling of Theorem~\ref{thm:app_asymptotic} would require sweeping noise strength. Under matched weighting, both profiles sit well above Clifford ($+0.117$ and $+0.125$) while remaining closely aligned with one another in matched overlap ($0.631$ versus $0.638$), matching probability ($0.355$ versus $0.348$, showing a small $+0.007$ hardware offset), and invariant $K_{\mathrm{obs}}$ ($0.1350$ versus $0.1349$, differing by $0.12\%$). Full per-seed estimates, confidence intervals, and equivalence tests are compiled in Tables~\ref{tab:app_mechanism_suite}, \ref{tab:app_mechanism_seeds}, and~\ref{tab:app_stats_summary}.

\subsection{Single-copy tomographic consistency at $p = 0$}

To compare Bell-SWAP overlap directly against single-copy purity on the same eight physical qubits [Eq.~\eqref{eq:swap_mismatch_main}], we executed Copy~$A$ and Copy~$B$ simultaneously without Bell entangling gates across all nine two-qubit Pauli bases at $p = 0$ on one representative seed per profile (Fig.~\ref{fig:3}d). In all three cases, the measured Born-weighted Bell-SWAP overlap lies $0.016\text{--}0.022$ below the mean single-copy tomographic purity $(\Pur_A + \Pur_B)/2$: $0.854$ versus $0.870$ on Profile~$A$, $0.857$ versus $0.879$ on Profile~$B$, and $0.837$ versus $0.853$ on flat Clifford (mean difference $+0.018$), consistent in sign with the one-sided mismatch bound of Eq.~\eqref{eq:swap_mismatch_main}. Because this check covers one seed per profile at $p = 0$ using distinct readout circuits, it neither bounds copy mismatch independently at $p = 1/3$ nor separates readout error from spatial copy asymmetry ($\Pur_B - \Pur_A \in [0.022, 0.060]$).

\section{Branch Fluctuations at Finite Circuit Depth}

Whether branch-probability fluctuations survive beyond few-qubit registers depends on circuit depth. Under global Haar-random scrambling across all $n + m$ qubits, concentration of measure suppresses the typical gain variance exponentially with $n$ (Theorem~\ref{thm:app_scaling}):
\begin{equation}
  V_{\mathrm{Haar}}(n, m) = \frac{2^m - 1}{2^{n+m} + 1} \;<\; 2^{-n}.
  \label{eq:haar_conc_main}
\end{equation}
In a depth-$d$ local brickwork circuit on an $N = n + m$ chain with boundary ancillas $P$, however, every gate outside the backward causal lightcone $\mathcal{L}_P(d)$ commutes past $\bra{s}_P$ and cancels from the ancilla probability distribution $p_s$. Because $\mathcal{L}_P(d)$ contains $n_{\mathrm{eff}}(d) = O(d)$ physical qubits independent of $n$, any fixed non-degenerate finite-depth local circuit (or circuit ensemble) on $\mathcal{L}_P(d)$ with positive variance $V_{\mathrm{cone}} > 0$ maintains an $n$-independent variance $V_{\mathrm{cone}}(n, m, d) = V(n_{\mathrm{eff}}(d), m, d)$ as $n$ increases. Whenever $V_{\mathrm{cone}} \ge V_{\mathrm{Haar}}(n_{\mathrm{eff}}(d), m)$,
\begin{equation}
  \frac{V_{\mathrm{cone}}(n, m, d)}{V_{\mathrm{Haar}}(n, m)} \;\ge\; 2^{\,n - n_{\mathrm{eff}}(d) - 1}.
  \label{eq:lightcone_main}
\end{equation}
Any trace-preserving local error channel acting exclusively on qubits outside $\mathcal{L}_P(d)$ likewise cancels from $p_s$ and $V$, whereas physical qubits outside $\mathcal{L}_P(d)$ inside $\rho_{A|s}$ still decohere (Theorem~\ref{thm:app_scaling}).

\begin{figure*}
  \includegraphics[width=\textwidth]{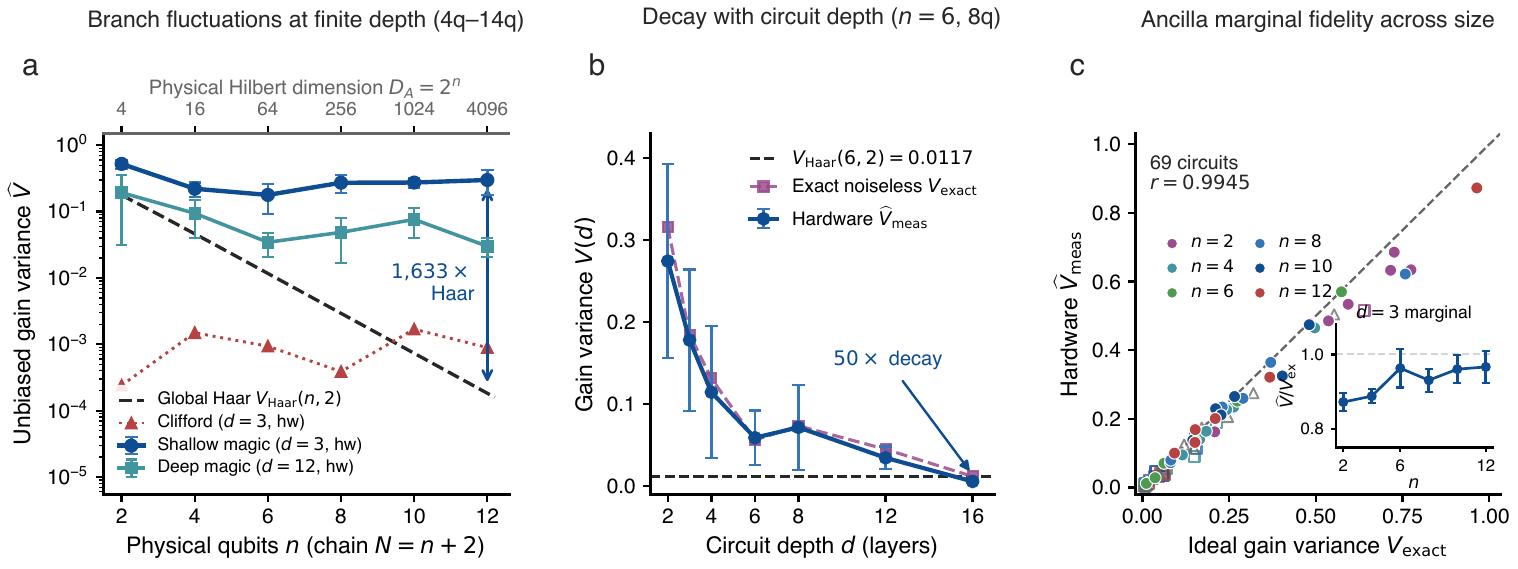}
  \caption{\label{fig:4}\textbf{Branch fluctuations persist at fixed depth up to 14 qubits.}
  \textbf{a}, Unbiased finite-shot gain variance $\widehat{V}$ versus physical qubit count $n \in \{2, 4, 6, 8, 10, 12\}$ ($N = n + 2 = 4\text{--}14$ qubits, $D_A = 4\text{--}4096$) on a native 14-qubit linear chain with boundary ancillas $P$. Shallow Magic circuits ($d = 3$, blue circles, 6 seeds per $n$) maintain a plateau reaching $\widehat{V} = 0.299$ at 14 qubits ($1{,}633\times$ above $V_{\mathrm{Haar}}(12, 2)$, dashed line), whereas deep Magic circuits ($d = 12$, teal squares, 3 seeds per $n$) drop tenfold and pulse-locked Clifford controls ($d = 3$, red triangles) remain near zero. Error bars denote cross-seed standard errors.
  \textbf{b}, Decay of gain variance with circuit depth at $n = 6, m = 2$ ($d \in \{2 \dots 16\}$) alongside noiseless theory (violet squares), falling $50\times$ toward the global Haar value.
  \textbf{c}, Measured $\widehat{V}_{\mathrm{meas}}$ versus ideal $V_{\mathrm{exact}}$ across all 69 unbiased Magic circuits in \textbf{a} and \textbf{b} ($r = 0.995$). Inset: ratio $\widehat{V}_{\mathrm{meas}}/V_{\mathrm{exact}}$ at $d = 3$ remains near $0.930$ from 4 to 14 qubits as active two-qubit gates quadruple.}
\end{figure*}

We measure the ancilla branch variance on a native 14-qubit linear chain ($N = 4 \dots 14$, $m = 2$; Fig.~\ref{fig:4} and Table~\ref{tab:app_lightcone_scaling}) using the unbiased finite-shot U-statistic estimator $\widehat{V}$ (Appendix~\ref{app:protocols}). Shallow $d = 3$ unbiased Magic circuits maintain a flat plateau reaching $\widehat{V} = 0.299$ at $n = 12$ ($1{,}633\times$ above $V_{\mathrm{Haar}}(12, 2) = 1.83 \times 10^{-4}$), whereas deep $d = 12$ Magic circuits drop tenfold to $0.030$ and pulse-locked Clifford circuits stay below $0.0017$ (Fig.~\ref{fig:4}a). Sweeping depth from $d = 2$ to $d = 16$ at $n = 6$ traces a $50\times$ decay toward the global Haar baseline (Fig.~\ref{fig:4}b). Across all 69 unbiased Magic circuits, measured variance tracks ideal values closely ($r = 0.995$), and the mean $d = 3$ ratio $\widehat{V}_{\mathrm{meas}}/V_{\mathrm{exact}} = 0.930$ remains stable from 4 to 14 qubits even as the active two-qubit gate count quadruples (Fig.~\ref{fig:4}c), consistent with outside-lightcone marginal error cancellation. These measurements directly probe ancilla branch fluctuations without independently sweeping noise outside the lightcone or measuring 14-qubit conditional state purity, which remains an open experimental step.

Averaging branch fluctuations over an orthonormal input basis also links mean gain variance to the pairwise distinguishability geometry of overcomplete projected ensembles (Theorem~\ref{thm:app_welch}). Specifically, raising the input-averaged variance $\E_x[V_{\mathrm{out}}^{(x)}]$ reduces the double-averaged weighted off-diagonal overlap mass $\overline{W}_{\mathrm{off}} = D_P - 1 - \E_x[V_{\mathrm{out}}^{(x)}]$, though this relation constrains weighted averages rather than bounding the worst single input pair, and concavity of $W_{\mathrm{match}}^2(V)$ precludes inferring higher mean matched purity solely from higher mean variance. Companion hardware characterizations of targeted pairwise overlap delocalization, finite-depth margins, geometric packing bounds~\cite{buhrman2001quantum,sekatski2026bottleneck}, and subsystem dimension checks are presented in Appendix~\ref{app:diagnostics} (Figs.~\ref{fig:app_packing}--\ref{fig:app_dimension}).

\section{Discussion}

The increase in Born-averaged conditional purity leaves the mean target-state fidelity unchanged at $1 - \epsilon_{\mathrm{pre}} + \epsilon_{\mathrm{pre}}/D_A$. Enhancing conditional purity above the flat-gain baseline does not recover quantum information erased by decoherence; it concentrates coherence into higher-probability branches at the expense of lower-probability outcomes. In our 10-qubit pulse-locked hardware comparison, the high-$V$ circuits required $24.4\%$ fewer circuit trials per matched sample than the flat Clifford controls alongside higher matched overlap, consistent with the joint-depolarizing model when $V$ increases at fixed noise. Whether this matched-sample efficiency yields a net sample-complexity advantage in downstream multi-copy protocols---such as virtual distillation~\cite{huggins2021virtual,koczor2021exponential} or purity-sensitive learning~\cite{huang2022quantum}---requires evaluating estimator bias, variance, and total sample cost for a fixed target observable.

The reduced density matrix of the output register does not determine how a projected ensemble responds to decoherence. Joint and data-only depolarization generate the same unconditional reduced state $\rho_A$, yet produce different matched purities and matching probabilities linked by the noise-location invariant $K = C(Q - D_A^{-1})$. Separately, for the four-qubit pure state of Eq.~\eqref{eq:app_3sign_state}, joint and ancilla-only depolarization give the same record probabilities but opposite-sign two-copy purity shifts, while their unconditional output states differ. Correlations between measurement outcomes and conditional states therefore carry physical information that is lost upon tracing out the ancilla register~\cite{ippoliti2023dynamical,yu2025mixed,loio2025magic,yan2026projected,yu2026mixed,anzai2026trajectory}.

For pure inputs under global depolarization at fixed dimension and noise strength, the matching probability $C$ and matched purity $Q$ depend on the branch-gain distribution solely through its variance $V$, whereas Born-averaged purity retains sensitivity to higher moments and low-gain branch support. Other two-copy or multi-copy measurements may still extract higher-order features of the projected ensemble, and for general mixed inputs $Q$ also depends on within-branch mixedness.

Finally, the resource cost of conditional purification depends on which physical parameter is varied: increasing $V$ at fixed joint noise raises matched purity and matching probability together, whereas shifting noise from data-only to joint at fixed $V$ raises matched purity at the expense of a lower matching probability along $K$. Extending this analysis to general non-unital or spatially correlated noise channels---motivated by the positive high-gain residuals in Fig.~\ref{fig:2}a and the $1.3\%$ contraction residual in Fig.~\ref{fig:3}b---and measuring conditional purity directly in larger finite-depth circuits remain open directions.

\begin{acknowledgments}
We acknowledge the use of IBM superconducting quantum processors in this study. The complete experimental datasets, analysis scripts, and machine-checked formal verification modules are available from the corresponding author upon reasonable request and will be released in a public archival repository upon publication.

\textit{Author contributions.}---Y.Z. and Q.G. conceived the study. Q.G. supervised the project. Y.Z. developed and proved the theory, designed and executed the formal verification and hardware experiments, and analyzed the data. Y.Z. and Q.G. wrote and revised the manuscript.
\end{acknowledgments}

\appendix


\section{Conditional Purification, Noise-Location Response, and Two-Copy Statistics}
\label{app:core}

Let $\Hilb_L = \Hilb_A \otimes \Hilb_P$ denote an $(n+m)$-qubit Hilbert space with physical dimension $D_A = 2^n$, ancilla dimension $D_P = 2^m$, and total dimension $D_L = D_A D_P = 2^{n+m}$. For a unitary evolution $U$ on $\Hilb_L$ and computational-basis ancilla outcome $s \in \{0, \dots, D_P - 1\}$, the normalized non-isometric Kraus map is
\begin{equation}
  V_s = \sqrt{D_P}\,(I_A \otimes \bra{s}_P)\,U : \Hilb_L \to \Hilb_A,
\end{equation}
satisfying $\frac{1}{D_P}\sum_{s=0}^{D_P - 1} V_s^\dagger V_s = I_L$ and $V_s V_s^\dagger = D_P I_A$. For any normalized input $\ket{\psi} \in \Hilb_L$, the ideal branch probability is $p_s(\psi) = \|(I_A \otimes \bra{s}_P)U\ket{\psi}\|^2$, the dimensionless branch gain is $g_s(\psi) = D_P p_s(\psi) = \|V_s\ket{\psi}\|^2 \ge 0$, and whenever $g_s(\psi) > 0$, the conditional pure output is $\ket{\phi_s(\psi)} = V_s\ket{\psi}/\sqrt{g_s(\psi)}$. Normalization enforces exact gain conservation across outcomes:
\begin{equation}
\begin{aligned}
  \frac{1}{D_P}\sum_{s=0}^{D_P - 1} g_s(\psi) &= 1, \\
  V(\psi) := \Var_s(g_s(\psi)) &= \frac{1}{D_P}\sum_{s=0}^{D_P - 1}\big(g_s(\psi) - 1\big)^2 \\
  &= D_P \sum_{s=0}^{D_P - 1} p_s(\psi)^2 - 1.
\end{aligned}
\end{equation}

\subsection{Gain-Dependent Conditional Purity and Normed Local-Noise Stability}

\begin{theorem}[Gain-Dependent Conditional Purity]
\label{thm:app_noisegain}
Let pre-projection global depolarizing noise of strength $\epsilon \in (0, 1)$ act on a pure state $U\ketbra{x}{x}U^\dagger$ prior to projective ancilla measurement, producing $\rho_{\mathrm{pre}} = (1-\epsilon)U\ketbra{x}{x}U^\dagger + \epsilon I_L / D_L$. Post-selecting on outcome $s$ with ideal branch gain $g = D_P p_{s,x} \ge 0$ yields the observed branch probability $p_{\mathrm{obs}}(s) = [(1-\epsilon)g + \epsilon]/D_P$ and conditional state~\cite{gigena2014generalized}
\begin{equation}
\begin{aligned}
  \rho_{s,x} &= w(g)\,\ketbra{\phi_{s,x}}{\phi_{s,x}} + \big(1 - w(g)\big)\frac{I_A}{D_A}, \\
  w(g) &= \frac{(1-\epsilon)g}{(1-\epsilon)g + \epsilon},
\end{aligned}
\end{equation}
where for $g = 0$ the undefined ideal target $\ket{\phi_{s,x}}$ may be extended by any unit vector in $\Hilb_A$ because $w(0) = 0$ leaves $\rho_{s,x} = I_A/D_A$ with fixed fidelity $1/D_A$. Including effective scalar post-projection attenuation $P_{\mathrm{post}} \in (0, 1]$ yields $Q_{\mathrm{phys}}(g) = P_{\mathrm{post}}[w(g)^2 + (1 - w(g)^2)/D_A]$. The following properties hold:
\begin{enumerate}
  \item \emph{Linear SNR scaling:} $\mathrm{SNR}(g) := w(g)/[1 - w(g)] = g\,\mathrm{SNR}(1) = g(1-\epsilon)/\epsilon$.
  \item \emph{Strict monotonicity:} $g \mapsto w(g)$ and $g \mapsto Q_{\mathrm{phys}}(g)$ are strictly increasing on $[0, \infty)$.
  \item \emph{Threshold dichotomy:} $Q_{\mathrm{phys}}(g) > Q_{\mathrm{phys}}(1) \iff g > 1$, and $Q_{\mathrm{phys}}(g) < Q_{\mathrm{phys}}(1) \iff g < 1$.
  \item \emph{Asymptotic bounds:} $Q_{\mathrm{phys}}(0) = P_{\mathrm{post}}/D_A$ and $Q_{\mathrm{phys}}(g) < P_{\mathrm{post}}$ for all finite $g \ge 0$.
\end{enumerate}
\end{theorem}
\begin{proof}
Evaluating $\tilde{\rho}_s = (I_A \otimes \bra{s}_P)\rho_{\mathrm{pre}}(I_A \otimes \ket{s}_P)$ gives
\begin{equation}
  \tilde{\rho}_s = (1-\epsilon)\frac{g}{D_P}\ketbra{\phi_{s,x}}{\phi_{s,x}} + \frac{\epsilon}{D_P}\frac{I_A}{D_A},
\end{equation}
with trace $p_{\mathrm{obs}}(s) = [(1-\epsilon)g + \epsilon]/D_P$. Dividing by $p_{\mathrm{obs}}(s)$ gives $\rho_{s,x}$ with $w(g) = (1-\epsilon)g/[(1-\epsilon)g + \epsilon]$ and $1 - w(g) = \epsilon/[(1-\epsilon)g + \epsilon]$, hence $\mathrm{SNR}(g) = g(1-\epsilon)/\epsilon$. For $g_1 < g_2$,
\begin{equation}
  w(g_2) - w(g_1) = \frac{\epsilon(1-\epsilon)(g_2 - g_1)}{[(1-\epsilon)g_1 + \epsilon][(1-\epsilon)g_2 + \epsilon]} > 0,
\end{equation}
proving strict monotonicity and the threshold equivalence at $g = 1$. Finally, $\Tr(\rho_{s,x}^2) = w(g)^2 + [1 - w(g)^2]/D_A$.
\end{proof}

\begin{theorem}[General Normed Local-Noise Stability and Late-Ancilla Contraction]
\label{thm:app_stability}
Let $\|\cdot\|$ be any operator norm on $\Hilb_A$, and let $X, Y$ be unnormalized positive semidefinite blocks with $E := X - Y$, traces $p = \Tr(X) > 0$ and $q = \Tr(Y) > 0$, branch-probability deviation $\delta := p - q$ obeying $\lvert\delta\rvert < q$, and $\|Y/q\| \le 1$. Then the normalized states $\rho_X = X/p$ and $\rho_Y = Y/q$ obey
\begin{equation}
  \left\|\frac{X}{p} - \frac{Y}{q}\right\| \;\le\; \frac{\|E\| + \lvert\delta\rvert}{q - \lvert\delta\rvert}.
  \label{eq:app_normed_stab}
\end{equation}
In particular, setting $X = \tilde{\rho}_s = \tilde{\rho}_s^{(0)} + \epsilon(\sigma_s - I_A/D_L)$ and $Y = \tilde{\rho}_s^{(0)}$ ($q = p_s^{(0)}$, $\lvert\delta\rvert = \lvert\Tr(E)\rvert < p_s^{(0)}$):
\begin{enumerate}
  \item \emph{Trace-norm bound:} $\|\rho_s - \rho_s^{(0)}\|_1 \le 2\|E\|_1/(p_s^{(0)} - \lvert\delta\rvert)$.
  \item \emph{Hilbert--Schmidt and purity bounds:} Since $\lvert\delta\rvert \le \sqrt{D_A}\|E\|_2$,
  \begin{equation}
    \big\|\rho_s - \rho_s^{(0)}\big\|_2 \le \frac{\|E\|_2 + \lvert\delta\rvert}{p_s^{(0)} - \lvert\delta\rvert} \le \frac{(1 + \sqrt{D_A})\|E\|_2}{p_s^{(0)} - \lvert\delta\rvert},
  \end{equation}
  and $\lvert\Tr(\rho_s^2) - \Tr((\rho_s^{(0)})^2)\rvert \le 2\|\rho_s - \rho_s^{(0)}\|_2$.
  \item \emph{Late ancilla-only depolarizing contraction:} Under symmetric late ancilla depolarization of strength $\eta_3 \in [0, 1)$ prior to readout, observed branch gains contract linearly toward unity,
  \begin{equation}
    g_{\mathrm{obs}}(s) = (1 - \eta_3)g_{\mathrm{pre}}(s) + \eta_3,
  \end{equation}
  preserving mean $1$ and rescaling variance by $(1 - \eta_3)^2$.
\end{enumerate}
\end{theorem}
\begin{proof}
Using $X/p - Y/q = [(X - Y) - (p - q)(Y/q)]/p$, the triangle inequality and $p = q + \delta \ge q - \lvert\delta\rvert > 0$ yield Eq.~\eqref{eq:app_normed_stab}. Part~(1) uses $\lvert\delta\rvert = \lvert\Tr(E)\rvert \le \|E\|_1$; part~(2) uses Cauchy--Schwarz $\lvert\Tr(E)\rvert \le \sqrt{D_A}\|E\|_2$ and $\lvert\Tr(A^2 - B^2)\rvert = \lvert\Tr((A-B)(A+B))\rvert \le \|A-B\|_2(\|A\|_2 + \|B\|_2) \le 2\|A-B\|_2$ for density matrices. Part~(3) follows from $p_{\mathrm{obs}}(s) = (1 - \eta_3)p_{\mathrm{pre}}(s) + \eta_3/D_P$.
\end{proof}

\subsection{Fidelity Invariance, Response Sign, Noise-Location Invariance, and Variance Dependence}

\begin{theorem}[Linear Signal Conservation and Rational Jensen Purification Identity]
\label{thm:app_jensen}
For any branch-gain profile $\{g_s\}_{s=0}^{D_P - 1}$ with $g_s \ge 0$, $\frac{1}{D_P}\sum_{s=0}^{D_P - 1} g_s = 1$, and $\epsilon \in (0, 1)$, let $p_{\mathrm{obs}}(s) = [(1-\epsilon)g_s + \epsilon]/D_P$ and $\overline{\psi}_\epsilon := \sum_{s=0}^{D_P - 1} p_{\mathrm{obs}}(s) w(g_s)^2 = \frac{1}{D_P}\sum_s \psi_\epsilon(g_s)$ with $\psi_\epsilon(g) = (1-\epsilon)^2 g^2/[(1-\epsilon)g + \epsilon]$. Then:
\begin{enumerate}
  \item \emph{Exact linear conservation:} $\E_{\mathrm{Born}}[w(g_s)] = \sum_s p_{\mathrm{obs}}(s) w(g_s) = 1 - \epsilon$, and average linear target-state fidelity is strictly invariant at $\E_{\mathrm{Born}}[\bra{\phi_s}\rho_s\ket{\phi_s}] = 1 - \epsilon + \epsilon/D_A$ (for any unit-vector extension of $\ket{\phi_s}$ on branches with $g_s = 0$).
  \item \emph{Exact Born-variance and rational Jensen identity:}
  \begin{equation}
  \begin{aligned}
    \overline{\psi}_\epsilon - (1-\epsilon)^2
    &= \Var_{\mathrm{Born}}\!\big(w(g_s)\big) \\
    &= \frac{\epsilon^2(1-\epsilon)^2}{D_P}\sum_{s=0}^{D_P - 1}\frac{(g_s - 1)^2}{(1-\epsilon)g_s + \epsilon} \;\ge\; 0,
  \end{aligned}
  \end{equation}
  with equality if and only if $g_s = 1$ for every $s$, yielding Born-averaged purity lift $\Delta Q_{\mathrm{Born}} = P_{\mathrm{post}}(1 - D_A^{-1})\Var_{\mathrm{Born}}(w(g_s))$ under Eq.~\eqref{eq:two_factor_main}.
  \item \emph{Distribution-free TV and two-sided variance bounds:} Letting $\mathrm{TV}(g, 1) := \frac{1}{D_P}\sum_s \lvert g_s - 1\rvert$ and $g_{\max} = \max_s g_s$,
  \begin{equation}
  \begin{aligned}
    \overline{\psi}_\epsilon - (1-\epsilon)^2 &\ge \epsilon^2(1-\epsilon)^2\,\mathrm{TV}(g, 1)^2, \\
    \frac{\epsilon^2(1-\epsilon)^2 V}{(1-\epsilon)g_{\max} + \epsilon} &\le \overline{\psi}_\epsilon - (1-\epsilon)^2 \le \epsilon(1-\epsilon)^2 V.
  \end{aligned}
  \end{equation}
  \item \emph{Tight upper bound in the large-$D_P$ limit:} $\overline{\psi}_\epsilon - (1-\epsilon)^2 \le \epsilon(1-\epsilon) \le 1/4$, approached as $D_P \to \infty$ by single-spike distributions $g = (D_P, 0, \dots, 0)$.
\end{enumerate}
\end{theorem}
\begin{proof}
(1) Pointwise, $p_{\mathrm{obs}}(s) w(g_s) = (1-\epsilon)g_s/D_P$; summing over $s$ gives $1 - \epsilon$, and linearity of $\bra{\phi_s}\rho_s\ket{\phi_s} = w(g_s) + [1 - w(g_s)]/D_A$ gives $1 - \epsilon + \epsilon/D_A$.

(2) Because $\E_{\mathrm{Born}}[w(g_s)] = 1-\epsilon$, $\Var_{\mathrm{Born}}(w(g_s)) = \sum_s p_{\mathrm{obs}}(s) w(g_s)^2 - (1-\epsilon)^2 = \overline{\psi}_\epsilon - (1-\epsilon)^2$. Letting $D = (1-\epsilon)g + \epsilon > 0$,
\begin{equation}
\begin{aligned}
  D\big[\psi_\epsilon(g) &- (1-\epsilon)^2 - (1-\epsilon)^2(1+\epsilon)(g-1)\big] \\
  &= (1-\epsilon)^2\big[g^2 - (1-\epsilon^2)g^2 - 2\epsilon^2 g + \epsilon^2\big] \\
  &= \epsilon^2(1-\epsilon)^2(g - 1)^2.
\end{aligned}
\end{equation}
Averaging over $s$ cancels $\sum_s (g_s - 1) = 0$ identically.

(3) Applying Cauchy--Schwarz to $a_s = \lvert g_s - 1\rvert/\sqrt{(1-\epsilon)g_s + \epsilon}$ and $b_s = \sqrt{(1-\epsilon)g_s + \epsilon}$ (with $\frac{1}{D_P}\sum_s b_s^2 = 1$) yields the TV lower bound; bounding $\epsilon \le (1-\epsilon)g_s + \epsilon \le (1-\epsilon)g_{\max} + \epsilon$ gives the variance bounds.

(4) Since $w(g_s) \in [0, 1]$, $w(g_s)^2 \le w(g_s)$, so $\overline{\psi}_\epsilon \le 1 - \epsilon$, hence $\overline{\psi}_\epsilon - (1-\epsilon)^2 \le \epsilon(1-\epsilon)$.
\end{proof}

\begin{theorem}[Squared-Born Covariance Identity and Sign of the Two-Copy Purification Response]
\label{thm:app_twocopy}
Let $\{p_s\}$ be any normalized branch probability distribution ($\sum_s p_s = 1$, $\sum_s p_s^2 > 0$) and $\{q_s\}$ any branch purity sequence, with Born average $Q_{\mathrm{Born}} = \sum_s p_s q_s$, matching probability $C = \sum_s p_s^2$, and squared-Born two-copy average $Q_{\mathrm{match}} = (\sum_s p_s^2 q_s)/C$~\cite{anzai2026trajectory,yao2026hypothesis}.
\begin{enumerate}
  \item \emph{Exact covariance identity:}
  \begin{equation}
  \begin{aligned}
    Q_{\mathrm{match}} - Q_{\mathrm{Born}}
    &= \frac{\Cov(p_s, q_s)}{C} \\
    &= \frac{\frac{1}{2}\sum_{s, t} p_s p_t (p_s - p_t)(q_s - q_t)}{\sum_s p_s^2},
  \end{aligned}
    \label{eq:app_cov}
  \end{equation}
  where $\Cov(p_s, q_s) := \sum_s p_s^2 q_s - (\sum_s p_s^2)(\sum_s p_s q_s)$ is the Born-weighted covariance between $p_s$ and $q_s$.
  \item \emph{Zero-response regime (pure input under data-only noise):} For a pure initial state (or an ensemble with pure noiseless conditional branches) under data-register-only depolarizing noise $(\mathcal{E}_{A,\epsilon} \otimes \mathcal{I}_P)$, $p_s = g_s/D_P$ is unchanged while every conditional output has identical purity $q_s \equiv (1-\epsilon)^2 + [1-(1-\epsilon)^2]/D_A$, giving $Q_{\mathrm{match}} - Q_{\mathrm{Born}} = 0$ for all $V \ge 0$. (For mixed inputs, see Theorem~\ref{thm:app_hyperbolic}(4).)
  \item \emph{Negative-response regime (negative probability--purity covariance):} Whenever $\Cov(p_s, q_s) < 0$---in particular whenever $(p_s - p_t)(q_s - q_t) \le 0$ for all $(s, t)$ with strict inequality on at least one active pair ($p_s p_t > 0$)---squared-Born matching decreases purity strictly ($Q_{\mathrm{match}} < Q_{\mathrm{Born}}$). Negative ensemble covariance arises in specific dynamical regimes of monitored circuits initialized in maximally mixed states~\cite{anzai2026trajectory} (without requiring pairwise anti-monotonicity across every trajectory pair), and can also be generated analytically on a single pure state solely by moving depolarizing noise to the ancilla register (Corollary~\ref{cor:app_3sign}).
  \item \emph{Positive-response regime and variance dependence (pure input under joint noise):} For a pure initial state (or an ensemble with pure noiseless conditional branches) under pre-projection global depolarizing noise $\epsilon \in (0, 1)$ at fixed $D_P$, both $C$ and the matched coherent purity weight $W_{\mathrm{match}}^2$ depend on $\{g_s\}$ solely through $V = \Var_s(g_s)$,
  \begin{equation}
  \begin{aligned}
    C &= \sum_{s=0}^{D_P - 1} p_{\mathrm{obs}}(s)^2 = \frac{1 + (1-\epsilon)^2 V}{D_P}, \\
    W_{\mathrm{match}}^2 &= \frac{\sum_s p_{\mathrm{obs}}(s)^2 w(g_s)^2}{\sum_s p_{\mathrm{obs}}(s)^2} = \frac{(1-\epsilon)^2(1 + V)}{1 + (1-\epsilon)^2 V},
  \end{aligned}
  \end{equation}
  and $Q_{\mathrm{match}} > Q_{\mathrm{Born}} > Q_{\mathrm{flat}}$ holds for every non-negative gain distribution with $V > 0$ and every $\epsilon \in (0, 1)$ (without requiring $g_{\min} > 0$). For general mixed inputs, $C$ still depends only on $\{p_{\mathrm{obs}}(s)\}$ whereas $Q_{\mathrm{match}}$ also depends on within-branch mixedness.
\end{enumerate}
\end{theorem}
\begin{proof}
(1) Expanding $\sum_{s,t} p_s p_t(p_s - p_t)(q_s - q_t) = 2[(\sum_s p_s^2 q_s)(\sum_t p_t) - (\sum_s p_s^2)(\sum_t p_t q_t)]$ and substituting $\sum_t p_t = 1$ yields Eq.~\eqref{eq:app_cov}.

(2) Setting $q_s \equiv c$ forces $q_s - q_t = 0$ for all $(s, t)$, annihilating Eq.~\eqref{eq:app_cov}.

(3) Every term in the numerator of Eq.~\eqref{eq:app_cov} is $\le 0$, and the active pair is strictly $< 0$, giving $Q_{\mathrm{match}} < Q_{\mathrm{Born}}$.

(4) Using $\frac{1}{D_P}\sum_s g_s = 1$ and $\frac{1}{D_P}\sum_s g_s^2 = 1 + V$, direct expansion yields $C = [1 + (1-\epsilon)^2 V]/D_P$ and $\sum_s p_{\mathrm{obs}}(s)^2 w(g_s)^2 = (1-\epsilon)^2(1 + V)/D_P$, giving $W_{\mathrm{match}}^2$. Setting $p_s = [(1-\epsilon)g_s + \epsilon]/D_P > 0$ and $q_s = w(g_s)^2$, both $p_s$ and $q_s$ are strictly increasing on $g_s \ge 0$, so every term $p_s p_t(p_s - p_t)(q_s - q_t) \ge 0$; since $V > 0$, there exist $s, t$ with $g_s \neq g_t$, making that pair strictly positive and proving $W_{\mathrm{match}}^2 > \overline{\psi}_\epsilon$.
\end{proof}

\begin{corollary}[Single-State Negative, Zero, and Positive Noise-Location Switch]
\label{cor:app_3sign}
On the single 4-qubit pure state ($D_A = D_P = 4$)
\begin{equation}
  \ket{\Psi} = \sqrt{\frac{1}{3}}\ket{00}_A\ket{00}_P + \sqrt{\frac{2}{9}}\ket{11}_A\big(\ket{01}_P + \ket{10}_P + \ket{11}_P\big),
  \label{eq:app_3sign_state}
\end{equation}
with ideal ancilla distribution $p = (\frac{1}{3}, \frac{2}{9}, \frac{2}{9}, \frac{2}{9})$ and fixed depolarizing strength $\epsilon = \frac{1}{3}$, switching solely the physical register subjected to depolarization realizes all three two-copy purity-response signs $D := Q_{\mathrm{match}} - Q_{\mathrm{Born}}$:
\begin{enumerate}
  \item \emph{Data-only ($\mathcal{E}_{A,\epsilon} \otimes \mathcal{I}_P$):} $p_{\mathrm{Data}} = p$, $q_s \equiv \frac{7}{12}$, and $D_{\mathrm{Data}} = 0$.
  \item \emph{Joint ($\mathcal{E}_{AP,\epsilon}$):} $p' = (\frac{11}{36}, \frac{25}{108}, \frac{25}{108}, \frac{25}{108})$, $q' = (\frac{313}{484}, \frac{1393}{2500}, \frac{1393}{2500}, \frac{1393}{2500})$, and
  \begin{equation}
    D_{\mathrm{Joint}} = +\frac{376}{67925} \approx +0.005536 \;>\; 0.
  \end{equation}
  \item \emph{Ancilla-only ($\mathcal{I}_A \otimes \mathcal{E}_{P,\epsilon}$):} same ancilla outcome distribution $p' = (\frac{11}{36}, \frac{25}{108}, \frac{25}{108}, \frac{25}{108})$ as Joint (while altering the unconditional reduced state $\rho_A$), yet $q'' = (\frac{85}{121}, \frac{493}{625}, \frac{493}{625}, \frac{493}{625})$ and
  \begin{equation}
    D_{\mathrm{Ancilla}} = -\frac{1088}{203775} \approx -0.005339 \;<\; 0.
  \end{equation}
\end{enumerate}
\end{corollary}
\begin{proof}
The reduced data state is $\rho_A = \Tr_P\ketbra{\Psi}{\Psi} = \frac{1}{3}\ketbra{00}{00} + \frac{2}{3}\ketbra{11}{11}$. Under Data-only noise, every branch has purity $(1-\epsilon)^2 + [1-(1-\epsilon)^2]/4 = \frac{7}{12}$, giving $D_{\mathrm{Data}} = 0$. Under Joint noise, Eq.~\eqref{eq:noise_gain_main} on $g = (\frac{4}{3}, \frac{8}{9}, \frac{8}{9}, \frac{8}{9})$ yields $p'$ and $q'$, giving $D_{\mathrm{Joint}} = +\frac{376}{67925}$. Under Ancilla-only noise, $\tilde{\rho}_s'' = \frac{2}{3}p_s\ketbra{\phi_s}{\phi_s} + \frac{1}{12}\rho_A$ preserves $p'_s = \Tr(\tilde{\rho}_s'')$; however, mixing with $\rho_A$ leaves the three less probable branches $s \in \{01, 10, 11\}$ at purity $\frac{493}{625} = 0.7888$ while mixing $\ket{00}$ with $2/3$ orthogonal weight, lowering the most probable branch $s = 00$ to $\frac{85}{121} = 0.7025$, inverting $\Cov(p', q'') < 0$ and yielding $D_{\mathrm{Ancilla}} = -\frac{1088}{203775}$.
\end{proof}

\begin{theorem}[Purity and Matching Probability Under Joint and Data-Only Depolarization]
\label{thm:app_hyperbolic}
Let $\rho$ be any (pure or mixed) bipartite state on $\Hilb_A \otimes \Hilb_P$ with unnormalized branch blocks $X_s := (I_A \otimes \bra{s}_P)\rho(I_A \otimes \ket{s}_P)$, branch probabilities $p_s = \Tr(X_s)$, branch purities $q_s = \Tr(X_s^2)/p_s^2$ (for $p_s > 0$), traceless components $B_s := X_s - (p_s/D_A)I_A$, initial matching probability $C_0 = \sum_s p_s^2$, initial matched purity $Q_0 = (\sum_s \Tr(X_s^2))/C_0$, initial within-channel shift $D_0 = Q_0 - Q_{\mathrm{Born}, 0}$, and invariant $K_0 := C_0(Q_0 - 1/D_A)$. Under ideal depolarizing strength $\epsilon \in (0, 1)$, compare Joint depolarization $\mathcal{E}_{AP,\epsilon}(\rho) = (1-\epsilon)\rho + \epsilon I_L/D_L$ against Data-only depolarization $(\mathcal{E}_{A,\epsilon} \otimes \mathcal{I}_P)(\rho) = (1-\epsilon)\rho + \epsilon (I_A/D_A) \otimes \rho_P$:
\begin{enumerate}
  \item \emph{Unconditional marginal equivalence:} Ignoring ancilla outcomes produces the identical reduced state on the physical output register $A$,
  \begin{equation}
    \Tr_P\!\big[\mathcal{E}_{AP,\epsilon}(\rho)\big] \;=\; \mathcal{E}_{A,\epsilon}\!\big(\Tr_P\rho\big),
    \label{eq:app_marg_equiv}
  \end{equation}
  fixing identical unconditional output purity and unconditional fidelity across both channels.
  \item \emph{Invariance of $K = C(Q - 1/D_A)$ under changing noise location:} Both channels scale every traceless branch block identically as $B'_s = (1-\epsilon)B_s$, leaving $K := C(Q - 1/D_A)$ invariant between Joint and Data-only noise at fixed $\rho$, $D_A$, and $\epsilon$, while contracting $K$ by $(1-\epsilon)^2$ relative to $K_0$:
  \begin{equation}
  \begin{aligned}
    K_{\mathrm{Joint}}
    &= C_{\mathrm{Joint}}\!\left(Q_{\mathrm{Joint}} - \frac{1}{D_A}\right)
    = C_{\mathrm{Data}}\!\left(Q_{\mathrm{Data}} - \frac{1}{D_A}\right) \\
    &= K_{\mathrm{Data}} = (1-\epsilon)^2 K_0
    = (1-\epsilon)^2 \sum_{s=0}^{D_P - 1} \|B_s\|_2^2.
  \end{aligned}
    \label{eq:app_hyperbolic}
  \end{equation}
  \item \emph{Mixed-state cross-channel matched-purity dominance:} Whenever $C_0 > 1/D_P$ ($V > 0$), $\sum_s \|B_s\|_2^2 > 0$, and $\epsilon \in (0, 1)$, Joint depolarization strictly contracts $C$ ($C_{\mathrm{Joint}} = (1-\epsilon)^2 C_0 + [1-(1-\epsilon)^2]/D_P < C_0 = C_{\mathrm{Data}}$) and therefore satisfies
  \begin{equation}
  \begin{aligned}
    Q_{\mathrm{Joint}} - Q_{\mathrm{Data}}
    &= (1-\epsilon)^2\Big(\sum_s \|B_s\|_2^2\Big) \\
    &\quad \times \left(\frac{1}{C_{\mathrm{Joint}}} - \frac{1}{C_{\mathrm{Data}}}\right) > 0
  \end{aligned}
  \end{equation}
  for every such pure or mixed state $\rho$. (This cross-channel inequality does not imply $D_{\mathrm{Joint}} > 0$ for arbitrary mixed inputs.)
  \item \emph{Exact Data-only contraction of pre-existing two-copy shift:} Under Data-only depolarization of any mixed state $\rho$, $p_s$ is unchanged while each supported branch purity contracts affinely as $q''_s = (1-\epsilon)^2 q_s + [1 - (1-\epsilon)^2]/D_A$, yielding
  \begin{equation}
    D_{\mathrm{Data}} := Q_{\mathrm{Data}} - Q_{\mathrm{Born,Data}} = (1-\epsilon)^2 D_0.
    \label{eq:app_data_d_contract}
  \end{equation}
\end{enumerate}
\end{theorem}
\begin{proof}
(1) Direct partial trace gives $\Tr_P[\mathcal{E}_{AP,\epsilon}(\rho)] = (1-\epsilon)\rho_A + \epsilon I_A/D_A = \mathcal{E}_{A,\epsilon}(\rho_A)$. (2) Because $\Tr(X_s^2) = \Tr[(B_s + \frac{p_s}{D_A}I_A)^2] = \|B_s\|_2^2 + p_s^2/D_A$ (using $\Tr(B_s) = 0$), summing over $s$ yields $C(Q - 1/D_A) = \sum_s \|B_s\|_2^2$ for any state. Under Joint noise, $X_s' = (1-\epsilon)X_s + \frac{\epsilon}{D_P D_A}I_A$ has trace $p'_s = (1-\epsilon)p_s + \epsilon/D_P$ and traceless part $B'_s = (1-\epsilon)B_s$; under Data-only noise, $X_s'' = (1-\epsilon)X_s + \frac{\epsilon p_s}{D_A}I_A$ has trace $p_s$ and the exact same traceless part $B''_s = (1-\epsilon)B_s$, proving Eq.~\eqref{eq:app_hyperbolic}. (3) Expanding $C_{\mathrm{Joint}} = \sum_s [(1-\epsilon)p_s + \epsilon/D_P]^2 = (1-\epsilon)^2 C_0 + [1-(1-\epsilon)^2]/D_P$ gives $C_{\mathrm{Data}} - C_{\mathrm{Joint}} = [1-(1-\epsilon)^2](C_0 - 1/D_P) > 0$; dividing the positive invariant $(1-\epsilon)^2\sum_s \|B_s\|_2^2$ by $C_{\mathrm{Joint}} < C_{\mathrm{Data}}$ proves $Q_{\mathrm{Joint}} > Q_{\mathrm{Data}}$. (4) For any $p_s > 0$, $q''_s = \Tr((X''_s)^2)/p_s^2 = (1-\epsilon)^2\|B_s\|_2^2/p_s^2 + 1/D_A = (1-\epsilon)^2(q_s - 1/D_A) + 1/D_A$; substituting $q''_s - q''_t = (1-\epsilon)^2(q_s - q_t)$ into Eq.~\eqref{eq:app_cov} at fixed $\{p_s\}$ yields Eq.~\eqref{eq:app_data_d_contract}.
\end{proof}

\begin{theorem}[Pure-State Variance Dependence and Higher-Moment Born Separation]
\label{thm:app_isovar}
For pure initial states (or ensembles with pure noiseless conditional branches) on $D_P$ ancilla outcomes under uniform pre-projection global depolarizing noise $\epsilon \in (0, 1)$, if two non-negative gain distributions $\{g_s^{(1)}\}$ and $\{g_s^{(2)}\}$ share unit mean and identical variance $V(g^{(1)}) = V(g^{(2)})$, then their two-copy matching probabilities and matched purity weights are identical ($C^{(1)} = C^{(2)}$, $W_{\mathrm{match}}^{2,(1)} = W_{\mathrm{match}}^{2,(2)}$), independent of third- and higher-order moments. By contrast, Born-averaged purity retains higher-moment sensitivity: at $D_P = 4$ and $V = 1$, the zero-gain profile $g_A = (0, 0, 2, 2)$ and positive-support profile $g_B = (1 + \sqrt{3}, 1 - 1/\sqrt{3}, 1 - 1/\sqrt{3}, 1 - 1/\sqrt{3})$ satisfy $V(g_A) = V(g_B) = 1$, identical $(C, Q)$, and strictly separated Born-averaged purities
\begin{equation}
  Q_{\mathrm{Born}}(g_A) \;>\; Q_{\mathrm{Born}}(g_B) \qquad \forall\,\epsilon \in (0, 1).
\end{equation}
\end{theorem}
\begin{proof}
Two-copy invariance is immediate from Theorem~\ref{thm:app_twocopy}(4). For $g_A$ and $g_B$ with $r = \sqrt{3}$ ($r^2 = 3$) and $t = 1 - \epsilon \in (0, 1)$, direct summation verifies $\sum g_A = \sum g_B = 4$ and $V(g_A) = V(g_B) = 1$. Evaluating the rational sum in Theorem~\ref{thm:app_jensen}(2) yields
\begin{equation}
\begin{aligned}
  S(g_A) &= \frac{2}{\epsilon} + \frac{2}{2-\epsilon} = \frac{4}{1 - t^2}, \\
  S(g_B) &= \frac{3}{1 + tr} + \frac{1}{1 - t/r} = \frac{4r}{r(1 - t^2) + 2t} < \frac{4}{1 - t^2},
\end{aligned}
\end{equation}
since $2t > 0$ for every $\epsilon \in (0, 1)$, establishing $Q_{\mathrm{Born}}(g_A) > Q_{\mathrm{Born}}(g_B)$ identically.
\end{proof}

\begin{proposition}[Twin-Copy SWAP Mismatch One-Sided Bound]
\label{prop:app_swap_mismatch}
For any two conditional physical states $\rho_s^{(A)}$ and $\rho_s^{(B)}$ realized on twin copies under potentially distinct hardware noise channels, the transversal SWAP expectation satisfies the exact Hilbert--Schmidt polarization identity
\begin{equation}
\begin{aligned}
  \Tr\!\big(\rho_s^{(A)}\rho_s^{(B)}\big)
  &= \tfrac{1}{2}\Big[\Tr\!\big((\rho_s^{(A)})^2\big) + \Tr\!\big((\rho_s^{(B)})^2\big)\Big] \\
  &\quad - \tfrac{1}{2}\big\|\rho_s^{(A)} - \rho_s^{(B)}\big\|_2^2 \\
  &\le \tfrac{1}{2}\Big[\Tr\!\big((\rho_s^{(A)})^2\big) + \Tr\!\big((\rho_s^{(B)})^2\big)\Big].
\end{aligned}
  \label{eq:app_swap_mismatch}
\end{equation}
\end{proposition}
\begin{proof}
Expanding $\rho_s^{(A)}, \rho_s^{(B)}$ in any orthonormal Hermitian basis with real coordinates $x_k, y_k$ gives $\sum_k x_k y_k = \frac{1}{2}\sum_k (x_k^2 + y_k^2) - \frac{1}{2}\sum_k (x_k - y_k)^2 \le \frac{1}{2}\sum_k (x_k^2 + y_k^2)$.
\end{proof}

\subsection{Noise Domination in Low-Probability Branches and High-Gain Markov Bounds}

\begin{theorem}[Noise Domination in Low-Probability Branches]
\label{thm:app_censoring}
For any branch gain $g \ge 0$ and $\epsilon \in (0, 1)$, the post-selected noisy state $\rho_s$ of Theorem~\ref{thm:app_noisegain} satisfies
\begin{equation}
\begin{aligned}
  D_{\mathrm{tr}}\!\left(\rho_s, \frac{I_A}{D_A}\right) &= w(g)\!\left(1 - \frac{1}{D_A}\right) \le \frac{(1-\epsilon)g}{\epsilon}, \\
  \Tr(\rho_s^2) - \frac{1}{D_A} &= w(g)^2\!\left(1 - \frac{1}{D_A}\right) \le \left(\frac{(1-\epsilon)g}{\epsilon}\right)^2.
\end{aligned}
\end{equation}
Whenever $g \le \delta\epsilon/(1-\epsilon)$, trace distance to $I_A/D_A$ falls below $\delta$ and excess purity above $1/D_A$ falls quadratically below $\delta^2$.
\end{theorem}
\begin{proof}
Eigenvalues of $\rho_s - I_A/D_A = w(g)(\ketbra{\phi_s}{\phi_s} - I_A/D_A)$ are $w(g)(1 - 1/D_A)$ (multiplicity 1) and $-w(g)/D_A$ (multiplicity $D_A - 1$), giving $D_{\mathrm{tr}} = w(g)(1 - 1/D_A)$. Since $(1-\epsilon)g + \epsilon \ge \epsilon$, $w(g) \le (1-\epsilon)g/\epsilon$.
\end{proof}

\begin{theorem}[High-Gain Branch-Fraction and Input-Averaged Markov Bounds]
\label{thm:app_markov}
Let $\Gamma > 1$; under Theorem~\ref{thm:app_noisegain}, achieving conditional signal weight $w_* \in (1-\epsilon, 1)$ requires threshold gain $\Gamma = \epsilon w_*/[(1-\epsilon)(1 - w_*)] > 1$.
\begin{enumerate}
  \item \emph{Branch-fraction bound (fixed input):} For any fixed input $\ket{\psi}$, $S_\Gamma := \{s : g_s(\psi) \ge \Gamma\}$ obeys $\lvert S_\Gamma\rvert/D_P \le 1/\Gamma$.
  \item \emph{Contrast with physical Born acceptance:} Physical ideal Born acceptance $P_{\mathrm{succ}}(\Gamma) = D_P^{-1}\sum_{s \in S_\Gamma} g_s(\psi)$ differs from $\lvert S_\Gamma\rvert/D_P$ and can reach $P_{\mathrm{succ}} = 1$ for a known input routed deterministically into a single ancilla outcome ($g = (D_P, 0, \dots, 0)$).
  \item \emph{Fixed-branch input-averaged bound (unknown input basis):} For any fixed outcome $s$, $V_s V_s^\dagger = D_P I_A$ enforces $D_L^{-1}\sum_{x=1}^{D_L} g_{s,x} = 1$ across any orthonormal input basis, fixing input-averaged acceptance at $1/D_P$ and bounding $\lvert X_\Gamma^{(s)}\rvert/D_L \le 1/\Gamma$.
\end{enumerate}
\end{theorem}
\begin{proof}
Immediate from Markov's inequality on $\sum_s g_s = D_P$ and $\sum_x g_{s,x} = \Tr(V_s V_s^\dagger) = D_P D_A = D_L$.
\end{proof}

\section{Finite-Depth Scaling, Microscopic Local Noise, and Overcomplete Overlap Geometry}
\label{app:extensions}

\subsection{Finite-Depth Branch Fluctuations and Microscopic Local-Noise Theory}

\begin{theorem}[Large-$n$ Three-Regime Gain-Variance Scaling and Marginal Decoupling]
\label{thm:app_scaling}
Let $D_A = 2^n$, $D_P = 2^m$, and $D_L = 2^{n+m}$.
\begin{enumerate}
  \item \emph{Regime III (Scale-invariant extremal and null subspaces):} For every $n, m \ge 1$, $\ker(V_s)$ has dimension $D_L - D_A$ (fraction $1 - 2^{-m}$) with $g_s = 0$, and an image subspace of dimension $D_A$ attains $g_s = D_P = 2^m$, independent of $n$.
  \item \emph{Regime II (Global Haar concentration):} Over Haar-random $U \sim \mu_{\mathrm{Haar}}(D_L)$,
  \begin{equation}
  \begin{aligned}
    V_{\mathrm{Haar}}(n, m) &= \E_{U \sim \mathrm{Haar}}[V] \\
    &= \frac{D_P - 1}{D_L + 1} = \frac{2^m - 1}{2^{n+m} + 1} < 2^{-n}.
  \end{aligned}
  \end{equation}
  \item \emph{Regime I (Finite-depth ancilla lightcone non-concentration and marginal error cancellation):} For a depth-$d$ local brickwork unitary $U = U_{\mathrm{out}} U_{\mathrm{cone}}$ where $U_{\mathrm{cone}}$ acts on the backward causal lightcone $\mathcal{L}_P(d)$ ($n_{\mathrm{eff}}(d)$ physical qubits plus $P$) and $U_{\mathrm{out}}$ acts on $A_{\mathrm{out}} = A \setminus \mathcal{L}_P(d)$, the ancilla marginal $p_s$ and variance $V$ are strictly invariant under both $U_{\mathrm{out}}$ and any trace-preserving local error channel $\mathcal{E}_{\mathrm{out}}$ on $A_{\mathrm{out}}$. For any fixed non-degenerate finite-depth lightcone circuit with $V_{\mathrm{cone}} \ge V_{\mathrm{Haar}}(n_{\mathrm{eff}}(d), m)$,
  \begin{equation}
    \frac{V_{\mathrm{cone}}(n, m, d)}{V_{\mathrm{Haar}}(n, m)} \;\ge\; 2^{\,n - n_{\mathrm{eff}}(d) - 1}.
  \end{equation}
  \emph{Scope boundary:} $\mathcal{E}_{\mathrm{out}}$ cancels identically in $p_s$ and $V$, whereas physical qubits in $A_{\mathrm{out}}$ inside $\rho_{A|s}$ still decohere under $\mathcal{E}_{\mathrm{out}}$.
\end{enumerate}
\end{theorem}
\begin{proof}
(1) Singular values of $V_s$ are $\sqrt{D_P}$ (multiplicity $D_A$) and $0$ (multiplicity $D_L - D_A$). (2) Symmetric-subspace integration~\cite{mele2024introduction} gives $\E[(\ketbra{\Psi}{\Psi})^{\otimes 2}] = (I + \mathrm{SWAP})/[D_L(D_L + 1)]$, yielding $\E[p_s^2] = (D_A + 1)/[D_P(D_L + 1)]$ and $\E[V] = (D_P - 1)/(D_L + 1) < 2^{-n}$. (3) Writing $A = A_{\mathrm{in}} \cup A_{\mathrm{out}}$, trace preservation $\Tr_{A_{\mathrm{out}}} \circ \mathcal{E}_{\mathrm{out}} = \Tr_{A_{\mathrm{out}}}$ and commutativity of $U_{\mathrm{out}}$ with $\Pi_s$ eliminate both $U_{\mathrm{out}}$ and $\mathcal{E}_{\mathrm{out}}$ from $p_s$, while $\rho_{A|s}$ retains $\mathcal{E}_{\mathrm{out}}$ on $A_{\mathrm{out}}$. The ratio bound follows from $V_{\mathrm{Haar}}(n_{\mathrm{eff}}, m) \ge (2^m - 1)/(2 \cdot 2^{n_{\mathrm{eff}} + m})$ and $V_{\mathrm{Haar}}(n, m) < (2^m - 1)/2^{n+m}$.
\end{proof}

\begin{theorem}[Exact 2-Design Fault-Bias Double Suppression]
\label{thm:app_2design_fault}
For any normalized fault state $\sigma$ of purity $\gamma = \Tr(\sigma^2) \in [1/D_L, 1]$ scrambled by a unitary 2-design $U$ on $\Hilb_L$, the fault ancilla probabilities $q_s = \Tr[(I_A \otimes \ketbra{s}{s}_P)U\sigma U^\dagger]$ obey
\begin{equation}
\begin{aligned}
  \E_{U \sim \text{2-design}}\!\big[D_P\sum_s q_s^2 - 1\big]
  &= \frac{(D_P - 1)(D_L \gamma - 1)}{D_L^2 - 1} \\
  &\le \frac{\gamma}{D_A} = \frac{\gamma}{2^n}.
\end{aligned}
\end{equation}
\end{theorem}
\begin{proof}
Contracting $\E[(U\sigma U^\dagger)^{\otimes 2}] = \frac{D_L - \gamma}{D_L(D_L^2 - 1)}I + \frac{D_L\gamma - 1}{D_L(D_L^2 - 1)}\mathrm{SWAP}$~\cite{mele2024introduction} with $\Pi_s \otimes \Pi_s$ yields $(D_P - 1)(D_L\gamma - 1)/(D_L^2 - 1)$, and $D_A(D_P - 1)(D_L\gamma - 1) - \gamma(D_L^2 - 1) \le 0$.
\end{proof}

\begin{theorem}[Exact Zero-Gain Splitting and Small-Noise Asymptotic Dichotomy]
\label{thm:app_asymptotic}
By Theorem~\ref{thm:app_twocopy}(4), for pure inputs with $V > 0$ and $\epsilon \in (0, 1)$, $\Delta_{\mathrm{match}} > \Delta_{\mathrm{lin}}$, where $\Delta_{\mathrm{match}} = P_{\mathrm{post}}(1 - D_A^{-1})\frac{\epsilon(2-\epsilon)(1-\epsilon)^2 V}{1 + (1-\epsilon)^2 V}$ and $\Delta_{\mathrm{lin}} = P_{\mathrm{post}}(1 - D_A^{-1})(\overline{\psi}_\epsilon - (1-\epsilon)^2)$. Let $Z := \{s : g_s = 0\}$ denote the exact zero-gain branch set. Splitting Theorem~\ref{thm:app_jensen}(2) into active ($s \notin Z$) and zero-gain ($s \in Z$) branches yields the exact decomposition
\begin{equation}
\begin{aligned}
  \frac{\Delta_{\mathrm{lin}}}{P_{\mathrm{post}}(1 - D_A^{-1})}
  &= \frac{\epsilon^2(1-\epsilon)^2}{D_P}\sum_{s \notin Z}\frac{(g_s - 1)^2}{(1-\epsilon)g_s + \epsilon} \\
  &\quad + \frac{\epsilon(1-\epsilon)^2 \lvert Z\rvert}{D_P}.
\end{aligned}
  \label{eq:app_zero_split}
\end{equation}
As $\epsilon \to 0^+$ for a fixed finite gain distribution with $V > 0$:
\begin{enumerate}
  \item \emph{Strictly positive branch support ($g_{\min} > 0$, i.e., $Z = \emptyset$):}
  \begin{equation}
  \begin{aligned}
    \lim_{\epsilon \to 0^+}\frac{\Delta_{\mathrm{lin}}}{\epsilon^2} &= P_{\mathrm{post}}(1 - D_A^{-1})\!\left(\frac{1}{D_P}\sum_{s=0}^{D_P - 1}\frac{1}{g_s} - 1\right) > 0, \\
    \lim_{\epsilon \to 0^+}\frac{\Delta_{\mathrm{match}}}{\epsilon} &= P_{\mathrm{post}}(1 - D_A^{-1})\frac{2V}{1 + V} > 0,
  \end{aligned}
  \end{equation}
  so $\Delta_{\mathrm{lin}} = \Theta(\epsilon^2)$, $\Delta_{\mathrm{match}} = \Theta(\epsilon)$, and $\Delta_{\mathrm{match}}/\Delta_{\mathrm{lin}} = \Theta(1/\epsilon)$ (about $8\times$ at $\epsilon_{\mathrm{pre}} = 0.145, V = 0.495$).
  \item \emph{Exact zero-gain branches present ($Z \neq \emptyset$):} Zero-gain outcomes elevate single-copy scaling to first order in $\epsilon$,
  \begin{equation}
  \begin{aligned}
    \lim_{\epsilon \to 0^+}\frac{\Delta_{\mathrm{lin}}}{\epsilon} &= P_{\mathrm{post}}\!\left(1 - \frac{1}{D_A}\right)\frac{\lvert Z\rvert}{D_P} > 0, \\
    \lim_{\epsilon \to 0^+}\frac{\Delta_{\mathrm{match}}}{\Delta_{\mathrm{lin}}} &= \frac{2 D_P V}{\lvert Z\rvert(1 + V)} = \Theta(1).
  \end{aligned}
  \end{equation}
  For example, $g = (2, 0)$ ($D_P = 2, \lvert Z\rvert = 1, V = 1$) yields $\lim_{\epsilon \to 0^+} \Delta_{\mathrm{match}}/\Delta_{\mathrm{lin}} = 2$, and $g_A = (0, 0, 2, 2)$ ($D_P = 4, \lvert Z\rvert = 2, V = 1$) also yields limit $2$ (contrasting with $g_B$, where $g_{\min} = 1 - 1/\sqrt{3} > 0$ gives $\Theta(1/\epsilon)$ divergence).
\end{enumerate}
\end{theorem}
\begin{proof}
Setting $g_s = 0$ in the $s \in Z$ terms of Theorem~\ref{thm:app_jensen}(2) gives $(0 - 1)^2/\epsilon = 1/\epsilon$, establishing Eq.~\eqref{eq:app_zero_split}. For $Z = \emptyset$, dividing by $\epsilon^2$ and taking $\epsilon \to 0^+$ yields $\frac{1}{D_P}\sum_s (g_s - 1)^2/g_s = \frac{1}{D_P}\sum_s (1/g_s) - 1 > 0$ (strict by Jensen's inequality since $V > 0$). For $\lvert Z\rvert > 0$, dividing by $\epsilon$ sends the $s \notin Z$ sum to $0$ while leaving $\lvert Z\rvert/D_P$. Since $[W_{\mathrm{match}}^2 - (1-\epsilon)^2]/\epsilon \to 2V/(1 + V)$ in both regimes, both ratio limits follow immediately.
\end{proof}

\subsection{Weighted Overlap--Gain Conservation, Pairwise Packing, and Effective Depth Limits}

\begin{theorem}[Welch Frame Inequality, Weighted Conservation, and Double-Averaged Duality]
\label{thm:app_welch}
\leavevmode
\begin{enumerate}
  \item \emph{Unweighted Welch lower bound:} Any $M \ge 2$ unit vectors $\{\ket{\phi_x}\}_{x=1}^M \subset \C^{D_A}$ satisfy $\overline{O}_{\mathrm{off}} \ge (M - D_A)/[D_A(M - 1)]$, with equality iff they form a tight frame~\cite{welch1974lower}.
  \item \emph{Exact per-branch weighted conservation:} For any Kraus map obeying $V_s V_s^\dagger = D_P I_A$ and orthonormal input basis $\{\ket{x}\}_{x=1}^{D_L}$ with $V_{\mathrm{in}}^{(s)} := D_L^{-1}\sum_x (g_{s,x} - 1)^2$,
  \begin{equation}
  \begin{aligned}
    \sum_{x \neq y} g_{s,x} g_{s,y} O_{xy}^{(s)}
    &= D_A D_P^2 - \sum_{x=1}^{D_L} g_{s,x}^2 \\
    &= D_L\!\left(D_P - 1 - V_{\mathrm{in}}^{(s)}\right).
  \end{aligned}
    \label{eq:app_weighted_overlap}
  \end{equation}
  \item \emph{Exact double-averaged duality and two-copy match-rate link:} With $V_{\mathrm{out}}^{(x)} := D_P^{-1}\sum_s (g_{s,x} - 1)^2$, $\E_x[V_{\mathrm{out}}^{(x)}] = \E_s[V_{\mathrm{in}}^{(s)}]$ identically, giving
  \begin{equation}
    \frac{1}{D_P D_L}\sum_{s=0}^{D_P - 1}\sum_{x \neq y} g_{s,x} g_{s,y} O_{xy}^{(s)} + \E_x\!\big[V_{\mathrm{out}}^{(x)}\big] = D_P - 1,
    \label{eq:app_double_avg}
  \end{equation}
  and under uniform $\epsilon \in (0, 1)$, substituting $V_{\mathrm{out}}^{(x)} = [D_P C^{(x)} - 1]/(1 - \epsilon)^2$ links weighted overlaps directly to $\E_x[C^{(x)}]$.
\end{enumerate}
\end{theorem}
\begin{proof}
(1) Apply Cauchy--Schwarz to the $D_A$ eigenvalues of $F = \sum_x \ketbra{\phi_x}{\phi_x}$. (2) Squaring $W_s := \sum_x g_{s,x}\ketbra{\phi_{s,x}}{\phi_{s,x}} = V_s V_s^\dagger = D_P I_A$ and taking the trace yields $\sum_{x,y} g_{s,x} g_{s,y} O_{xy}^{(s)} = D_L D_P$; subtracting $\sum_x g_{s,x}^2 = D_L(1 + V_{\mathrm{in}}^{(s)})$ gives Eq.~\eqref{eq:app_weighted_overlap}. (3) Reordering the finite double sum establishes $\E_x[V_{\mathrm{out}}^{(x)}] = \E_s[V_{\mathrm{in}}^{(s)}]$ and Eq.~\eqref{eq:app_double_avg}.
\end{proof}

\begin{theorem}[Overlap Localization Ratio, Computational-Basis Clifford Binary Rigidity, and Boundary Counterexamples]
\label{thm:app_clifford}
For any off-diagonal overlaps $\{O_{xy}\}_{x \neq y} \subset [0, 1]$ with $\overline{O}_{\mathrm{off}} > 0$, $R_{\mathrm{loc}} := \overline{O_{\mathrm{off}}^2}/\overline{O}_{\mathrm{off}}$ satisfies $\overline{O}_{\mathrm{off}} \le R_{\mathrm{loc}} \le \max_{x \neq y} O_{xy} \le 1$, with $R_{\mathrm{loc}} = 1 \iff O_{xy} \in \{0, 1\}$ for all $x \neq y$.

For any Clifford unitary $U$ acting on computational-basis inputs $\{\ket{x}\}_{x=1}^{D_L}$ followed by computational-basis ancilla projection $\bra{s}_P$, every supported post-selected output $\ket{\phi_{s,x}}$ belongs to a single input-independent orthonormal stabilizer basis on $\Hilb_A$, forcing $O_{xy}^{(s)} \in \{0, 1\}$ for all supported pairs. Whenever the circuit is full-support with $m \ge 1$, uniform gains $g_{s,x} \equiv 1$ ($V = 0$) and positive Welch mass force exact collisions ($O_{xy}^{(s)} = 1$ for distinct $x \neq y$) and $R_{\mathrm{loc}} = 1$.

\emph{Boundary counterexamples proving $V > 0$ (not magic alone) directly drives self-purification:}
\begin{enumerate}
  \item \emph{Non-Clifford delocalization with $V = 0$:} For $n = m = 1$, applying $C\text{-}H_{P\to A}$ followed by $H_P$ and measuring $P$ maps computational inputs on $s = 0$ to $\{\ket{0}, \ket{1}, \ket{+}, \ket{-}\}$ ($O_{\max} = 1/2$), yet $g_s \equiv 1$ and $V = 0$ (zero self-purification).
  \item \emph{Clifford self-purification with restricted support:} For the identity Clifford circuit on $\ket{0}_P$, $g = (2, 0)$ and $V = 1 > 0$, yielding strictly positive conditional purity lift without non-Clifford gates.
\end{enumerate}
\end{theorem}
\begin{proof}
Bounds on $R_{\mathrm{loc}}$ follow from Cauchy--Schwarz and $1 - R_{\mathrm{loc}} = \overline{O_{\mathrm{off}}(1 - O_{\mathrm{off}})}/\overline{O_{\mathrm{off}}}$. Every computational basis state $\ket{x}$ is stabilized by the same unsigned maximal abelian Pauli group $\mathcal{Z}_L = \langle Z_1, \dots, Z_{n+m}\rangle$, differing only by $\pm 1$ signs; hence $U\ket{x}$ is stabilized by the single unsigned group $\mathcal{S} = U\mathcal{Z}_L U^\dagger$. Under sequential projective measurement of $Z_{q_1}, \dots, Z_{q_m}$~\cite{aaronson2004improved}, every commutation relation and generator update depends solely on the unsigned group $\mathcal{S}$ and $\mathcal{Z}_P$, independent of $x$. Thus every supported output $\ket{\phi_{s,x}}$ is a simultaneous eigenstate of one unsigned maximal abelian group $\mathcal{S}'_A$ on $\Hilb_A$, differing across $x$ only by $\pm 1$ signs, which forces $O_{xy}^{(s)} \in \{0, 1\}$. Direct evaluation verifies both counterexamples.
\end{proof}

\begin{theorem}[Unequal-Weight HS Margin Factorization and Optimal Depth in an Effective Rate Model]
\label{thm:app_optdepth}
For two depolarized conditional states $\rho_x, \rho_y$ with weights $w_x, w_y$, overlap $O_{xy}$, and post-projection factor $P_{\mathrm{post}}$,
\begin{equation}
\begin{aligned}
  M_{\mathrm{HS}}(\rho_x, \rho_y) &:= \frac{P_{\mathrm{post}}}{2}\|\rho_x - \rho_y\|_2^2 \\
  &= P_{\mathrm{post}}\,w_x w_y(1 - O_{xy}) \\
  &\quad + P_{\mathrm{post}}\frac{1 - D_A^{-1}}{2}(w_x - w_y)^2.
\end{aligned}
  \label{eq:app_unequal_hs}
\end{equation}
Under the effective exponential-rate model $w(d)^2 = e^{-\Gamma d}$ ($\Gamma > 0$) and $O_{\mathrm{w}}(d) = G_\infty + (1 - G_\infty)e^{-\lambda(d - d_0)}$ ($\lambda > 0$, $G_\infty \in [0, 1)$, $d \ge d_0$), $M(d) = P_{\mathrm{post}}(1 - G_\infty)e^{-\Gamma d}(1 - e^{-\lambda(d - d_0)})$ is strictly unimodal with unique global peak at $d^* = d_0 + \lambda^{-1}\ln(1 + \lambda/\Gamma)$.
\end{theorem}
\begin{proof}
Direct expansion of $\frac{1}{2}[\Tr(\rho_x^2) + \Tr(\rho_y^2) - 2\Tr(\rho_x\rho_y)]$ gives Eq.~\eqref{eq:app_unequal_hs}; differentiating $e^{-\Gamma x}(1 - e^{-\lambda x})$ gives $x^* = \lambda^{-1}\ln(1 + \lambda/\Gamma)$.
\end{proof}

\begin{theorem}[Effective Magic--Depth Rate Model, Geometric Packing Bounds, and Dimension Bound]
\label{thm:app_packing}
\leavevmode
\begin{enumerate}
  \item \emph{Effective magic--depth model:} In $M(x, N_T) := P_{\mathrm{post}}(1 - G_\infty)(1 - e^{-\beta N_T})e^{-\Gamma x}(1 - e^{-\lambda x})$, $M(x, 0) \equiv 0$, $M$ increases strictly with $N_T$, and $M(x^*, N_T) > \tau \iff N_T > \beta^{-1}\ln[M_{\mathrm{full}}^*/(M_{\mathrm{full}}^* - \tau)]$.
  \item \emph{Geometric packing excess $m_{\max}(\tau) := \log_2 M - n$:} Under uniform $w = 1 - \epsilon_{\mathrm{pre}}$ and pairwise separation $M_{\mathrm{HS}} \ge \tau > 0$ (purity $\le \Pur_{\max}$), spherical-cap covering on $\C P^{D_A - 1}$ and Euclidean ball packing in $\R^{4^n - 1}$ give
  \begin{equation}
  \begin{aligned}
    (2^n - 1)\log_2\!\left(\frac{P_{\mathrm{post}}(1-\epsilon_{\mathrm{pre}})^2}{\tau}\right) - n &\le m_{\max}(\tau), \\
    (4^n - 1)\log_2\!\left(1 + \sqrt{\frac{2(\Pur_{\max} - 2^{-n})}{\tau}}\right) - n &\ge m_{\max}(\tau).
  \end{aligned}
  \end{equation}
  This quantifies pairwise distinguishability~\cite{buhrman2001quantum} rather than single-copy full identification ($P_{\mathrm{guess}} \le D_A/M$) and proves geometric existence on $\C P^{D_A - 1}$ without asserting single-$V_s$ realizability.
  \item \emph{Physical dimension ceiling:} Any $n$-qubit state $\rho_A$ obeys $\Tr(\rho_A^2) \ge 2^{-n}$ and $S_2(\rho_A) = -\log_2\Tr(\rho_A^2) \le n$ bits (measuring mixedness rather than pure bipartite entanglement under noise).
\end{enumerate}
\end{theorem}
\begin{proof}
Immediate from Haar cap measure $(1-\eta)^{D_A-1}$, disjoint balls of radius $\sqrt{\tau/2}$ inside radius $\sqrt{\Pur_{\max} - 2^{-n}} + \sqrt{\tau/2}$, and Cauchy--Schwarz on eigenvalues of $\rho_A$.
\end{proof}

\section{Machine-Checked Formal Verification Coverage and Scope Map}
\label{app:formal}

The algebraic, convexity, covariance, variance, normed-stability, 2-design Weingarten, and geometric-packing propositions underlying Appendices~\ref{app:core} and~\ref{app:extensions} were formalized and mechanically checked in an interactive theorem prover based on dependent type theory, using only standard foundational axioms (propositional extensionality, classical choice, and quotient soundness) with no unproven obligations or custom axioms. Tables~\ref{tab:app_formal} and~\ref{tab:app_formal_map} summarize the 94 propositions and 16 auxiliary lemmas (110 checked proofs total) and separate machine-checked algebraic statements from analytical quantum-circuit reductions (the stabilizer measurement-update step in Theorem~\ref{thm:app_clifford}, the density-matrix channel reduction in Corollary~\ref{cor:app_3sign} and Theorem~\ref{thm:app_hyperbolic}, and the noisy Bell-SWAP expansion in Proposition~\ref{prop:app_bell_subsys}). Complete executable formal verification modules (together with their prover-toolchain and dependency-version manifests and offline verification instructions), per-seed raw hardware counts, circuit-seed identifiers, and analysis scripts are available from the corresponding author upon reasonable request and will be released in a public archival repository upon publication.

\begin{table*}
\caption{\label{tab:app_formal}Machine-checked formal verification coverage across eight thematic modules (94 propositions and 16 auxiliary lemmas; 110 checked proofs on foundational type-theoretic axioms only).}
\begin{ruledtabular}
\begin{tabular}{cp{8.2cm}ccp{4.5cm}}
Mod. & Thematic Verification Domain (Algebraic / Analytical Core) & Props. & Lemmas & Appendix Results \\
\colrule
1 & Welch Geometry, Weighted Conservation, Double-Avg Duality, \& Rigidity & 13 & 2 & Thms.~\ref{thm:app_welch}--\ref{thm:app_clifford} \\
2 & Gain-Dependent Conditional Purity and Normed Stability & 10 & 6 & Thms.~\ref{thm:app_noisegain}--\ref{thm:app_stability} \\
3 & Fidelity Conservation, Response Sign, 3-Sign Switch, Noise-Location Invariance, Variance Dependence, \& SWAP Mismatch & 25 & 1 & Thms.~\ref{thm:app_jensen},~\ref{thm:app_twocopy},~\ref{thm:app_hyperbolic},~\ref{thm:app_isovar}, Cor.~\ref{cor:app_3sign}, Prop.~\ref{prop:app_swap_mismatch} \\
4 & Low-Gain Noise Domination and Markov Branch-Fraction Bounds & 7 & 0 & Thms.~\ref{thm:app_censoring}--\ref{thm:app_markov} \\
5 & Unequal-Weight Margin, Effective Optimal Depth, and Dimension Bound & 14 & 7 & Thms.~\ref{thm:app_optdepth},~\ref{thm:app_packing}(3) \\
6 & Large-$n$ Three-Regime Scaling and Ancilla Lightcones & 9 & 0 & Thm.~\ref{thm:app_scaling} \\
7 & Microscopic 2-Design Fault Bias and Exact Zero-Gain Splitting & 7 & 0 & Thms.~\ref{thm:app_2design_fault}--\ref{thm:app_asymptotic} \\
8 & Effective Magic--Depth Rate Model and Geometric Packing Bounds & 9 & 0 & Thm.~\ref{thm:app_packing}(1--2) \\
\colrule
\textbf{Tot.} & \textbf{Eight-Module Algebraic Core (Foundational Axioms Only)} & \textbf{94} & \textbf{16} & \textbf{110 Checked Proofs} \\
\end{tabular}
\end{ruledtabular}
\end{table*}

\begin{table*}
\caption{\label{tab:app_formal_map}Proposition-by-proposition scope map separating machine-checked algebraic statements from analytical quantum-circuit reductions.}
\begin{ruledtabular}
\begin{tabular}{lp{2.7cm}p{4.2cm}p{6.8cm}}
Result & Subject & Machine-Checked Hypotheses & Checked Algebraic Core vs. Analytical Reduction \\
\colrule
Thm.~\ref{thm:app_noisegain} & Gain-dependent purity & $\epsilon \in (0,1)$, $D_A > 1$, $P_{\mathrm{post}} \in (0,1]$, $g \ge 0$ & Linear SNR, monotonicity, threshold at $g=1$, and limits machine-checked. \\
Thm.~\ref{thm:app_stability} & Normed stability & Normed space, $\|Y/q\| \le 1$, $\lvert p - q\rvert < q$, $\eta_3 \in [0,1)$ & Normed bound, purity Lipschitz $2$, and late-ancilla linear contraction machine-checked. \\
Thm.~\ref{thm:app_jensen} & Conservation and purity lift & $g_s \ge 0$, $D_P^{-1}\sum_s g_s = 1$, $\epsilon \in (0,1)$ & $\E_{\mathrm{Born}}[w]=1-\epsilon$, $\Var_{\mathrm{Born}}(w)$, rational Jensen remainder, TV/variance bounds, and upper bound $\epsilon(1-\epsilon)$ machine-checked. \\
Thm.~\ref{thm:app_twocopy} \& Cor.~\ref{cor:app_3sign} & Covariance and three-sign witness & $\sum p_s = 1$, $\sum p_s^2 > 0$; $g_s \ge 0$, $V > 0$, $\epsilon \in (0,1)$ & Covariance identity, zero, negative, positive dominance, and rational 4-qubit witness ($D_{\mathrm{Anc}} < D_{\mathrm{Data}} = 0 < D_{\mathrm{Joint}}$) machine-checked; channel-to-block reduction analytical. \\
Thm.~\ref{thm:app_hyperbolic} & Noise-location invariance \& mixed states & $\sum p_s = 1$, $C_0 > 1/D_P$, $\sum b_s > 0$, $\epsilon \in (0,1)$ & $K = C(Q - 1/D_A)$ invariance and $Q_{\mathrm{Joint}} > Q_{\mathrm{Data}}$ machine-checked; partial-trace, $B'_s = (1-\epsilon)B_s$, and $D_{\mathrm{Data}} = (1-\epsilon)^2 D_0$ reductions analytical. \\
Thm.~\ref{thm:app_isovar} & Pure-state variance dependence & Equal $V$; $D_P = 4$, $\epsilon \in (0,1)$ & Two-copy variance dependence and $Q_{\mathrm{Born}}(g_A) > Q_{\mathrm{Born}}(g_B)$ for all $\epsilon \in (0,1)$ machine-checked. \\
Prop.~\ref{prop:app_swap_mismatch} & Twin-copy SWAP mismatch & Real coordinate vectors $x, y$ & Polarization identity and upper bound $\le (\Pur_A + \Pur_B)/2$ machine-checked. \\
Thms.~\ref{thm:app_censoring}--\ref{thm:app_markov} & Low-gain and Markov bounds & $\epsilon \in (0,1)$, $g_s \ge 0$, $\Gamma > 1$ & Low-gain trace-distance/purity bounds and branch-fraction $\lvert S_\Gamma\rvert/D_P \le 1/\Gamma$ machine-checked. \\
Thms.~\ref{thm:app_scaling}--\ref{thm:app_2design_fault} & Lightcone and 2-design bias & $n, m \ge 1$; factorized marginals; $\gamma \in [1/D_L, 1]$ & Null fraction, $V_{\mathrm{Haar}} < 2^{-n}$, marginal decoupling, ratio $\ge 2^{n-n_{\mathrm{eff}}-1}$, and $\le \gamma/2^n$ machine-checked. \\
Thm.~\ref{thm:app_asymptotic} & Zero-gain split and asymptotics & $g_s \ge 0$, $V > 0$, $\epsilon \in (0,1)$ & Zero-gain splitting Eq.~\eqref{eq:app_zero_split} and $g_{\min} > 0$ upper bound machine-checked; $\epsilon \to 0^+$ limit evaluation proved analytically. \\
Thm.~\ref{thm:app_welch} & Welch and overlap duality & Unit vectors / weighted Gram sum $D_L D_P$ & Unweighted Welch bound, per-branch weighted conservation, input--output duality, and Eq.~\eqref{eq:app_double_avg} machine-checked. \\
Thm.~\ref{thm:app_clifford} & Overlap rigidity and Clifford maps & $O_{xy} \in [0,1]$, $\overline{O}_{\mathrm{off}} > 0$ & Localization-ratio equivalence and collision inevitability machine-checked; stabilizer-group reduction to $O_{xy} \in \{0,1\}$ proved analytically. \\
Thms.~\ref{thm:app_optdepth}--\ref{thm:app_packing} & Effective depth and packing & Model parameters; cap/ball geometry & Unequal-weight HS margin, optimal depth $d^*$, packing bounds, and $S_2 \le n$ machine-checked. \\
\end{tabular}
\end{ruledtabular}
\end{table*}

\section{Experimental Protocols, Circuit Selection, Calibration, and Mechanism Suite}
\label{app:protocols}

\subsection{Pulse-Locked Parametric Architecture and Zero-Overhead Absorbed Pauli Twirling}

All hardware measurements were executed on a 156-qubit superconducting heavy-hex processor (Heron architecture) with native gate set $\{\mathrm{CZ}, \sqrt{X}, R_z(\theta), X\}$, zero hardware error mitigation, zero dynamical decoupling, and global randomized circuit interleaving within each hardware submission to suppress temporal drift. Three independent globally interleaved hardware suites totaling 3,522 circuits ($6.98 \times 10^6$ shots) were executed: (i) the absorbed Pauli-twirled branch-filtering and 14-qubit lightcone scaling suite (290 circuits $\times$ 8,192 shots, Figs.~\ref{fig:2} and~\ref{fig:4}); (ii) the 8-qubit pulse-locked mechanism suite testing noise-location switching, noise-location invariance of $K$, equal-variance comparison, and single-copy Pauli tomography (3,003 circuits across 4 interleaved temporal waves, $2.73 \times 10^6$ shots, Fig.~\ref{fig:3}); and (iii) an independent multi-protocol replication and pairwise-packing suite on disjoint physical qubits (229 circuits $\times$ 8,192 shots, Appendix~\ref{app:diagnostics}).

Each circuit geometry $(n, m, d)$ is compiled once as a symbolic parametric template with layer barriers separating universal single-qubit blocks $R_z(\alpha)\sqrt{X}R_z(\beta)\sqrt{X}R_z(\gamma)$ from nearest-neighbor $\mathrm{CZ}$ layers. Because $R_z(\theta)$ executes as a zero-duration virtual frame rotation, all Clifford, $T$-doped, continuous Magic, engineered-profile, and stochastic Pauli-injected instances preserve identical $\mathrm{CZ}$ counts, $\sqrt{X}$ counts, two-qubit depths, and $X = 0$ gate counts. Using exact Euler synthesis $M(a,b,c) = R_z(c)\sqrt{X}R_z(b)\sqrt{X}R_z(a)$ for any $U \in U(2)$, four symmetrization layers are absorbed without extra pulses: (1) input preparation $X^{x_q}$ absorbed into layer~0; (2) independent two-qubit Pauli twirls $P_\ell$ and conjugates $Q_\ell = \mathrm{CZ}\,P_\ell\,\mathrm{CZ}$ on every $\mathrm{CZ}$ gate of both copies~\cite{wallman2016noise}; (3) identical random single-qubit Cliffords $C_q^{\otimes 2}$ on physical output pairs combined with balanced four-outcome Bell-singlet Pauli masks on destructive Bell measurements; and (4) balanced ancilla bit-flips $X^b$ cycled uniformly over $\{0,1\}^m$ and inverted classically via $s_{\mathrm{logical}} = s_{\mathrm{raw}} \oplus b$. All Clifford controls preserve exact $\pi/2$ quantization of every $R_z$ angle across all layers.

\begin{proposition}[Noisy Bell-SWAP Attenuation and Readout Invariance of $K_{\mathrm{obs}}$]
\label{prop:app_bell_subsys}
Suppose each physical qubit pair $k \in \{1, \dots, n\}$ in a destructive transversal Bell-SWAP measurement experiences symmetric unital depolarizing or readout error $\eta_k \in [0, 1]$ on its non-identity two-qubit Pauli operators, so that $\widetilde{\mathrm{SWAP}}_k = (1-\eta_k)\mathrm{SWAP}_k + (\eta_k/2)I$.
\begin{enumerate}
  \item \emph{Pure-state subsystem-purity attenuation:} For any pure state $\ket{\psi} \in \Hilb_A$,
  \begin{equation}
    Q_{\mathrm{Bell}}(\ket{\psi})
    = \sum_{S \subseteq \{1,\dots,n\}} \left[\prod_{k \in S}(1-\eta_k)\right]\left[\prod_{k \notin S}\frac{\eta_k}{2}\right] \Tr(\rho_S^2).
    \label{eq:app_bell_subsys}
  \end{equation}
  \item \emph{Preservation of noise-location invariance under symmetric Bell readout errors:} For any bipartite state $\rho$ with unnormalized branch blocks $X_s = \frac{p_s}{D_A} I_A + \sum_{P \neq I} B_{s,P}$ expanded in the $n$-qubit Pauli basis ($B_{s,P} = D_A^{-1}\Tr(X_s P)P$, support $S(P) \subseteq \{1,\dots,n\}$), the noisy Bell-SWAP expectation on matched outcomes satisfies
  \begin{equation}
    K_{\mathrm{obs}} := C\!\left(Q_{\mathrm{obs}} - \frac{1}{D_A}\right) = \sum_{s=0}^{D_P - 1}\sum_{P \neq I} a_P \big\|B_{s,P}\big\|_2^2,
    \label{eq:app_k_obs_bell}
  \end{equation}
  with $a_P := \prod_{k \in S(P)}(1 - \eta_k)$ and identity attenuation $a_I = 1$. Consequently, under ideal Joint and Data-only depolarization of strength $\epsilon$ (which multiply every $B_{s,P}$ by $1 - \epsilon$ while preserving $a_I = 1$), $K_{\mathrm{obs}}$ remains invariant across noise locations and contracts by $(1-\epsilon)^2$ relative to the pre-injection baseline:
  \begin{equation}
    K_{\mathrm{obs,Joint}} = K_{\mathrm{obs,Data}} = (1-\epsilon)^2 K_{\mathrm{obs},0}.
  \end{equation}
  By contrast, scalar multiplicative attenuation $Q_{\mathrm{obs}} = P_{\mathrm{post}} Q$ introduces the $C$-dependent bias $C(Q_{\mathrm{obs}} - 1/D_A) = P_{\mathrm{post}} K + (P_{\mathrm{post}} - 1)C/D_A$, which does not cancel when $C_{\mathrm{Joint}} \neq C_{\mathrm{Data}}$. On hardware, Eq.~\eqref{eq:app_k_obs_bell} is broken by non-unital readout asymmetry (coupling $I_A$ to $Z_k$, suppressed here by balanced Bell-singlet masks), ancilla readout errors altering $C$, arm-dependent drift, or copy mismatch varying between arms.
\end{enumerate}
\end{proposition}
\begin{proof}
Writing $\mathrm{SWAP}_k = \frac{1}{2}(I + X\otimes X + Y\otimes Y + Z\otimes Z)$ yields $\widetilde{\mathrm{SWAP}}_k = \frac{1}{2}[I + (1-\eta_k)(X\otimes X + Y\otimes Y + Z\otimes Z)]$. Taking the tensor product over $k = 1, \dots, n$ yields $\widetilde{\mathrm{SWAP}} = D_A^{-1}\sum_{P \in \{I,X,Y,Z\}^{\otimes n}} a_P (P \otimes P)$ with $a_I = 1$ and $a_P = \prod_{k \in S(P)}(1 - \eta_k)$. Regrouping by support $S$ proves Eq.~\eqref{eq:app_bell_subsys}. For a general branch block $X_s$, $\Tr[\widetilde{\mathrm{SWAP}}(X_s \otimes X_s)] = D_A^{-1}\sum_P a_P [\Tr(X_s P)]^2 = p_s^2/D_A + \sum_{P \neq I} a_P \|B_{s,P}\|_2^2$. Summing over $s$ and subtracting $C/D_A = \sum_s p_s^2/D_A$ yields Eq.~\eqref{eq:app_k_obs_bell}; scaling $B_{s,P} \mapsto (1-\epsilon)B_{s,P}$ completes the proof.
\end{proof}

\subsection{Circuit Selection and Two-Step Calibration}

All 14 compressed circuits ($n=3, m=2, d=5$, 10 qubits, locked 92 $\mathrm{CZ}$ and 265 $\sqrt{X}$ gates) were selected before hardware execution using separate deterministic rules for the three groups: (i) the 6 flat Clifford controls are the first 6 consecutive seeds from a fixed index satisfying full flat support ($g_s \equiv 1$) and full bipartite scrambling ($S_2(\rho_P) = 2$ bits); (ii) the 4 unbiased Magic instances are 4 consecutive Haar-random single-qubit brickwork seeds evaluated on fixed computational input $\ket{0}^{\otimes 5}$; and (iii) the 4 high-$V$ Magic instances are 4 consecutive independent Haar-random brickwork seeds for which the input bitstring $x^* = \arg\max_{x \in \{0,\dots,31\}} V(x)$ maximizing ideal gain variance was selected classically prior to hardware execution, without screening unitaries or inspecting hardware outcomes. Because the high-$V$ group intentionally maximizes $V$, pre-selection prevents hardware-outcome selection while distinguishing it from an unbiased random sample.

Calibration of $(P_{\mathrm{post}}, \epsilon_{\mathrm{pre}})$ fits no parameters to compressed Magic data: (1) pooling all 16 unbiased $m = 0$ isometric seeds ($n = 3$, 6 qubits, $d = 5$, 524,288 shots; 8 Clifford: $0.8357 \pm 0.0053$; 8 Magic: $0.8309 \pm 0.0020$; difference $-0.0048 \pm 0.0057$, Welch $t = -0.85$, $p = 0.419$) calibrates $P_{\mathrm{post}} = 0.8333 \pm 0.0028$; (2) the 6 compressed entangled Clifford seeds ($32{,}768$ shots per state, $Q_{\mathrm{Cliff}} = 0.6371 \pm 0.0138$, $g_s \equiv 1$) invert Eq.~\eqref{eq:two_factor_main} at $g = 1$ to yield $\epsilon_{\mathrm{pre}} = 0.1451 \pm 0.0112$ with linear error propagation from $\sigma_{P_{\mathrm{post}}}$ and $\sigma_{Q_{\mathrm{Cliff}}}$. Although an unrestricted multiqubit Clifford group forms a unitary 3-design~\cite{webb2016clifford,zhu2017multiqubit}, filtering finite-depth Clifford circuits for full support and maximal ancilla entanglement restricts the sample; sharing a single scalar $P_{\mathrm{post}}$ across the filtered Clifford and Magic ensembles in Eq.~\eqref{eq:two_factor_main} is therefore a modeling approximation. Direct diagnostic checks on the 14 compressed seeds (Tables~\ref{tab:app_purification_summary} and~\ref{tab:app_purification_seeds}) quantify departures from uniform global depolarization: (a) regressing observed marginal gains across 32 Magic branches yields $g_{\mathrm{meas}} = 0.1925 + \alpha g_{\mathrm{exact}}$ with slope $\alpha = 0.8075$ ($r = 0.9982$, effective contraction $\eta_{\mathrm{eff}} \approx 5.55\%$, mean gain slope $0.870$ on unbiased Magic seeds versus $0.783$ on high-$V$ seeds, Welch $p = 4.7 \times 10^{-4}$), whose contracted slope $\alpha^2/4 = 0.1630$ lies within $0.8\sigma$ of the measured matching-probability slope ($0.1670 \pm 0.0049$); and (b) uniform gate-by-gate depolarizing simulations of the same 14 circuits yield a negative top-3 residual ($-0.0243$) and weak correlation with single-qubit purities ($r = 0.29, p = 0.11$), indicating structured hardware noise beyond uniform depolarization.

\begin{table*}
\caption{\label{tab:app_purification_summary}Ensemble hardware summary for the pulse-locked isometric ($m=0$, 6q, $d=5$) and compressed ($m=2$, 10q, $d=5$) circuits alongside calibrated Eq.~\eqref{eq:two_factor_main} predictions ($P_{\mathrm{post}} = 0.8333 \pm 0.0028$, $\epsilon_{\mathrm{pre}} = 0.1451 \pm 0.0112$; compressed circuits share 92 $\mathrm{CZ}$ and 265 $\sqrt{X}$ gates).}
\begin{ruledtabular}
\begin{tabular}{lcccccc}
Ensemble (Seeds) & $\bar{V}$ & $C$ & $Q_{\mathrm{Born}}$ & $Q_{\mathrm{match}}$ & Match Boost & Within $\Delta Q$ \\
 & & (Obs./Pred.) & (Obs./Pred.) & (Obs./Pred.) & & \\
\colrule
Iso.\ Cliff.\ (8) & $0.000$ & $1.0000$/$1.0000$ & $0.8357 \pm 0.0053$/cal. & $0.8357 \pm 0.0053$/cal. & --- & --- \\
Iso.\ Magic (8)   & $0.000$ & $1.0000$/$1.0000$ & $0.8309 \pm 0.0020$/cal. & $0.8309 \pm 0.0020$/cal. & $-0.0048 \pm 0.0057$ & --- \\
\colrule
Ent.\ Cliff.\ (6) & $0.000$ & $0.2493$/$0.2500$ & $0.6371 \pm 0.0137$/cal. & $0.6371 \pm 0.0138$/cal. & --- & $0.043 \pm 0.015$\footnotemark[1] \\
Unb.\ Magic (4)   & $0.251$ & $0.2965$/$0.2959$ & $0.6359 \pm 0.0144$/$0.6399$ & $0.6618 \pm 0.0219$/$0.6648$ & $+0.0247 \pm 0.0259$ & $+0.185 \pm 0.034$ \\
High-$V$ Magic (4)& $0.495$ & $0.3296$/$0.3404$ & $0.6552 \pm 0.0133$/$0.6434$ & $0.7122 \pm 0.0177$/$0.6886$ & $+0.0751 \pm 0.0224$ & $+0.362 \pm 0.042$ \\
All Magic (8)     & $0.373$ & $0.3130$/$0.3181$ & $0.6455 \pm 0.0098$/$0.6416$ & $0.6870 \pm 0.0161$/$0.6767$ & $+0.0499 \pm 0.0212$ & $+0.274 \pm 0.042$ \\
\end{tabular}
\end{ruledtabular}
\footnotetext[1]{Flat Clifford ($V=0$): unsigned max--min branch spread; Magic: highest-$g$ minus lowest-$g$ branch overlap ($8/8$ positive).}
\end{table*}

\begin{table*}
\caption{\label{tab:app_purification_seeds}Per-seed estimates for the 14 compressed circuits ($m=2$, 10q, $d=5$, Fig.~\ref{fig:2}), listing ideal variance $V$, matching probability $C$ (observed, global-depolarizing prediction, residual), marginal gain slope, Born-weighted overlap $Q_{\mathrm{Born}}$, matched overlap $Q_{\mathrm{match}}$, within-circuit shift $D_i = Q_{\mathrm{match},i} - Q_{\mathrm{Born},i}$ ($8/8$ positive for Magic, mean $+0.04147 \pm 0.00846$, $t = 4.90$, $p = 0.00175$, $r(D_i, V_i) = 0.9366$), and highest-$g$ minus lowest-$g$ branch contrast (with within-circuit Spearman $\rho_{\mathrm{in}}$).}
\begin{ruledtabular}
\begin{tabular}{lcccccccccc}
Group / Seed & $V$ & $C$ & Pred. & Res. & $g$-Slope & $Q_{\mathrm{Born}}$ & $Q_{\mathrm{match}}$ & $D_i$ & Within $\Delta Q$ & $\rho_{\mathrm{in}}$ \\
\colrule
Clifford 1 & $0.0000$ & $0.2498$ & $0.2500$ & $-0.0002$ & --- & $0.6491$ & $0.6491$ & $+0.0000$ & $0.0238$\footnotemark[1] & --- \\
Clifford 2 & $0.0000$ & $0.2500$ & $0.2500$ & $-0.0000$ & --- & $0.6173$ & $0.6171$ & $-0.0002$ & $0.0460$\footnotemark[1] & --- \\
Clifford 3 & $0.0000$ & $0.2492$ & $0.2500$ & $-0.0008$ & --- & $0.6446$ & $0.6446$ & $+0.0001$ & $0.0377$\footnotemark[1] & --- \\
Clifford 4 & $0.0000$ & $0.2487$ & $0.2500$ & $-0.0013$ & --- & $0.6098$ & $0.6097$ & $-0.0001$ & $0.1127$\footnotemark[1] & --- \\
Clifford 5 & $0.0000$ & $0.2478$ & $0.2500$ & $-0.0022$ & --- & $0.6954$ & $0.6954$ & $-0.0000$ & $0.0199$\footnotemark[1] & --- \\
Clifford 6 & $0.0000$ & $0.2503$ & $0.2500$ & $+0.0003$ & --- & $0.6065$ & $0.6064$ & $-0.0001$ & $0.0189$\footnotemark[1] & --- \\
\colrule
Unb. Magic 1 & $0.3414$ & $0.3136$ & $0.3124$ & $+0.0013$ & $0.881$ & $0.6219$ & $0.6476$ & $+0.0256$ & $+0.2187$ & $1.0$ \\
Unb. Magic 2 & $0.0367$ & $0.2578$ & $0.2567$ & $+0.0011$ & $0.888$ & $0.6584$ & $0.6636$ & $+0.0052$ & $+0.0966$ & $1.0$ \\
Unb. Magic 3 & $0.0765$ & $0.2625$ & $0.2640$ & $-0.0015$ & $0.863$ & $0.6020$ & $0.6156$ & $+0.0136$ & $+0.1717$ & $1.0$ \\
Unb. Magic 4 & $0.5507$ & $0.3520$ & $0.3506$ & $+0.0014$ & $0.847$ & $0.6611$ & $0.7203$ & $+0.0592$ & $+0.2546$ & $0.8$ \\
\colrule
High-$V$ Magic 1 & $0.3455$ & $0.3090$ & $0.3131$ & $-0.0041$ & $0.800$ & $0.6319$ & $0.6727$ & $+0.0408$ & $+0.3072$ & $1.0$ \\
High-$V$ Magic 2 & $0.4752$ & $0.3284$ & $0.3368$ & $-0.0084$ & $0.795$ & $0.6552$ & $0.7211$ & $+0.0659$ & $+0.3685$ & $0.8$ \\
High-$V$ Magic 3 & $0.4749$ & $0.3241$ & $0.3368$ & $-0.0127$ & $0.771$ & $0.6411$ & $0.6989$ & $+0.0578$ & $+0.2944$ & $0.8$ \\
High-$V$ Magic 4 & $0.6825$ & $0.3567$ & $0.3747$ & $-0.0180$ & $0.766$ & $0.6925$ & $0.7561$ & $+0.0636$ & $+0.4795$ & $1.0$ \\
\end{tabular}
\end{ruledtabular}
\footnotetext[1]{Clifford ($V=0$) column lists unsigned max--min branch overlap spread across the four outcomes ($0.0432 \pm 0.0146$ mean).}
\end{table*}

\subsection{8-Qubit Pulse-Locked Mechanism Suite: Ideal Channel Constructions and Tomography}

The 8-qubit mechanism suite (Fig.~\ref{fig:3}) embeds twin-copy Bell-SWAP and parallel single-copy Pauli tomography on a center-symmetric native 8-qubit linear chain ($n=2, m=2, d=4$, $D_A = D_P = 4$): Copy~$A$ occupies $(q_3, q_2, q_1, q_0)$ and Copy~$B$ occupies $(q_4, q_5, q_6, q_7)$ with no routing SWAPs during brickwork evolution (20 $\mathrm{CZ}$ and 96 $\sqrt{X}$ gates with $X = 0$ for every Bell-SWAP circuit; 12 native $\mathrm{CZ}$ and 80 $\sqrt{X}$ gates with $X = 0$ for every tomography circuit).

For each of three independent random seeds per profile, single-qubit virtual angles are optimized on the fixed $d=4$ template to target $g_A = (0, 0, 2, 2)$ and $g_B = (1+\sqrt{3}, 1-1/\sqrt{3}, 1-1/\sqrt{3}, 1-1/\sqrt{3})$ ($V = 1.0000$ to $< 10^{-4}$) while matching Born-averaged single-qubit output purity $\overline{\Tr(\rho_q^2)} = 0.600$, alongside three independent entangled flat Clifford controls ($g_C = (1,1,1,1)$, $V = 0$, $S_2(\rho_P) = 2$ bits). Numerically synthesized Profile~$A$ seeds reach $g_{\min} \in [5.6 \times 10^{-7}, 8.4 \times 10^{-7}] \ll p = 1/3$, shifting $w(g_{\min})^2$ by $< 10^{-11}$ at $p = 1/3$ while remaining distinct from exact $Z \neq \emptyset$ in the $\epsilon \to 0^+$ limit of Theorem~\ref{thm:app_asymptotic}.

To implement the independent two-copy product channels $\mathcal{E}_{p, R} \otimes \mathcal{E}_{p, R}$ at $p = 1/3$ across $R \in \{A \cup P, A, P\}$, we allocated $147{,}456$ shots per seed in an exact $(1-p)^2 : (1-p)p : p(1-p) : p^2 = 4:2:2:1$ ratio across four disjoint fault-pattern blocks without additional two-qubit gates or classical reweighting: 4 balanced twirls of $(I, I)$ ($16{,}384$ shots each, $4/9$ weight), 16 realizations of $(I, E_B)$ ($2{,}048$ shots each, $2/9$ weight), 16 realizations of $(E_A, I)$ ($2{,}048$ shots each, $2/9$ weight), and a double-fault $(E_A, E_B)$ block ($16{,}384$ shots, $1/9$ weight). The ideal sampling constructions reproduce the product channel over the following scopes (physical hardware implementations still incur native gate and readout errors):
\begin{enumerate}
  \item \emph{Joint ($R = A \cup P$, 292 circuits/seed; full 8-qubit density-matrix exactness):} The $(I, E_B)$ and $(E_A, I)$ blocks traverse all 16 computational-basis inputs $x \in \{0, \dots, 15\}$ absorbed into layer~0 (yielding $U(I_{AP}/16)U^\dagger = I_{AP}/16$), and $(E_A, E_B)$ traverses all $16 \times 16 = 256$ input pairs $(x_A, x_B)$ at $64$ shots each. Because $\frac{1}{256}\sum_{x_A, x_B} (U\ketbra{x_A}{x_A}U^\dagger) \otimes (U\ketbra{x_B}{x_B}U^\dagger) = (I_{AP}/16)^{\otimes 2}$, this ideal ensemble equals $\mathcal{E}_{p, AP} \otimes \mathcal{E}_{p, AP}$ at the full 8-qubit density-matrix level.
  \item \emph{Data-only ($R = A$, 52 circuits/seed; exact for listed branch and Bell-SWAP statistics):} The $(I, E_B)$ and $(E_A, I)$ blocks traverse all 16 two-qubit Paulis $\mathcal{P}_2$ on $A$ absorbed into layer~$d$, preserving ancilla outcomes. In $(E_A, E_B)$, 16 circuits ($1{,}024$ shots each) pair random $P_A \in \mathcal{P}_2$ with $P_B = P_A Q_k$ across all 16 $Q_k \in \mathcal{P}_2$. Because $\frac{1}{16}\sum_{Q_k \in \mathcal{P}_2} \Tr[X_s Q_k X_s Q_k] = p_s^2/4 = \Tr[(p_s I_A/4)^2]$ on every branch $s$, this compressed ideal construction reproduces the exact ancilla marginals, matching probabilities, and branch-resolved Bell-SWAP overlaps of the 256-pair product channel (though not arbitrary two-copy observables outside this set).
  \item \emph{Ancilla-only ($R = P$, 52 circuits/seed; exact for listed branch and Bell-SWAP statistics):} The $(I, E_B)$ and $(E_A, I)$ blocks traverse all 16 two-qubit Paulis on $P$ absorbed into layer~$d$, implementing complete ancilla depolarization $\mathcal{I}_A \otimes \mathcal{E}_{P, 1}$. In $(E_A, E_B)$, 16 circuits ($1{,}024$ shots each) traverse all $4 \times 4 = 16$ ancilla bit-flip pairs $(X^{f_A}, X^{f_B})$ dressed with random ancilla phase Paulis $(Z^{z_A}, Z^{z_B})$. Because ancilla phase Paulis commute with computational-basis projection $\ketbra{s}{s}_P$, averaging over all 16 bit-flip pairs yields exact branch probabilities $\frac{1}{16}\sum_{f_A, f_B} p_{s \oplus f_A} p_{s \oplus f_B} = 1/16$ and branch overlaps $\frac{1}{16}\sum_{f_A, f_B} \Tr(X_{s \oplus f_A} X_{s \oplus f_B}) = \frac{1}{16}\Tr(\rho_A^2)$ for every $s$, matching the listed statistics of the 256-pair product channel.
\end{enumerate}
Noiseless statevector simulation across all 15 noisy seeds agrees with the analytical $\mathcal{E}_{p, R} \otimes \mathcal{E}_{p, R}$ expectations to $< 3.3 \times 10^{-15}$ on every branch probability, branch overlap, matching probability, Born-weighted overlap, and matched overlap. Because Joint depolarization injects maximally mixed inputs at layer~0 whereas Data-only depolarization applies final-layer Paulis at layer~$d$, non-unital physical gate errors during brickwork evolution can cause the effective pre-injection hardware states of the two arms to differ slightly despite ideal equivalence. All 3,003 circuits ($2{,}727{,}936$ total shots) were executed in one self-contained four-wave interleaved hardware dataset with disjoint counts per arm and pre-specified shot allocations.

For single-copy tomographic consistency at $p = 0$ (Proposition~\ref{prop:app_swap_mismatch}), Copy~$A$ and Copy~$B$ executed simultaneously without Bell entangling gates across all $3^2 = 9$ two-qubit Pauli bases ($8{,}192$ shots per basis; $73{,}728$ shots per profile) on one representative seed per profile (Seed~1 of each ensemble in Table~\ref{tab:app_mechanism_seeds}), estimating branch purity via the unbiased U-statistic $\widehat{\Tr((\rho_s^{(c)})^2)} = \frac{1}{4}[1 + \sum_{P \neq II} (N_s \bar{p}_{c,s,P}^2 - 1)/(N_s - 1)]$ and comparing against that same seed's native Born-weighted Bell-SWAP overlap.

Equivalence between Profile~$A$ and Profile~$B$ under Joint $p = 1/3$ noise across the three independent seeds (Tables~\ref{tab:app_mechanism_suite} and~\ref{tab:app_mechanism_seeds}) was evaluated using two one-sided Welch $t$-tests (TOST) with exploratory tolerances $\pm 0.03$ and $\pm 0.02$ chosen relative to the $\sim 0.12$ Clifford-versus-Magic separation. Both 90\% confidence intervals lay inside $\pm 0.02$: $[+0.0028, +0.0111]$ for $\Delta C$ (excluding zero while lying within the equivalence bound; $p_{\mathrm{TOST}} = 2.0 \times 10^{-4}$ at $\pm 0.03$, $0.0016$ at $\pm 0.02$) and $[-0.0148, +0.0006]$ for $\Delta Q_{\mathrm{match}}$ ($p_{\mathrm{TOST}} = 0.0030$ at $\pm 0.03$, $0.0146$ at $\pm 0.02$).

\begin{table*}
\caption{\label{tab:app_mechanism_suite}Ensemble averages for the 8-qubit mechanism suite (Fig.~\ref{fig:3}; $n=2, m=2, d=4$, 3,003 circuits, $2{,}727{,}936$ shots; 20 $\mathrm{CZ}$ and 96 $\sqrt{X}$ gates for Bell-SWAP, 12 $\mathrm{CZ}$ and 80 $\sqrt{X}$ gates for tomography). Each arm averages 3 independent seeds; parentheses denote one seed standard error in the final digits. Per-seed estimates appear in Table~\ref{tab:app_mechanism_seeds}.}
\begin{ruledtabular}
\begin{tabular}{lccccccc}
Arm (3 Seeds) & $C$ & $Q_{\mathrm{Born}}$ & $Q_{\mathrm{match}}$ & $D = Q_{\mathrm{m}}-Q_{\mathrm{B}}$ & Within $\Delta Q$ & $V_{\mathrm{obs}}$ & $K = C(Q-\frac{1}{4})$ \\
\colrule
Prof.~$B$ Native & $0.4673(9)$ & $0.8679(65)$ & $0.8912(41)$ & $+0.0233(24)$ & $+0.051(6)$ & $0.8670(75)$ & $0.2996(20)$ \\
Prof.~$A$ Native & $0.4810(31)$ & $0.8731(148)$ & $0.8795(108)$ & $+0.0065(43)$ & ---\footnotemark[1] & $0.9278(78)$ & $0.3028(48)$ \\
Cliff.\ Native & $0.2522(17)$ & $0.8461(56)$ & $0.8462(57)$ & $+0.0000(1)$ & $-0.003(4)$ & $0.0007(5)$ & $0.1504(10)$ \\
\colrule
Cliff.\ Joint ($V=0$) & $0.2509(3)$ & $0.5135(22)$ & $0.5134(22)$ & $-0.00007(2)$ & $+0.017(10)$ & $0.0001(1)$ & $0.0661(5)$ \\
Prof.~$A$ Joint & $0.3546(15)$ & $0.5788(19)$ & $0.6308(29)$ & $+0.0520(16)$ & $+0.390(9)$ & $0.4155(46)$ & $0.1350(8)$ \\
Prof.~$B$ Joint & $0.3476(12)$ & $0.5521(15)$ & $0.6380(15)$ & $+0.0858(14)$ & $+0.333(13)$ & $0.3917(29)$ & $0.1349(8)$ \\
\colrule
Prof.~$B$ Data ($A$) & $0.4700(15)$ & $0.5235(32)$ & $0.5350(13)$ & $+0.0115(18)$ & $+0.020(8)$ & $0.8796(66)$ & $0.1339(7)$ \\
Prof.~$B$ Anc.\ ($P$) & $0.3513(8)$ & $0.7073(51)$ & $0.7807(16)$ & $+0.0733(36)$ & $+0.206(32)$ & $0.3978(37)$ & $0.1864(4)$ \\
\end{tabular}
\end{ruledtabular}
\footnotetext[1]{At $p = 0$, the near-null branches ($g_{\min} < 10^{-6}$) of Profile~$A$ accumulate insufficient matched counts for a branch-resolved contrast.}
\end{table*}

\begin{table*}[p]
\caption{\label{tab:app_mechanism_seeds}Per-seed estimates across all eight arms of the 8-qubit mechanism suite (Fig.~\ref{fig:3}; 3 independent circuit seeds per profile, executed interleaved across four temporal waves within a single hardware suite rather than three separate device calibrations). Within Profile~$B$, Arms Native, Joint, Data-only, and Ancilla-only share paired Seed indices 1--3 and are compared via paired $t$-tests; cross-profile comparisons (Profile~$A$ versus Profile~$B$ versus Clifford) use independent circuit seeds and unpaired Welch $t$-tests. Seed~1 of each Native arm is the representative circuit measured in Fig.~\ref{fig:3}d; raw per-seed counts and circuit identifiers will accompany the archival release.}
\begin{ruledtabular}
\begin{tabular}{lccccccc}
Arm & Seed & $C$ & $Q_{\mathrm{Born}}$ & $Q_{\mathrm{match}}$ & $D = Q_{\mathrm{m}} - Q_{\mathrm{B}}$ & $K = C(Q - \frac{1}{4})$ & $K / K_0$ \\
\colrule
Prof.~$B$ Native & 1 & $0.46823$ & $0.85723$ & $0.88438$ & $+0.02714$ & $0.29704$ & $1.0000$ \\
Prof.~$B$ Native & 2 & $0.46542$ & $0.86684$ & $0.89063$ & $+0.02379$ & $0.29816$ & $1.0000$ \\
Prof.~$B$ Native & 3 & $0.46811$ & $0.87969$ & $0.89869$ & $+0.01900$ & $0.30366$ & $1.0000$ \\
\colrule
Prof.~$B$ Joint & 1 & $0.34863$ & $0.54920$ & $0.63569$ & $+0.08649$ & $0.13446$ & $0.4527$ \\
Prof.~$B$ Joint & 2 & $0.34528$ & $0.55428$ & $0.63739$ & $+0.08311$ & $0.13376$ & $0.4486$ \\
Prof.~$B$ Joint & 3 & $0.34897$ & $0.55286$ & $0.64079$ & $+0.08793$ & $0.13638$ & $0.4491$ \\
\colrule
Prof.~$B$ Data ($A$) & 1 & $0.47291$ & $0.52261$ & $0.53449$ & $+0.01188$ & $0.13454$ & $0.4529$ \\
Prof.~$B$ Data ($A$) & 2 & $0.46843$ & $0.51853$ & $0.53299$ & $+0.01446$ & $0.13256$ & $0.4446$ \\
Prof.~$B$ Data ($A$) & 3 & $0.46851$ & $0.52944$ & $0.53753$ & $+0.00809$ & $0.13471$ & $0.4436$ \\
\colrule
Prof.~$B$ Anc.\ ($P$) & 1 & $0.35296$ & $0.70113$ & $0.77908$ & $+0.07795$ & $0.18674$ & $0.6287$ \\
Prof.~$B$ Anc.\ ($P$) & 2 & $0.35025$ & $0.71754$ & $0.78380$ & $+0.06626$ & $0.18697$ & $0.6271$ \\
Prof.~$B$ Anc.\ ($P$) & 3 & $0.35076$ & $0.70338$ & $0.77912$ & $+0.07575$ & $0.18559$ & $0.6112$ \\
\colrule
Prof.~$A$ Native & 1 & $0.48657$ & $0.85352$ & $0.86352$ & $+0.01001$ & $0.29852$ & $1.0000$ \\
Prof.~$A$ Native & 2 & $0.47589$ & $0.86363$ & $0.87508$ & $+0.01145$ & $0.29747$ & $1.0000$ \\
Prof.~$A$ Native & 3 & $0.48047$ & $0.90211$ & $0.90003$ & $-0.00208$ & $0.31232$ & $1.0000$ \\
\colrule
Prof.~$A$ Joint & 1 & $0.35754$ & $0.57920$ & $0.62839$ & $+0.04919$ & $0.13529$ & $0.4532$ \\
Prof.~$A$ Joint & 2 & $0.35377$ & $0.57535$ & $0.62749$ & $+0.05214$ & $0.13354$ & $0.4489$ \\
Prof.~$A$ Joint & 3 & $0.35246$ & $0.58182$ & $0.63661$ & $+0.05479$ & $0.13626$ & $0.4363$ \\
\colrule
Cliff.\ Native & 1 & $0.25552$ & $0.83735$ & $0.83733$ & $-0.00002$ & $0.15008$ & $1.0000$ \\
Cliff.\ Native & 2 & $0.25043$ & $0.84442$ & $0.84426$ & $-0.00016$ & $0.14882$ & $1.0000$ \\
Cliff.\ Native & 3 & $0.25073$ & $0.85666$ & $0.85686$ & $+0.00021$ & $0.15216$ & $1.0000$ \\
\colrule
Cliff.\ Joint & 1 & $0.25161$ & $0.51155$ & $0.51144$ & $-0.00011$ & $0.06578$ & $0.4383$ \\
Cliff.\ Joint & 2 & $0.25068$ & $0.51786$ & $0.51780$ & $-0.00006$ & $0.06713$ & $0.4511$ \\
Cliff.\ Joint & 3 & $0.25055$ & $0.51109$ & $0.51106$ & $-0.00003$ & $0.06541$ & $0.4299$ \\
\end{tabular}
\end{ruledtabular}
\end{table*}

\subsection{Native 14-Qubit Chain, U-Statistic Estimator, and Targeted Pairwise Protocol}

For large-$n$ scaling ($n \in \{2, 4, 6, 8, 10, 12\}$, $m = 2$, $N = 4 \dots 14$ qubits), every width $N$ embeds at the tail of one native 14-qubit linear path with zero routing SWAPs (exact two-qubit depth $d = 3$ or $d = 12$; $\mathrm{CZ}$ counts $5, 8, 11, 14, 17, 20$ at $d = 3$ and $18, 30, 42, 54, 66, 78$ at $d = 12$). Measuring only the $m = 2$ ancillas across complementary readout flips yields the unbiased U-statistic
\begin{equation}
  \widehat{V} = D_P \frac{\sum_{s=0}^{D_P - 1} c_s(c_s - 1)}{S(S - 1)} - 1,
\end{equation}
satisfying $\E[\widehat{V}] = D_P\sum_s p_s^2 - 1 = V$ for every finite $S \ge 2$ (Table~\ref{tab:app_lightcone_scaling}).

\begin{table*}
\caption{\label{tab:app_lightcone_scaling}Native 14-qubit linear-chain hardware scaling estimates ($m=2$, no routing SWAPs, two-qubit depth $d=3$ or $d=12$, unbiased finite-shot variance estimator $\widehat{V}$).}
\begin{ruledtabular}
\begin{tabular}{rrrrrrrr}
$n$ & $N$ & $D_A = 2^n$ & $V_{\mathrm{Haar}}(n,2)$ & Shallow $d=3$ Magic & Exact $d=3$ & Deep $d=12$ Magic & Clifford $d=3$ \\
\colrule
2  & 4  & 4    & $0.17647$ & $0.5223 \pm 0.0781$ & $0.5921$ & $0.1928 \pm 0.1612$ & $+0.0002 \pm 0.0001$ \\
4  & 6  & 16   & $0.04615$ & $0.2207 \pm 0.0533$ & $0.2443$ & $0.0941 \pm 0.0537$ & $+0.0015 \pm 0.0002$ \\
6  & 8  & 64   & $0.01167$ & $0.1780 \pm 0.0861$ & $0.1847$ & $0.0345 \pm 0.0137$ & $+0.0009 \pm 0.0009$ \\
8  & 10 & 256  & $0.00293$ & $0.2719 \pm 0.0836$ & $0.3016$ & $0.0486 \pm 0.0317$ & $+0.0004 \pm 0.0003$ \\
10 & 12 & 1024 & $0.00073$ & $0.2737 \pm 0.0473$ & $0.2886$ & $0.0761 \pm 0.0363$ & $+0.0017 \pm 0.0001$ \\
12 & 14 & 4096 & $0.00018$ & $0.2991 \pm 0.1189$ & $0.3226$ & $0.0300 \pm 0.0095$ & $+0.0009 \pm 0.0005$ \\
\end{tabular}
\end{ruledtabular}
\end{table*}

For the pairwise-separation sweeps in Appendix~\ref{app:diagnostics}, exhaustive measurement over all $\binom{64}{2} = 2016$ pairs at $D_L = 64$ is prohibitive; for each circuit instance we classically identify the ideal worst-overlap input pair $(x_{\mathrm{w}}^{\mathrm{id}}, y_{\mathrm{w}}^{\mathrm{id}}) = \arg\max_{x \neq y} \lvert\braket{\phi_{s,x}}{\phi_{s,y}}\rvert^2$ and measure its hardware separation $M_{\mathrm{HS}}^{\mathrm{hw}}(x_{\mathrm{w}}^{\mathrm{id}}, y_{\mathrm{w}}^{\mathrm{id}})$ via twin-copy Bell-SWAP circuits, reported explicitly as a targeted worst-pair probe rather than an exhaustive minimum over all pairs.

\subsection{Statistical Summary and Hypothesis Tests}

Table~\ref{tab:app_stats_summary} compiles all cross-seed comparisons, paired tests, confidence intervals, regression diagnostics, and exploratory equivalence tests referenced in Secs.~V and~VI. All tests treat independent circuit seeds (or paired circuit seeds across noise arms on identical circuits) as the statistical unit rather than pooled shot counts; pooled correlations across the 32 twirled branches in Fig.~\ref{fig:2}a reflect four branches per circuit across eight seeds. Exploratory post-hoc analyses (within-circuit contrasts, paired $D_i$ shifts, and TOST equivalence checks at tolerances chosen relative to the $\sim 0.12$ Clifford-versus-Magic separation) are marked explicitly.

\begin{table*}[p]
\caption{\label{tab:app_stats_summary}Complete statistical summary for the hardware comparisons in Figs.~\ref{fig:2}--\ref{fig:4} (Tables~\ref{tab:app_purification_summary}--\ref{tab:app_lightcone_scaling}). All uncertainties denote cross-seed standard errors unless noted; two-sided $p$-values and confidence intervals are computed from unrounded seed-level estimates.}
\begin{ruledtabular}
\begin{tabular}{lp{3.0cm}p{3.9cm}p{6.2cm}}
Figure & Comparison / Quantity & Estimate $\pm$ SE & Test Statistic, CI, and Scope \\
\colrule
Fig.~\ref{fig:2}d & Isometric $m=0$ Magic vs.\ Cliff.\ (8 vs.\ 8) & $-0.0048 \pm 0.0057$ & Welch $t = -0.85$, $p = 0.419$ (calibrates $P_{\mathrm{post}} = 0.8333 \pm 0.0028$). \\
Fig.~\ref{fig:2}a & 32 twirled branches vs.\ Eq.~\eqref{eq:two_factor_main} & wRMSE $= 0.0447$ & Pooled Spearman $\rho = 0.9424$, Pearson $r = 0.9428$ (clustered: 4/seed); bottom-3 $0.3991$ vs.\ $0.3995$, top-3 $+0.0471$ ($0.7817$ vs.\ $0.7346$). \\
Fig.~\ref{fig:2}b & Within-circuit branch contrast (8 Magic)\footnotemark[1] & $+0.2739 \pm 0.0418$ & $8/8$ rising (max $+0.4795$); paired $t = 6.55$, $p = 3.2 \times 10^{-4}$; sign test $p = 0.00781$; within-seed $\rho \in \{0.8, 1.0\}$. \\
Fig.~\ref{fig:2}b & Magic contrast vs.\ Cliff.\ spread (8 vs.\ 6) & $+0.2739$ vs.\ $0.0432 \pm 0.0146$ & Welch $t = 5.21$, $p = 6.4 \times 10^{-4}$. \\
Fig.~\ref{fig:2}c & $C(V)$ linear regression (14 seeds) & Int.\ $0.2501 \pm 0.0016$; slope $0.1670 \pm 0.0049$ & $r = 0.9949$; slope $-8.59\%$ vs.\ global depol.\ ($0.1827 \pm 0.0048$), within $0.8\sigma$ of $\alpha^2/4 = 0.1630$. \\
Fig.~\ref{fig:2}d & Born-weighted: high-$V$ vs.\ Cliff.\ (4 vs.\ 6) & $+0.0181 \pm 0.0192$ & 95\% CI $[-0.0265, +0.0626]$, Welch $p = 0.375$ (predicted $+0.0063$; unresolved at $\epsilon_{\mathrm{pre}} = 0.145$). \\
Fig.~\ref{fig:2}d & Matched overlap: high-$V$ vs.\ Cliff.\ (4 vs.\ 6) & $+0.0751 \pm 0.0224$ & Welch $p = 0.014$; all 8 Magic vs.\ Cliff.: $+0.0499 \pm 0.0212$, $p = 0.037$; 14-seed $r(Q, V) = 0.8190$ ($p = 3.4 \times 10^{-4}$). \\
Fig.~\ref{fig:2}d & Within-circuit shift $D_i$ (8 Magic)\footnotemark[1] & $+0.0415 \pm 0.0085$ & $8/8$ positive; paired $t = 4.90$, $p = 0.00175$, $r(D_i, V_i) = 0.9366$ (Cliff.: $-0.00005 \pm 0.00004$). \\
\colrule
Fig.~\ref{fig:3}a & Joint vs.\ Data-only matched overlap (3 paired) & $+0.1030 \pm 0.0009$ & Paired $t = 109.97$, $p = 8.3 \times 10^{-5}$; within-seed branch contrast $+0.3325 \pm 0.0130$ vs.\ $+0.0203 \pm 0.0080$ ($p = 0.0045$). \\
Fig.~\ref{fig:3}a & Joint vs.\ Data-only shift $D$ (3 paired) & $+0.0744 \pm 0.0032$ & Paired $p = 0.0019$; $D_{\mathrm{Data}} - \frac{4}{9}D_{\mathrm{Native}} = +0.0011 \pm 0.0014$ ($0.0115 \pm 0.0018$ vs.\ $0.0104 \pm 0.0011$, paired $t = 0.80$, $p = 0.51$). \\
Fig.~\ref{fig:3}b & Cross-location $\Delta K = K_{\mathrm{Joint}} - K_{\mathrm{Data}}$ (3 paired) & $+0.00093 \pm 0.00052$ & $0.69\%$ diff.; paired $t = 1.79$, $p = 0.216$; 95\% CI $[-0.00131, +0.00317]$, 90\% CI $[-0.00059, +0.00245]$. \\
Fig.~\ref{fig:3}b & Contraction $K_{\mathrm{Joint}}/K_0$ and $K_{\mathrm{Data}}/K_0$ vs.\ $4/9$ & $0.4501 \pm 0.0013$; $0.4470 \pm 0.0030$ & Joint: $+1.28\%$, 95\% CI $[0.4446, 0.4557]$, $t = 4.44$, $p = 0.047$; Data: $+0.59\%$, 95\% CI $[0.4343, 0.4598]$, $t = 0.88$, $p = 0.47$. \\
Fig.~\ref{fig:3}c & Equal-$V$ Born split: Prof.~$A$ vs.\ $B$ (3 vs.\ 3) & $+0.0267 \pm 0.0024$ & Welch $p = 4.8 \times 10^{-4}$ (vs.\ Cliff.: Prof.~$A$ $+0.0653 \pm 0.0029$, $p = 2.7 \times 10^{-5}$; Prof.~$B$ $+0.0386 \pm 0.0027$, $p = 2.7 \times 10^{-4}$). \\
Fig.~\ref{fig:3}c & Equal-$V$ shift difference $D_B - D_A$ (3 vs.\ 3) & $+0.0338 \pm 0.0022$ & Welch $t = 15.66$, $p = 1.1 \times 10^{-4}$. \\
Fig.~\ref{fig:3}c & Equal-$V$ matched overlap: Prof.~$A$ vs.\ $B$\footnotemark[1] & $-0.0071 \pm 0.0033$ & 90\% CI $[-0.0148, +0.0006]$; TOST $p = 0.0030$ ($\pm 0.03$), $p = 0.0146$ ($\pm 0.02$); both vs.\ Cliff.\ $+0.1174, +0.1245$ ($p \le 1.1 \times 10^{-5}$). \\
Fig.~\ref{fig:3}c & Equal-$V$ matching prob.: Prof.~$A$ vs.\ $B$\footnotemark[1] & $+0.0070 \pm 0.0019$ & 90\% CI $[+0.0028, +0.0111]$ (excludes $0$ inside bound); TOST $p = 2.0 \times 10^{-4}$ ($\pm 0.03$), $p = 0.0016$ ($\pm 0.02$); $\Delta K/K = 0.12\%$. \\
\colrule
Fig.~\ref{fig:4}a & Large-$n$ plateau ($n = 6\text{--}12$): $d=3$ vs.\ $d=12$, Cliff. & $0.2991 \pm 0.1189$ ($n=12$) & Shallow vs.\ deep Magic: Welch $p = 5.9 \times 10^{-5}$; vs.\ Cliff.: $p = 3.5 \times 10^{-6}$; 69-circuit $r = 0.9945$. \\
\end{tabular}
\end{ruledtabular}
\footnotetext[1]{Exploratory post-hoc analysis on the same counts or with tolerances chosen relative to the observed Clifford-versus-Magic separation.}
\end{table*}

\section{Pairwise Packing, Depth Dependence, Diagnostics, and Supplementary Hardware Tables}
\label{app:diagnostics}

\begin{figure*}
  \includegraphics[width=\textwidth]{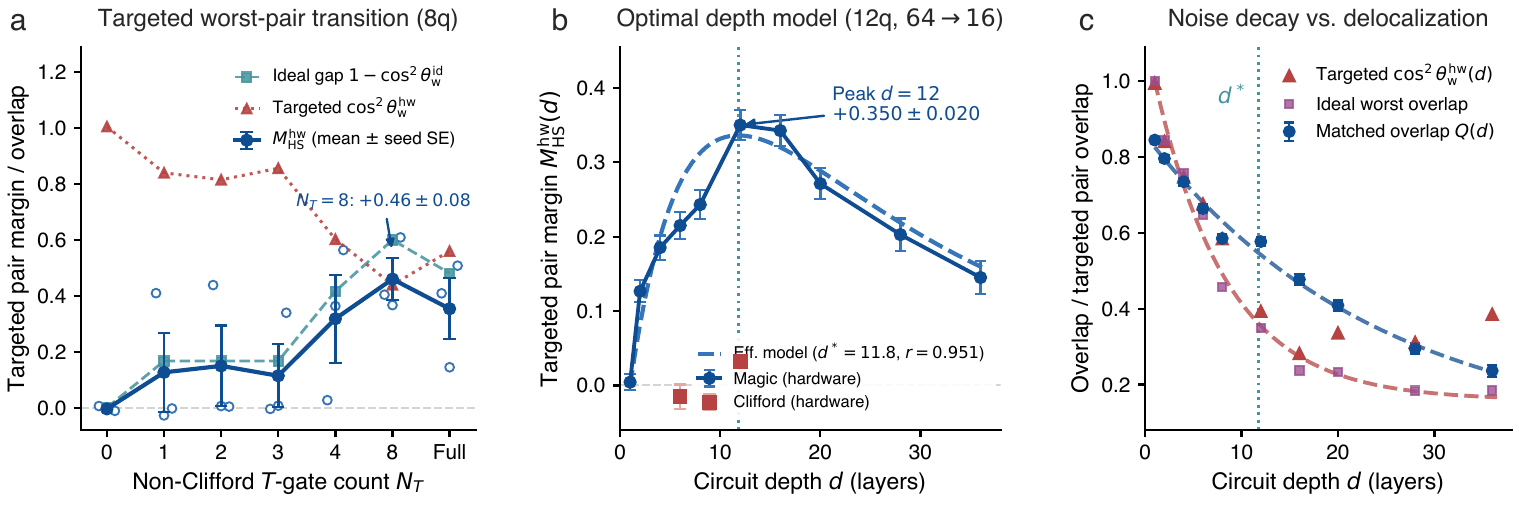}
  \caption{\label{fig:app_packing}\textbf{Targeted pairwise overlap delocalization and depth dependence on superconducting hardware.}
  \textbf{a}, Pulse-locked 8-qubit ($n=3, m=1, d=4$, $16 \to 8$, 54 $\mathrm{CZ}$ and 172 $\sqrt{X}$ gates) measurement of the classically identified ideal worst-overlap pair margin $M_{\mathrm{HS}}^{\mathrm{hw}}(x_{\mathrm{w}}^{\mathrm{id}}, y_{\mathrm{w}}^{\mathrm{id}})$ across virtual $T$-gate counts $N_T \in \{0, 1, 2, 3, 4, 8, \text{Full}\}$ (Table~\ref{tab:app_magic_transition}). Blue circles show the 3-seed mean $\pm$ seed SE (open circles mark individual seeds); teal squares show the ideal gap and red triangles show measured overlap $\cos^2\theta_{\mathrm{w}}^{\mathrm{hw}}$. Virtual phases raise the measured margin from $-0.0042 \pm 0.0052$ ($N_T = 0$) to $+0.4600 \pm 0.0753$ ($N_T = 8$; Welch 3-seed $p = 0.025$, paired $p = 0.027$).
  \textbf{b}, Targeted ideal worst-pair separation margin $M_{\mathrm{HS}}^{\mathrm{hw}}(d)$ versus circuit depth $d \in \{1 \dots 36\}$ on 12 qubits ($n=4, m=2$, $64 \to 16$). Magic circuits (blue circles) peak at $d = 12$ ($+0.3502 \pm 0.0198$), tracking the calibrated effective-rate model (dashed curve, $d^* = 11.8$, $r = 0.951$), while Clifford controls at $d=6, 12$ (red squares) stay near zero.
  \textbf{c}, Separate hardware trajectories of matched overlap $Q(d)$ (blue circles, effective rate $\Gamma = 0.0417$/layer) and targeted worst-pair overlap $\cos^2\theta_{\mathrm{w}}^{\mathrm{hw}}(d)$ (red triangles; ideal violet squares, effective rate $\lambda = 0.1324$/layer).}
\end{figure*}

Figure~\ref{fig:app_packing} reports targeted pairwise overlap measurements (Theorems~\ref{thm:app_clifford} and~\ref{thm:app_optdepth}). On locked 8-qubit pulse schedules ($16 \to 8$, 54 $\mathrm{CZ}$ and 172 $\sqrt{X}$ gates; Fig.~\ref{fig:app_packing}a and Table~\ref{tab:app_magic_transition}), ideal full-support Clifford circuits ($N_T = 0$) have exact collisions, and the measured margin was $M_{\mathrm{HS}}^{\mathrm{hw}} = -0.0042 \pm 0.0052$; modifying only zero-duration virtual $R_z$ angles raised the targeted worst-pair margin to $+0.4600 \pm 0.0753$ at $N_T = 8$. Across 12-qubit depths $d = 1 \dots 36$ ($64 \to 16$; Fig.~\ref{fig:app_packing}b--c), matched overlap decayed at effective rate $\Gamma = 0.0417$/layer while ideal worst-pair overlap delocalized at $\lambda = 0.1324$/layer ($G_\infty = 0.1587$), giving an effective-model optimal depth of $d^* = 11.8$ compared with the observed maximum at $d = 12$ ($+0.3502 \pm 0.0198$, Pearson $r = 0.951$, MAE $= 0.028$).

\begin{figure*}
  \includegraphics[width=\textwidth]{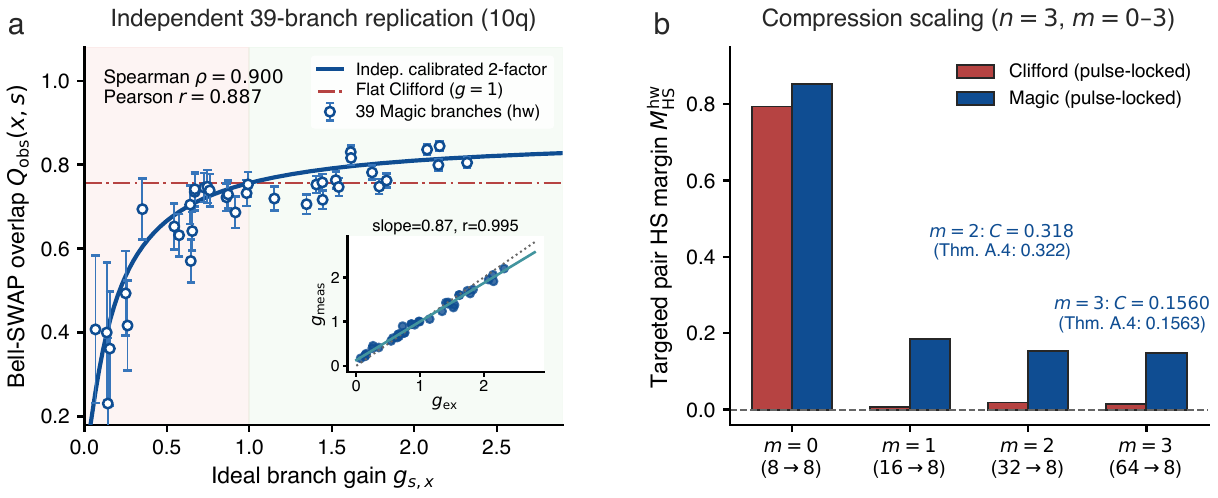}
  \caption{\label{fig:app_replication}\textbf{Independent untwirled replication and compression scaling.}
  \textbf{a}, Untwirled 39-branch gain-dependent overlap replication on disjoint physical qubits ($n=3, m=2, d=5$, 10 qubits; pooled Spearman $\rho = 0.900$, two-factor Pearson $r = 0.887$, wRMSE $= 0.038$). Inset: observed versus ideal gain ($r = 0.995$, slope $0.872$).
  \textbf{b}, Pulse-locked targeted ideal worst-pair HS margin across $m \in \{0, 1, 2, 3\}$ ($n=3$, packing up to $64 \to 8$), comparing Clifford and Magic circuits alongside predicted matching probabilities $C$ at $m=2, 3$.}
\end{figure*}

\begin{figure*}
  \includegraphics[width=0.92\textwidth]{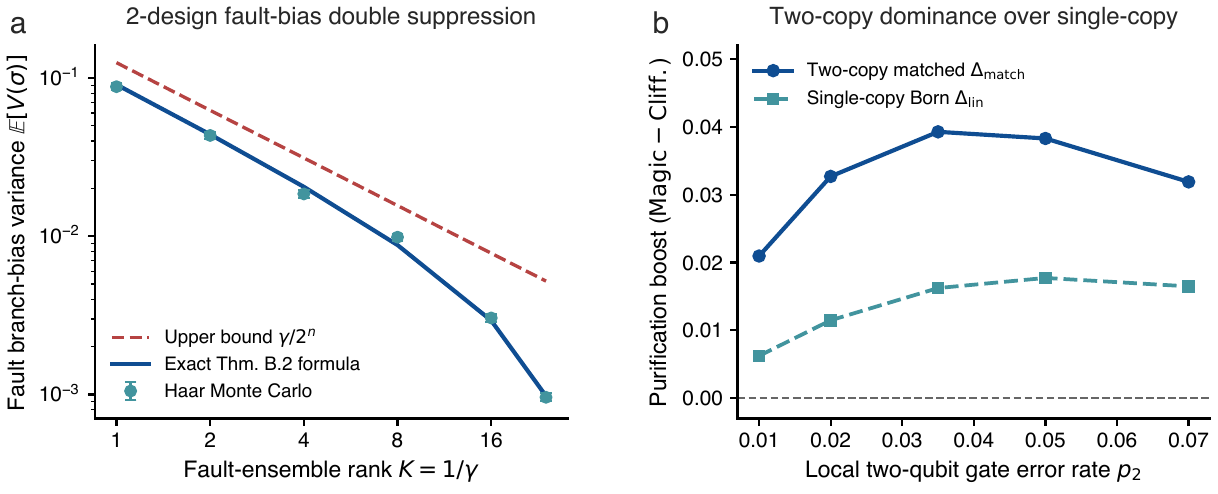}
  \caption{\label{fig:app_local_noise}\textbf{Microscopic local-noise simulations.}
  \textbf{a}, Exact 2-design fault-bias variance $\E[V(\sigma)]$ (Theorem~\ref{thm:app_2design_fault}, solid blue curve) compared with Haar Monte Carlo (teal circles) and upper bound $\gamma / 2^n$ (red dashed line) across fault ranks $K = 1/\gamma \in \{1, 2, 4, 8, 16\}$ for $D_A = 8, D_P = 4$.
  \textbf{b}, Gate-by-gate local depolarizing density-matrix simulation ($n=3, m=2, d=6$, $p_1 = 0.1 p_2$, 16 flat Clifford versus 16 Magic circuits) showing $\Delta_{\mathrm{match}} > \Delta_{\mathrm{lin}} > 0$ across $p_2 \in [0.01, 0.07]$.}
\end{figure*}

\begin{figure*}
  \includegraphics[width=0.92\textwidth]{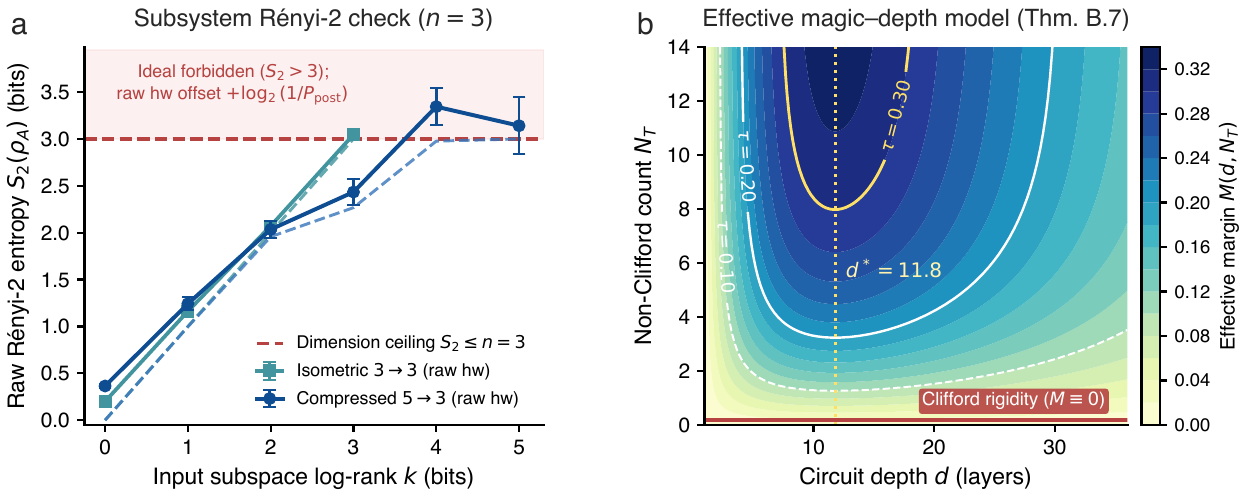}
  \caption{\label{fig:app_dimension}\textbf{Subsystem dimension check and effective magic--depth rate map.}
  \textbf{a}, Stratified raw hardware measurement of subsystem R\'enyi-2 entropy $S_2(\rho_A)$ with propagated shot and pair-sampling standard errors (Table~\ref{tab:app_dimension_check}) for isometric $3 \to 3$ (teal squares) and compressed $5 \to 3$ (blue circles) evolutions alongside ideal Page curves (dashed). Raw values slightly above $3$ bits reflect the additive measurement-attenuation offset $+\log_2(1/P_{\mathrm{post}})$ and finite-sample variance near $Q = 1/8$, consistent with $S_2 \le n = 3$ bits.
  \textbf{b}, Effective phenomenological magic--depth rate map $M(d, N_T)$ (Theorem~\ref{thm:app_packing}(1)) calibrated to 12-qubit hardware rates, showing the Clifford zero line ($M \equiv 0$) and optimal-depth ridge $d^* = 11.8$.}
\end{figure*}

Figure~\ref{fig:app_replication} reports an independent untwirled replication on disjoint physical qubits alongside compression scaling across $m \in \{0, 1, 2, 3\}$ ($64 \to 8$ matching probability $C = 0.1560$ versus Theorem~\ref{thm:app_twocopy} prediction $0.1563$). In Fig.~\ref{fig:app_replication}a, 10 computational-basis inputs ($x \in \{0, 1, 6, 7, 8, 9, 12, 15, 29, 31\}$) evolve through one fixed 10-qubit Magic unitary ($n=3, m=2, d=5$), generating 40 branches; 1 suppressed branch ($x = 15, s = 1, g_{\mathrm{exact}} = 0.0823$, 19 matched shots, $\hat{Q} = 0.4737$) falls below a 25-matched-shot threshold, leaving 39 filtered branches (pooled Spearman $\rho = 0.900$, wRMSE $= 0.038$). Because all 10 inputs share one unitary, their within-state ordering (10/10 rising; $+0.3453 \pm 0.0608$ on 39 branches, $+0.3472 \pm 0.0607$ on all 40 raw branches) is reported descriptively rather than as independent circuit seeds. Figure~\ref{fig:app_local_noise} compares Haar Monte Carlo against Theorem~\ref{thm:app_2design_fault} and reports gate-by-gate local depolarizing density-matrix simulations ($p_2 \in [0.01, 0.07]$), and Fig.~\ref{fig:app_dimension} plots the $S_2(\rho_A) \le 3$ bit dimension consistency check (Table~\ref{tab:app_dimension_check}) and the effective magic--depth rate map.

\begin{table*}
\caption{\label{tab:app_magic_transition}Per-seed targeted ideal worst-pair estimates for the 8-qubit virtual-$T$ sweep (Fig.~\ref{fig:app_packing}a; $n=3, m=1, d=4$, 54 $\mathrm{CZ}$ and 172 $\sqrt{X}$ gates). For $N_T = 8$ versus $N_T = 0$: paired 3-seed $t = 5.92$ ($p = 0.0274$), Welch 3-seed $t = 6.15$ ($p = 0.0249$).}
\begin{ruledtabular}
\begin{tabular}{lcccccc}
Virtual Phase Setting & Seed 1 & Seed 2 & Seed 3 & 3-Seed Mean $\pm$ Seed SE & Shot SE & Ideal $\cos^2\theta_{\mathrm{w}}^{\mathrm{id}}$ \\
\colrule
$N_T = 0$ (Clifford) & $+0.0058$ & $-0.0072$ & $-0.0113$ & $-0.0042 \pm 0.0052$ & $0.0067$ & $1.0000$ \\
$N_T = 1$            & $+0.4097$ & $-0.0278$ & $-0.0029$ & $+0.1263 \pm 0.1419$ & $0.0072$ & $0.8333$ \\
$N_T = 2$            & $+0.4386$ & $+0.0058$ & $+0.0039$ & $+0.1494 \pm 0.1446$ & $0.0070$ & $0.8333$ \\
$N_T = 3$            & $-0.0045$ & $+0.0071$ & $+0.3396$ & $+0.1141 \pm 0.1128$ & $0.0071$ & $0.8333$ \\
$N_T = 4$            & $+0.0268$ & $+0.3636$ & $+0.5639$ & $+0.3181 \pm 0.1567$ & $0.0076$ & $0.5877$ \\
$N_T = 8$            & $+0.4041$ & $+0.3668$ & $+0.6091$ & $+0.4600 \pm 0.0753$ & $0.0079$ & $0.4003$ \\
Full continuous      & $+0.4090$ & $+0.1446$ & $+0.5080$ & $+0.3539 \pm 0.1085$ & $0.0077$ & $0.5174$ \\
\end{tabular}
\end{ruledtabular}
\end{table*}

\begin{table*}
\caption{\label{tab:app_dimension_check}Stratified raw hardware overlap and subsystem R\'enyi-2 entropy estimates $S_2(\rho_A) = -\log_2 Q$ with propagated delta-method standard errors for the dimension-bound check (Fig.~\ref{fig:app_dimension}a).}
\begin{ruledtabular}
\begin{tabular}{cccccc}
Regime & Log-Rank $k$ & Raw $Q$ $\pm$ SE & Raw $S_2(\rho_A)$ $\pm$ SE (bits) & Ideal $S_2$ (bits) & Excess vs. $n = 3$ \\
\colrule
Isometric $3 \to 3$ & 0 & $0.8709 \pm 0.0054$ & $0.200 \pm 0.009$ & $0.000$ & --- \\
Isometric $3 \to 3$ & 1 & $0.4468 \pm 0.0073$ & $1.162 \pm 0.023$ & $1.000$ & --- \\
Isometric $3 \to 3$ & 2 & $0.2379 \pm 0.0075$ & $2.072 \pm 0.045$ & $2.000$ & --- \\
Isometric $3 \to 3$ & 3 & $0.1211 \pm 0.0042$ & $3.046 \pm 0.051$ & $3.000$ & $+0.92\sigma$ \\
\colrule
Compressed $5 \to 3$ & 0 & $0.7768 \pm 0.0117$ & $0.364 \pm 0.022$ & $0.000$ & --- \\
Compressed $5 \to 3$ & 1 & $0.4228 \pm 0.0200$ & $1.242 \pm 0.068$ & $0.996$ & --- \\
Compressed $5 \to 3$ & 2 & $0.2441 \pm 0.0155$ & $2.034 \pm 0.092$ & $1.957$ & --- \\
Compressed $5 \to 3$ & 3 & $0.1851 \pm 0.0175$ & $2.434 \pm 0.137$ & $2.267$ & --- \\
Compressed $5 \to 3$ & 4 & $0.0985 \pm 0.0135$ & $3.345 \pm 0.198$ & $2.977$ & $+1.74\sigma$ \\
Compressed $5 \to 3$ & 5 & $0.1134 \pm 0.0240$ & $3.141 \pm 0.306$ & $3.000$ & $+0.46\sigma$ \\
\end{tabular}
\end{ruledtabular}
\end{table*}

\clearpage
\bibliography{references}

\end{document}